\documentclass[11pt]{article}
\usepackage[a4paper,margin=1in]{geometry}
\usepackage{setspace}

\usepackage{microtype}
\usepackage{amsmath,amssymb,amsthm,mathtools}
\usepackage{thmtools}
\usepackage{enumitem,booktabs}
\usepackage{xcolor,xspace}
\usepackage{tikz}
\usepackage{appendix}

\usetikzlibrary{arrows.meta,positioning,calc}
\usepackage{hyperref}
\usepackage{comment}
\usepackage{algorithm}
\usepackage{algpseudocode}
\usepackage[nameinlink]{cleveref}

\newtheorem{theorem}{Theorem}[section]

\newtheorem{lemma}{Lemma}[section]

\newtheorem{corollary}{Corollary}[section]

\theoremstyle{definition}
\newtheorem{definition}{Definition}[section]

\newtheorem{observation}{Observation}[section]

\newtheorem{remark}{Remark}[section]

\newcommand{\cF}{\mathcal F}     

\newcommand{\cJ}{\mathcal J}

\newcommand*{\BF}{\textsf{BF}\xspace}
\newcommand*{\BB}{\textsf{BB}\xspace}

\DeclareMathOperator{\cl}{cl}
\DeclareMathOperator{\dist}{dist}
\DeclarePairedDelimiter{\ceil}{\lceil}{\rceil}
\newcommand*{\eps}{\varepsilon}

\crefname{observation}{Observation}{Observations}
\Crefname{observation}{Observation}{Observations}

\title{Dynamic Edge Orientation in Iterated Logarithmic Time}
\author{
Gabriel Marques Domingues
\thanks{Tel Aviv University,
\href{mailto:gm@mail.tau.ac.il}{gm@mail.tau.ac.il}.
Gabriel Marques Domingues is supported by the Israel Science Foundation,
grant No.~1948/21.}
\and
David Erman
\thanks{Tel Aviv University,
\href{mailto:daviderman@mail.tau.ac.il}{daviderman@mail.tau.ac.il}.
David Erman is funded by the European Union
(ERC, DynOpt, 101043159).}
\and
Minh Hang Nguyen
\thanks{Tel Aviv University,
\href{mailto:nguyenminhhang31198@gmail.com}{nguyenminhhang31198@gmail.com}.
Minh Hang Nguyen is funded by the European Union
(ERC, DynOpt, 101043159).}
\and
Shay Solomon
\thanks{Tel Aviv University,
\href{mailto:shayso@tauex.tau.ac.il}{shayso@tauex.tau.ac.il}.
Shay Solomon is funded by the European Union
(ERC, DynOpt, 101043159). Views and opinions expressed are however
those of the author(s) only and do not necessarily reflect those of
the European Union or the European Research Council. Neither the
European Union nor the granting authority can be held responsible
for them. Shay Solomon is also funded by a grant from the
United States-Israel Binational Science Foundation (BSF), Jerusalem,
Israel, and the United States National Science Foundation (NSF).}
}
\date{}
\begin{document}

\begin{titlepage}
\maketitle

\begin{abstract}
We study {\em dynamic edge orientation} in a graph on $n$ vertices
that starts empty and undergoes a sequence of edge insertions and deletions
while its {arboricity} stays at most $\alpha$.
The goal is to keep the out-degree of all vertices bounded while minimizing the update time.
Since the 1999 work of Brodal and Fagerberg, two longstanding questions have been whether out-degree $O(\alpha)$ can be maintained in $o(\log n)$ amortized update time even for constant arboricity, ideally in $O(1)$ time, and how closely worst-case guarantees can approach the amortized bounds.
In a recent breakthrough, Hiken and Wein showed that an out-degree of $O(\alpha)$ can be maintained with $O(\alpha\log\log n)$ amortized update time, which is an exponential improvement in the dependence on $n$
over the longstanding time barrier.

As our main result, building on the approach of Hiken and Wein, we show that for every integer
$k\ge 1$, the Brodal--Fagerberg algorithm maintains out-degrees
$C_k\alpha$ and $C_k\alpha\log^{(k+1)}n$ in amortized update times
$C_k\log^{(k+1)}n$ and $C_k$, respectively, where $\log^{(k)}$ denotes
the $k$-fold iterated logarithm and $C_k=2^{2^{O(k)}}$.
We also show that the 2017 algorithm of Berglin and Brodal maintains out-degrees
$O(C_k\alpha+\log n)$ and $O(C_k\alpha\log^{(k+1)}n\log n)$ in
{\em worst-case} update times $O(\min\{C_k\alpha,\log n\}
+C_k\log^{(k+1)}n)$ and $O(C_k)$, respectively.
\end{abstract}

\thispagestyle{empty}
\end{titlepage}
\begingroup
\pagestyle{empty}
\tableofcontents
\clearpage
\endgroup

\pagenumbering{arabic}

\section{Introduction}\label{sec:intro}

We study the \emph{dynamic edge orientation} problem~\cite{BrodalF99}: given
a graph that undergoes edge insertions and deletions while its {\em arboricity} 
stays at most $\alpha$, maintain an orientation of its edges with out-degree close to $\alpha$ with small update time.
A graph has arboricity at most $\alpha$ if every induced subgraph $G[S]$ on $|S|\ge2$ vertices has at most $\alpha(|S|-1)$ edges, or equivalently, if its edges split into $\alpha$ forests~\cite{NashWilliams64}.
Here, an \emph{orientation} assigns each edge a direction, resulting in a directed graph, and its \emph{out-degree} is the largest number of edges directed away from any vertex. 
A $\Delta$-orientation is an orientation where every out-degree is at most $\Delta$.
Graphs of arboricity at most $\alpha$ always admit an $\alpha$-orientation.
We want to maintain a $\Delta$-orientation while reorienting as few edges as possible per update and doing so within low update time.

Dynamic edge orientation began with the work of Brodal and
Fagerberg~\cite{BrodalF99}, motivated by fast {\em adjacency queries} in dynamic
sparse graphs. Their algorithm, hereafter \BF, orients each newly inserted edge
arbitrarily. As long as some vertex has more than $\Delta$ out-edges,
\BF flips all out-edges of that vertex. For a suitable choice of
$\Delta=O(\alpha)$, it maintains an $O(\alpha)$-orientation in
$O(\alpha+\log n)$ amortized time per update.
The key feature of \BF is its competitive guarantee against an
\emph{offline} orientation sequence, which may be chosen with knowledge
of the entire update sequence. Suppose that over $H$ updates, such a
sequence maintains a $\delta$-orientation using $F$ flips, for some
$\delta\ge\alpha$. Then for every $\varepsilon>0$, \BF with threshold
$\Delta=\lceil(2+\varepsilon)\delta\rceil$ makes at most
$(1+2/\varepsilon)(H+F)$ flips over the same updates (cf. \Cref{thm:bf}).
Apart from the time needed to locate deleted edges, \BF spends $O(1)$
time per update and per flip. Bounding its amortized update time
thus reduces to a purely combinatorial question:
given the entire
update sequence in advance, how many flips suffice to maintain an offline
$\delta$-orientation?

Bounded out-degree orientations have since become a standard building
block in dynamic algorithms for uniformly sparse graphs. Applications
include adjacency queries~\cite{BrodalF99,Kowalik07}, maximal and approximate
matching~\cite{NeimanS16,HeTZ14,KopelowitzKPS14,PelegS16,BernsteinS15},
coloring~\cite{SolomonW20,HenzingerNW20,ChristiansenNR23}, maximal
independent set~\cite{OnakSSW20}, dominating set~\cite{BukovS26},
spanners~\cite{BodwinK16}, subgraph counting~\cite{DvorakT13},
densest subgraph~\cite{SawlaniW20,ChekuriCHHQRS24},
min-cut~\cite{deVosC26}, and shortest paths in planar
graphs~\cite{KowalikK06}. Improvements in orientation maintenance can therefore lead to faster algorithms for these problems.

For 27 years, the $\log n$ term in the amortized update time bound remained unimproved at out-degree $O(\alpha)$, even for
dynamic forests. Research moved around the barrier rather than through it.
One line bought speed with out-degree: Kowalik~\cite{Kowalik07} achieved
$O(1)$ amortized flips with out-degree $O(\alpha\log n)$, and He, Tang and
Zeh~\cite{HeTZ14} interpolated between the two regimes. Another line asked
for guarantees at every update rather than amortized ones. Kopelowitz,
Krauthgamer, Porat and Solomon~\cite{KopelowitzKPS14} obtained the first
worst-case bounds, and Berglin and
Brodal~\cite{BerglinB17,BerglinBrodal20} showed that a simple greedy
algorithm achieves out-degree $O(\alpha+\log n)$ with $O(\log n)$ flips per
update, again through a reduction from offline sequences, now measured by
their maximum flips per update (cf. \Cref{thm:bb}).
Later work brought the worst-case out-degree close to $\alpha$:
for a $((1+\eps)\alpha+2)$-orientation,
\cite{ChristiansenR22} achieve $O(\eps^{-6}\alpha^2\log^3 n)$ worst-case update time and
\cite{ChekuriCHHQRS24} achieve $O(\eps^{-6}\log\alpha\log^3 n)$ worst-case update time.
A folklore random-walk algorithm maintains constant out-degree in $O(\log n)$
expected time per update on forests; recently, this has been extended to outerplanar graphs, and more generally $K_{2,t}$-minor-free graphs for constant $t$~\cite{DominguesNS26}.
Some slack above $\alpha$ is necessary for fast updates, as maintaining
out-degree at most $\alpha$ can require $\Omega(n/\alpha^2)$ amortized
flips per update~\cite{BrodalF99}. Even on planar graphs, maintaining
out-degree at most $3$ can require $\Omega(n)$ amortized flips per
update~\cite{ChristiansenHRT22}.
Once a constant-factor slack is allowed, no known lower bound
rules out maintaining an $O(1)$-orientation of a graph of constant
arboricity in $O(1)$ amortized time per update.
 \Cref{tab:prior} summarizes the known upper bounds.

Hiken and Wein~\cite{HikenW26}, in a recent breakthrough, made significant progress on this 27-year-old question,
showing that \BF runs in $O(\alpha\log\log n)$ amortized time. This is an
exponential improvement in the dependence on $n$, and the first improvement
over Brodal and Fagerberg even for dynamic forests.
Their key technical innovation is a \emph{hierarchy}: a binary tree whose nodes are a pair of a time interval and a set of vertices.
The children of a node split its interval into two halves, and the set contains the endpoints of every edge updated during the interval.
This set is \emph{nearly isolated}: it is enlarged until every vertex outside it has fewer than $2\alpha$ edges into it.
Near isolation lets each node be handled almost independently of the rest of the graph.
Before each half begins, their offline sequence directs the edges leaving the set of that half toward it, which costs every outside vertex fewer than $2\alpha$ out-edges.
It then restores small out-degree outside the set by reversing short directed paths, and low arboricity keeps these paths short.
This yields an offline sequence with $O(\alpha\log\log n)$ amortized flips per update.

The following fundamental question remained open:
\begin{quote}
\textbf{Question.} Can we maintain $O(1)$ out-degree orientation of a fully dynamic forest in $o(\log\log n)$ amortized time per update? More generally, can we maintain out-degree $O(\alpha)$ in $o(\alpha \log\log n)$ amortized time per update on graphs of arboricity at most $\alpha$?
\end{quote}

\paragraph{Notation.}
We write $\log^{(k)}$ for the $k$-fold iterated logarithm and use $O_k$ to suppress terms depending only on $k$.

\subsection{Our contribution}\label{sec:results}

We answer the question above in the affirmative. We show that, for every fixed integer $k\ge1$, \BF maintains out-degree $O_k(\alpha)$ in $O_k(\alpha+\log^{(k+1)}n)$ amortized time, or in $O_k(\log^{(k+1)}n)$ time with \emph{deletion by reference}, i.e., the update supplies a pointer to the deleted edge.
We obtain these bounds from an offline construction.
Compared with Hiken and Wein~\cite{HikenW26}, we remove the multiplicative dependence on $\alpha$ in the flip bound and improve the dependence on $n$ to iterated logarithms.
Moreover, we bound the number of flips at \emph{every} update, instead of only the amortized bound.
The guarantees below concern worst-case flips of an offline sequence, not worst-case running time of an online algorithm.

\begin{theorem}[Offline orientations]\label{thm:main}
For each integer $k \ge 1$ and for every initially empty simple graph on $n\ge4$ vertices and every sequence of edge insertions and deletions preserving arboricity at most $\alpha$, there are (possibly different) offline orientation sequences with
\begin{enumerate}[label=(\alph*),nosep]
\item\label{item:r1} Out-degree at most $O(C_k\alpha)$ and  $O(C_k\log^{(k+1)}n)$ flips at every update.
\item\label{item:r2} Out-degree  $O(C_k\alpha\log^{(k+1)}n)$ and $O(C_k)$ flips at every update.
\end{enumerate}
Here $C_k=2^{2^{O(k)}}$.
For loopless multigraphs, the same bounds hold with $\alpha n$ in place of $n$. 
\end{theorem}

For $\alpha=O(1)$,
we get constant out-degree with amortized update time of any $O(1)$-fold iterated logarithm, and vice versa.
This also gives deterministic maximal matching in $O_k(\alpha+\log^{(k+1)}n)$ amortized update time through the reduction of Neiman and Solomon~\cite{NeimanS16}, improving over the recent bound of $O(\alpha \log\log n)$ by \cite{HikenW26}.
For comparison,
randomized algorithms reach $O(1)$ update time on general graphs, but only against an
{\em oblivious adversary}~\cite{Solomon16}, while the best randomized bound against an \emph{adaptive adversary}
on general graphs is $n^{1/2+o(1)}$~\cite{ChuzhoyKS26}.

\begin{table}[!htb]
\centering
\renewcommand{\arraystretch}{1.15}
\setlength{\tabcolsep}{4pt}
{\small
\begin{tabular}{|llll|}
\hline
Authors & Out-degree & Update time & Notes\\
\hline
\multicolumn{4}{|l|}{\emph{Amortized}}\\
Brodal, Fagerberg~\cite{BrodalF99}
 & $O(\alpha)$ & $O(\alpha+\log n)$ & \\
Kowalik~\cite{Kowalik07}
 & $O(\alpha\log n)$ & $O(1)$ & reference \\
He, Tang, Zeh~\cite{HeTZ14}
 & $O(\beta\alpha)$ & $O\left(\beta\alpha+\frac{1}{\beta}\log\frac{n}{\beta\alpha}\right)$ & $\beta\ge1$ \\
Hiken, Wein~\cite{HikenW26}
 & $O(\alpha)$ & $O(\alpha\log\log n)$ & \\
\textbf{This paper} 
 & $O_k(\alpha)$ & $O_k(\alpha+\log^{(k+1)}n)$ & $k\geq 1$ \\
 & $O_k(\alpha)$ & $O_k(\log^{(k+1)}n)$ & reference \\
 & $O_k(\alpha \log^{(k+1)}n)$ & $O_k(1)$ & reference \\
\hline
\multicolumn{4}{|l|}{\emph{Worst case}}\\
Kopelowitz et al.~\cite{KopelowitzKPS14}
 & $O(\alpha+\log n)$ & $O(\alpha(\alpha+\log n))$ & \\
Berglin, Brodal~\cite{BerglinBrodal20}
 & $O(\alpha+\log n)$ & $O(\log n)$ & reference \\
 & $O(\alpha\log^2 n)$ & $O(1)$ & reference \\
Christiansen, Rotenberg~\cite{ChristiansenR22}
 & $O(\alpha)$ & $O(\alpha^2\log^3 n)$ & adaptive \\
Chekuri et al.~\cite{ChekuriCHHQRS24}
 & $O(\alpha)$ & $O(\log^3 n\log\alpha)$ & adaptive\\
 & $O(\alpha+\log n)$ & $O(\log^2 n\log\alpha)$ & adaptive\\
\textbf{This paper} 
 & $O_k(\alpha+\log n)$ & $O_k(\min\{\alpha,\log n\}+\log^{(k+1)}n)$ & reference \\
 & $O_k(\alpha \log^{(k+1)}n\log n)$ & $O_k(1)$ & reference \\
\hline
\end{tabular}}
\caption{Fully dynamic edge orientation in graphs of arboricity $\alpha$.
The rows for this paper use \Cref{thm:main}; here $k\ge1$ is an integer. 
``Reference'': assume \emph{deletion by reference}.
``Adaptive'': the bound holds for the current arboricity, which need not be known in advance.
}
\label{tab:prior}
\end{table}

\subsection{Online-to-offline reductions}

\emph{Offline} sequences matter because of two reductions, which turn them
into guarantees for simple \emph{online} algorithms.
These theorems are stated for simple graphs.
Therefore, for the online results we assume that every graph is simple.
The offline results hold even for multigraphs.

An online algorithm stores every edge in an \emph{edge record}, which holds its endpoints, its current direction, and its position in the corresponding outgoing list.
The insertion of an edge returns a pointer to its record.
With \emph{deletion by reference}, a deletion supplies this pointer, and the algorithm reaches the record in $O(1)$ time.
With \emph{endpoint-only deletions}, a deletion supplies only the two endpoints, and the algorithm must first locate the record.
In a $\Delta$-orientation, scanning the outgoing lists of both endpoints locates it in $O(\Delta)$ time.
The distinction affects only the running time, not the number of flips: the offline orientations are the same in both models.
For Brodal--Fagerberg we distinguish endpoint-only deletions from deletion by reference.
For the Berglin--Brodal worst-case online bounds, we assume deletion by reference.

\begin{theorem}[Brodal--Fagerberg reduction~\cite{BrodalF99}]\label{thm:bf}
Let $\delta$ and $\Delta$ be integers with $\Delta>2\delta\ge2\alpha$. 
Suppose that the update sequence of length $H$
admits an orientation sequence of $\delta$-orientations with at most $f$ flips
in total, then the algorithm \BF with threshold $\Delta$ maintains
$\Delta$-orientations using at most
$f'=(H+f)\frac{\Delta+1}{\Delta+1-2\delta}$
flips.
With endpoint-only deletions implemented by scanning outgoing lists, the total time is $O(\Delta H+f')$; with deletion by reference the lookup term disappears and the total time is $O(H+f')$.
\end{theorem}

\begin{theorem}[Berglin--Brodal reduction~\cite{BerglinB17}]\label{thm:bb}
Suppose that the update sequence
admits an orientation sequence of $\delta$-orientations with at most $f$ flips at every update.
Let $s\geq 1$ be any real, and let
$f'\ge1+s+2f$ be an integer. Then the greedy FIFO algorithm (\BB), which
after every update reverses $f'$ times the first out-edge in the FIFO queue of a vertex of
maximum out-degree (stopping if the graph is empty), maintains orientations with out-degree
$O\left(\delta+(\delta/s+1)\log n\right)$, using at most $f'$ flips and
$O(f')$ time per update, with deletion by reference.
\end{theorem}

The first theorem requires an offline sequence with few flips in total,
and the second requires one with few flips at \emph{every update}.
We use \BF and \BB without modification. Our contribution is a sharper
analysis of both algorithms, obtained by applying the reductions above to our new bounds on offline flips. The following corollary makes the
resulting trade-offs explicit.

\begin{corollary}[Online consequences]\label{cor:online}
Suppose every legal update sequence on simple graphs admits an offline orientation of out-degree $d\ge\alpha$ with at most $f$ flips per update.
\begin{enumerate}[label=(\alph*)]
\item \BF maintains out-degree $O(d)$ with $O(1+f)$ amortized flips and amortized time with deletion by reference, or $O(d+f)$ amortized time with endpoint-only deletions implemented by scanning outgoing lists.
\item For any real $s\ge1$, \BB maintains out-degree $O(d+(1+d/s)\log n)$ with $O(s+f)$ worst-case time and flips per update, with deletion by reference. In particular, taking $s=\min\{d,\log n\}$ gives out-degree $O(d+\log n)$ and worst-case time $O(\min\{d,\log n\}+f)$.
\end{enumerate}
\end{corollary}
\begin{proof}
For (a), set $\Delta=3\ceil{d}$ and use $\le fH$ offline flips in \Cref{thm:bf}. For (b), set $f'=\ceil{1+s+2f}$ in \Cref{thm:bb}. Substituting the stated value of $s$ gives the required bound.
\end{proof}

Applying \Cref{thm:main}, with deletion by reference, \BF thus gives $O(C_k\alpha)$ out-degree and $O(C_k\log^{(k+1)}n)$ amortized update time, or $O(C_k\alpha\log^{(k+1)}n)$ out-degree and $O(C_k)$ amortized time. The corresponding worst-case algorithm \BB gives out-degree $O(C_k\alpha+\log n)$ and worst-case update time $O(\min\{C_k\alpha,\log n\}+C_k\log^{(k+1)}n)$, or, taking $s=1$ with \Cref{thm:main}(b), out-degree $O(C_k\alpha\log^{(k+1)}n\log n)$ and $O(C_k)$ time. \Cref{tab:prior} compares the resulting asymptotic bounds with previous work.

\begin{remark}[Deletions specified by endpoints]\label{rem:word-RAM}
On a word RAM with word length $\Theta(\log n)$, for $\alpha=\log^{O(1)}n$ and constant $k$, the out-degree bounds above are polylogarithmic in $n$. Maintain a dictionary of outgoing neighbors and their edge records at each vertex using P\u{a}tra\c{s}cu and Thorup~\cite{PatrascuThorup14}. Lookup, insertion and deletion take $O(1)$ worst-case time per dictionary operation. To locate a deleted edge, look up each endpoint in the other's dictionary before processing the update. During the update, keep a list of the records of all inserted, deleted, or flipped edges, recording each only once with a mark and its original tail (or that it is newly inserted). Keep a deleted record until cleanup. After the algorithm finishes, remove obsolete outgoing records before inserting the final ones, and clear the marks. The dictionaries thus never exceed the maximum of their sizes before and after the update, even if the out-degree bound holds only between updates. The extra time is $O(1)$ per graph update or flip, so all the online time bounds above hold also for endpoint-only deletions.
For arbitrary arboricity, an Andersson--Thorup dictionary~\cite{AnderssonThorup07} mapping each unordered pair of endpoints to its edge record adds at most $O((\log\log n)^2/\log\log\log n)$ worst-case time per graph update. The pair is an integer from a universe of size $O(n^2)$, which fits in a word of $\Theta(\log n)$ bits with a sufficiently large constant; each insertion or deletion needs $O(1)$ dictionary operations, and flips need none because the endpoints do not change.
\end{remark}

\subsection{Applications}
For brevity, we focus on three applications of bounded out-degree
orientations in simple graphs: maximal matching, vertex coloring,
and forest decomposition. Suppose an online algorithm maintains a
$\Delta$-orientation, where $\Delta\ge1$. For each update, let $T\ge1$
denote the running time of the orientation algorithm and $F$ the number
of flips it performs, counting repeated flips of the same edge. We
assume deletion by reference. For each flip, the algorithm identifies
the flipped edge and its new tail in constant time. The bounds below include the time spent maintaining the orientation.
Worst-case bounds on $T$ and $F$ give worst-case update times for the
applications, while amortized bounds give amortized
update bounds by summing over the update sequence.

As in \Cref{rem:word-RAM}, we collect one record for each edge inserted,
deleted, or flipped during the update. Once the orientation algorithm
finishes, we update the outgoing lists used by the application, first
removing obsolete entries and then adding new entries at their final
tails. This bookkeeping takes $O(1+F)$ additional time in total.
Since all removals precede all additions, each list stays within the
larger of its initial and final sizes. It therefore suffices for the
orientation to satisfy the out-degree bound before and after each update.

\vspace{-8pt}
\paragraph{Maximal matching.}
Following Neiman and Solomon~\cite{NeimanS16}, we maintain at each
vertex $v$ a list of its incoming edges from unmatched vertices.
If the list is nonempty, the tail of its first edge is an unmatched
neighbor of $v$. Otherwise, we search for one by scanning the at most
$\Delta$ outgoing edges of $v$.
On insertion, we add the new edge to the matching if both endpoints
are unmatched. On deletion of a matched edge, we process its endpoints
in turn, matching each to an unmatched neighbor if one exists.
Each update requires at most two such searches and changes the matched
status of only $O(1)$ vertices. When the status of a vertex changes,
we update one list entry for each of its outgoing edges, at a total
cost of $O(\Delta)$. Each flip requires $O(1)$ additional time to
update the lists at its endpoints. Thus the total update time is
$O(T+\Delta+F)$.

\vspace{-8pt}

\paragraph{Coloring.}
We maintain a proper vertex coloring in which each vertex $v$ has a
color in $\{1,\ldots,\deg_G(v)+1\}$ (see also~\cite{SolomonW20,ChristiansenR22}).
For each vertex $v$ and color $c$, we store the number of incoming
neighbors of $v$ with color $c$. At $v$ we also keep a list of the
colors in its current palette whose count is zero.
After an insertion, if the endpoints have the same color, we recolor
one of them. After a deletion, we recolor each endpoint whose color
lies outside its new palette. To recolor a vertex $v$ with $k$ outgoing
neighbors, we mark their colors and take the first unmarked color on
its list. The list contains at least $k+1$ colors, since the
$\deg_G(v)-k$ incoming neighbors exclude at most that many palette
colors. Thus we inspect at most $k+1$ entries.

A recoloring changes counts only at the outgoing neighbors of the
recolored vertex. An edge flip changes one count at each endpoint,
and a change in degree adds or removes one palette color. Using
direct-address arrays and linked lists, we handle each count change
or palette change in constant time. Since $k\leq\Delta$ and at most
two vertices are recolored per update, the update time is
$O(T+\Delta+F)$. The counts and lists require $O(n^2)$ space and
$O(n^2)$ initialization time.

\vspace{-8pt}

\paragraph{Forest decomposition.}
Following~\cite{ParterPS16}, fix a total order on the vertices and
assign distinct labels from $\{1,\ldots,\Delta\}$ to the outgoing edges
of each vertex. Split each label class into edges directed forward in
the order and edges directed backward. Each of the resulting $2\Delta$
classes is a forest; indeed, on a cycle in a forward or backward class, both cycle
edges incident to the smallest vertex would be outgoing and have the
same label. 
After an update, retain the label of every surviving edge whose tail is
unchanged. First return the labels of all deleted edges and all edges
whose tails changed to the free lists at their old tails. Then assign
each inserted edge and each edge whose tail changed a free label at
its new tail. Since the final out-degree is at most $\Delta$, each such
assignment has a free label available. Each label change takes constant
time, so we maintain the decomposition in $O(T+F)$ time per update,
using $O(n\Delta)$ space and $O(n\Delta)$ initialization time for the
labels and free lists. 

\vspace{-8pt}

\paragraph{Results.}
Assuming deletion by reference, \Cref{thm:main} and the online reductions
above give $O(C_k(\alpha+\log^{(k+1)}n))$ amortized update time for both
maximal matching and coloring. For both applications, the earlier
Berglin-Brodal bound already gives $O(\alpha+\log n)$ worst-case
update time.
For forest decomposition, we can maintain $O(C_k\alpha)$ forests in
$O(C_k\log^{(k+1)}n)$ amortized time per update, or $O(C_k\alpha+\log n)$
forests in $O(\min\{C_k\alpha,\log n\}+C_k\log^{(k+1)}n)$ worst-case
time per update. Alternatively, we can achieve $O(C_k)$ amortized time
per update using $O(C_k\alpha\log^{(k+1)}n)$ forests, or $O(C_k)$
worst-case time per update using $O(\alpha\log^{(k+1)}n\,(C_k+\log n))$
forests. The latter bound follows by taking $s=C_k$ in the
Berglin-Brodal reduction.

\subsection{Related and concurrent work.}
The edge orientation problem has also been studied in various other settings:
in the incremental setting~\cite{BenderKKPS21}, where out-degree $3$ in forests costs $O(\log\log n)$ flips per insertion with high probability;
in dynamic distributed networks~\cite{ParterPS16,KaplanS18};
in the parallel batch-dynamic setting~\cite{LiuSYDS22,GhaffariK25,BlellochBDFGH26};
in static distributed computing~\cite{SuV20,HarrisSV23}, streaming~\cite{ChiangT21}, and local computation algorithms~\cite{MitrovicRS24,LeviR26}.
Dynamic orientation algorithms have also been evaluated experimentally~\cite{BorowitzGS23,GrossmannRSW25,GrossmannRRSHV25}.

\vspace{-8pt}

\paragraph{Independent and concurrent work.}
Dhulipala~\cite{Dhulipala26} showed that \BF  
maintains a $O(\alpha)$-orientation in $O(\log\log n)$ amortized time per
update for every arboricity bound $\alpha$. This removes the multiplicative
factor of $\alpha$ from the $O(\alpha\log\log n)$ bound of Hiken and
Wein~\cite{HikenW26}.

\section{Technical overview}\label{sec:overview}

By \Cref{cor:online}, it suffices to construct a good \emph{offline} orientation, thus we may assume that the whole update sequence is known in advance. The question is how few edges must be flipped per update to keep
every out-degree $O(\alpha)$. \Cref{sec:ov-hw} describes the construction of
Hiken and Wein on a small example. 
\Cref{sec:ov-ours} explains how we improve the dependence on $n$, and turn the amortized bound into a bound at every update.

\paragraph{Notation.}
All logarithms are base 2 unless a base is specified.
Let $\log^{(1)}n=\max\{2,\ceil{\log(1+n)}\}$ and, for $k\geq 2$,
$$\log^{(k)}n=\log^{(1)}\Big(\log^{(k-1)}n\Big)=\Theta(1+\overbrace{\log\log\cdots\log}^k n)~.$$
Note $\log^{(k)}n\ge2$ for every $k\ge1$.
Let $\log^*n$ be the least $i$ with $\log^{(i)}n=2$.
We denote $(x)_+=\max\{x,0\}$ for real $x$.

\subsection{The DIS hierarchy of Hiken and Wein}\label{sec:ov-hw}
\begin{figure}[!htb]
\centering
\resizebox{\textwidth}{!}{\input{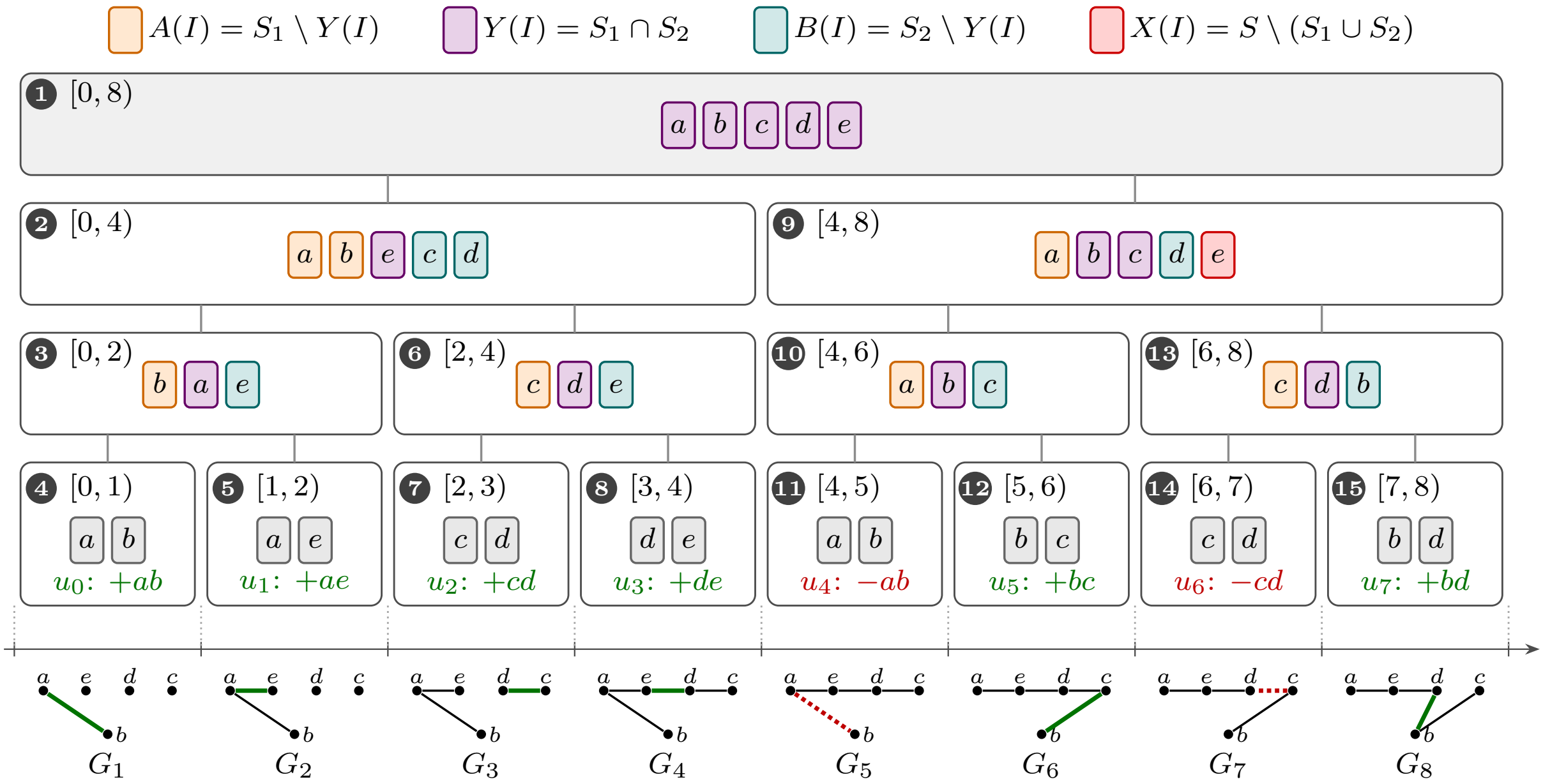}}
\caption{An example of the hierarchy of~\cite{HikenW26} with $\alpha=1$ and $H=8$ on five vertices. The graph is a forest at all times.
\emph{Top:} the DIS hierarchy, one row per level from the root down to the leaves. Each box is a DIS $(S,I)$ spanning its interval $I$ on the time axis, with its children below it. It shows $I$, its position in the depth-first order, and the vertices of $S$, colored by the part of $S$ they lie in. The only added vertex is $e$, with $X([4,8))=\{e\}$. A leaf shows the
two endpoints of its update (gray).
\emph{Bottom:} the time axis, with moment $i$ just before $u_i$, and below each update $u_i$ the graph $G_{i+1}$ right after it; an
inserted edge is drawn thick green and a deleted edge dotted red. Just before $u_i$, for every non-root DIS whose box starts at moment $i$, its
parent performs Steps 1--3 (or 4--6) on $G_i$, the graph in the previous
column (or the empty graph $G_0$ when $i=0$).}
\label{fig:hw-example}
\end{figure}

The main difficulty is to process the updates without repeatedly changing the direction of other edges in the graph. Hiken and Wein achieve this by associating each time interval with a vertex set whose interaction with the remaining vertices is limited. We describe this construction of~\cite{HikenW26} using the example in \Cref{fig:hw-example}.
Updates are $u_0,\ldots,u_{H-1}$, an interval $I=[i,j)$ covers the updates $u_i,\ldots,u_{j-1}$, and $G_i$ is the graph just before $u_i$.

\paragraph{Dynamic induced subgraphs.}
A \emph{dynamic induced subgraph} (DIS) is a pair $(S,I)$ of a vertex set
$S\subseteq V$ and an interval $I=[i,j)$. It is itself a dynamic graph: it starts from $G_{i}[S]$ and changes with the updates of $I$. A DIS is \emph{total} if every edge inserted or deleted during $I$ has both endpoints in $S$, so the edges between $S$ and $V\setminus S$ do not change during $I$. A DIS is \emph{nearly isolated} if no vertex $v\in V\setminus S$ has $|E(S,v)|\ge 2\alpha$ at any moment during $I$. This property limits the additional out-degree vertices in $V\setminus S$ receive when the edges across the boundary, between $S$ and $V\setminus S$, are directed toward \(S\) during $I$.

\paragraph{The DIS hierarchy.}
A \emph{DIS hierarchy} $\mathcal H$ is a binary tree with a DIS $(S,I)$ at each node. 
The hierarchy is built bottom up: The leaf of update $u_i$ is $(\{u,v\},[i,i+1))$, where $(u,v)$ is the edge that $u_i$ inserts or
deletes. The children $(S_1,I_1)$ and $(S_2,I_2)$ of $(S,I)$ split $I$ into halves, and $S_1,S_2\subseteq S$. A parent starts from $S=S_1\cup S_2$ and, while some $v\in V\setminus S$ has $|E(S,v)|\ge2\alpha$, adds $v$ to $S$. Every DIS of $\mathcal H$ is then total and nearly isolated. 
Hiken and Wein split $S$ into four parts: the overlap of the children $Y(I)=S_1\cap S_2$, the parts $A(I)=S_1\setminus Y(I)$ and $B(I)=S_2\setminus Y(I)$ that belong to only one child, and the added vertices $X(I)=S\setminus(S_1\cup S_2)$.

\Cref{fig:hw-example} colors the vertices of every internal node of the hierarchy by this partition. The graph has five vertices with $\alpha=1$, and thus a vertex is added once it has two edges into $S$. Consider the node $[4,8)$, whose children $[4,6)$ and $[6,8)$ have vertex sets $\{a,b,c\}$ and $\{b,c,d\}$, overlapping in $Y([4,8))=\{b,c\}$. The vertex $e$ lies in neither child, but its edges $ea$ and $ed$ are present throughout $[4,8)$. Hence $e$ is added: $X([4,8))=\{e\}$. No update of $[4,8)$ touches $e$. More generally, for every internal node $(S,I)$, no update of $I$ has an endpoint in $X(I)$.

\paragraph{The flip sequence.}
The orientation sequence is constructed top-down, from the root to the leaves.
For every DIS $(S,I)$, it keeps every out-degree in $G[S]$ at most $5\alpha-2$ throughout $I$. An internal node $(S,I)$ performs the following steps:
\begin{enumerate}[label=\textbf{Step \arabic*.},leftmargin=*,align=left]
 \item The algorithm reduces the out-degree of vertices in $S \setminus S_1$, by a procedure called batch out-degree reduction in $G[S \setminus S_1]$, so that the out-degree of vertices in $S \setminus S_1$ stays within $5\alpha-2$ even if all edges between $S_1$, $S \setminus S_1$ are directed toward $S_1$.
 \item Orient every edge between $S_1$ and $S\setminus S_1$ toward $S_1$.
 \item Apply the same procedure to the child $(S_1,I_1)$.
 \item[\textbf{Steps~4--6.}] Perform Steps~1--3 for $(S_2,I_2)$.
\end{enumerate}

After Step~2, the out-degrees of the vertices of $S\setminus S_1$ do not change during $I_1$. No update of $I_1$ touches these vertices. No flip inside $G[S_1]$ gives them a new out-edge, because all edges between $S_1$ and $S \setminus S_1$ already point toward $S_1$. Therefore, the child $(S_1,I_1)$ only has to keep the out-degrees in $G[S_1]$ bounded. Near isolation keeps Step~1 cheap: a vertex outside $S_1$ has fewer than $2\alpha$ edges into $S_1$, and thus it needs to reduce a few excess out-edges.

\paragraph{The traversal.}
Unrolled, the recursion is a depth-first, left-to-right walk through $\mathcal H$, and this order coincides with the time order.
When the walk reaches a DIS, its parent performs Steps~1--2 for the left child (Steps~4--5 for the right child). 
Between two consecutive updates $u_{i-1}$ and $u_i$, the walk goes up from the leaf of $u_{i-1}$ to the lowest common ancestor of the two leaves, which needs no flips, and then down to the leaf of $u_i$. On the way down, the lowest common ancestor performs Steps 4–5 for its right child, each DIS below performs Steps 1–2 for its first child, and then update $u_i$ is performed.

\Cref{fig:hw-example} presents the depth-first numbers. Three DIS's start at $u_4$: $[4,8)$, $[4,6)$ and $[4,5)$, and the graph is $G_4$, the path $b$--$a$--$e$--$d$--$c$. For $[4,8)$, the root has
nothing to do, since $[4,8)$ contains every vertex. For $[4,6)$, its parent
$[4,8)$ applies batch out-degree reduction to vertices $d$ and $e$, then orients $ea$ and $dc$ toward $\{a,b,c\}$. For $[4,5)$, its parent $[4,6)$ flips nothing,
since $c$ has no edge into $\{a,b\}$ yet. Now update $u_4$ is performed.

\paragraph{Batch out-degree reduction.}
Step~1 uses the batch out-degree reduction of Hiken and Wein. Each vertex $v\in S\setminus S_1$ has target out-degree $5\alpha-2-|E(v,S_1)|$ within $G[S\setminus S_1]$.
The basic step of the reduction flips a directed path from a vertex above its target to a vertex below its target: the first vertex loses an out-edge, the last gains one, and nothing else changes.
A vertex whose out-degree exceeds its target is \emph{overfull}; its \emph{excess} is the amount by which it exceeds the target (at least $0$).
This basic step reduces the total excess by exactly $1$.
The procedure repeats this step along one shortest such path in $G[S\setminus S_1]$.

Low arboricity keeps these paths short. Every vertex above its target has many out-edges, but a small set of vertices cannot contain many edges. Hence, the region reachable from overfull vertices grows quickly, and a vertex below its target is found within a short directed path. 
Removing a total excess $\Phi$ in graph $G[S\setminus S_1]$ on $m$ vertices costs about $\Phi\log(\alpha m/\Phi)$ flips.

\paragraph{Why the dependence on \texorpdfstring{$\alpha$}{alpha} arises.}
Step~1 removes excess at the vertices of $S\setminus S_1$: such a vertex has fewer than $2\alpha$ edges into $S_1$, and Step~2 directs all of them toward $S_1$.
The potential argument of Hiken and Wein bounds the total excess by giving each vertex of a leaf DIS potential $2\alpha$; together, these potentials suffice for all the excess the hierarchy later creates.
A leaf DIS holds both endpoints of its update, and hence $H$ updates bring $O(\alpha H)$ potential.
Batch out-degree reduction removes this excess with $O(\log\log n)$ flips per unit on average, which gives $O(\alpha\log\log n)$ amortized flips per update.
The factor $\alpha$ thus comes from placing both endpoints of every update in the vertex set of its leaf.

\subsection{Our hierarchy approach}\label{sec:ov-ours}

We keep the binary tree (hierarchy) over time. We change what a node in the hierarchy records and how we obtain orientations from it. We use the \emph{threshold} $\tau\ge3\alpha$, which is the threshold for a vertex to join a core.
We also allow one time step, which we call a \emph{round}, to contain several edge updates. This is needed later, when we apply the hierarchy construction recursively.

\paragraph{Our hierarchy.}
A \emph{lifetime} is a maximal interval of time during which an edge is present (cf. \Cref{def:lifetime}).
Each node $x$ of our tree has a time interval $I_x$, a vertex set $K_x$ called its \emph{core}, and a set $L_x$ of lifetimes: those updated during the interval $I_x$, plus those present throughout $I_x$ with an endpoint in $K_x$.
Unlike a DIS, a node in our tree can record a lifetime without placing either endpoint in its core. A vertex enters the core only when many recorded lifetimes are incident to it.

Cores are constructed bottom-up: For a single-edge update, a leaf holds the lifetime of its update and has an empty core. The core of a node $x$ starts as the union of its children's cores, and a vertex $v$ is added to $K_x$ when at least $\tau$ lifetimes in $L_x$ are incident to $v$. 
Thus, every vertex outside $K_x$ is incident to fewer than $\tau$ lifetimes of $L_x$; this is our form of near isolation.

Each edge update now contributes only $O(1)$ to the core-volume accounting instead of $\Theta(\alpha)$.
The main bound is that the cores stay small compared with the number of edge updates:
$|K_x|+\sum_{y\le x}|Y_y|=O\bigl(E_x/(\tau-\alpha)\bigr)$
(\Cref{lem:volume}), where $E_x$ counts the edge updates in $I_x$ and $Y_y$ is the intersection of the two child cores of $y$ (empty at a leaf).
We prove it with a different potential argument. For a node $x$, the potential of $x$ is
\begin{equation*}
 \psi_x=\alpha|K_x|+e_x-p_x~,
\end{equation*}
where $e_x$ is the number of endpoints outside $K_x$ of the lifetimes of $L_x$, and $p_x$ is the number of lifetimes of $L_x$ present at the start of $I_x$.
The potential of a leaf $x$ is at most $2E_x$.
By arboricity, the potential is never negative: a lifetime present at the start of $I_x$ either has an endpoint outside $K_x$, or lies inside $K_x$, where there are at most $\alpha|K_x|$ of them. Each vertex added to a core lowers the potential by at least $\tau-\alpha$: it adds $\alpha$, but removes at least $\tau$ endpoints outside the core from the second term. Any newly recorded lifetime spans the interval and has one endpoint outside the enlarged core, so its contributions to the second and third terms cancel. Summing these drops bounds the added vertices, and the proof of \Cref{lem:volume} bounds the overlaps in the same way.

\paragraph{Read-off orientation.}
Hiken and Wein prepare the graph at a node before passing to each of its children. We instead orient one graph at each node $x$: the \emph{boundary graph} $\cJ_x$, whose edges are the lifetimes with both endpoints in $K_x$ that are present at the start or at the end of $I_x$. Its arboricity is at most $2\alpha$. A family of orientations $\{o_x\}_x$ of all boundary graphs is called a \emph{system of orientations}. 

A system orients only the lifetimes of the boundary graphs; we obtain the orientation of the whole graph at each time, called the \emph{read-off orientation}, by reading along the path from the root to the leaf of the current update: At each node $x$ on this path, a lifetime of $\cJ_x$ follows orientation $o_x$; a lifetime with exactly one endpoint in $K_x$ is directed toward that endpoint; and a lifetime with no endpoint in $K_x$ keeps the direction it had at the parent if there is one. For lifetimes not covered by these rules, including those with no endpoint in the root core, use a fixed orientation.

The crucial step is the following: if the history starts empty and the system $\{o_x\}_x$ has out-degree at most $\Delta$, where $2\alpha\le\Delta\le\tau-\alpha$, the read-off orientation has out-degree at most $\tau+\Delta$. To see why the bound does not grow with depth, consider the first node where a vertex lies outside the core. Fewer than $\tau$ recorded lifetimes are incident to it there; its other out-edges inherit their directions from the parent boundary graph, which contributes at most $\Delta$ out-edges. If there is no parent, this latter contribution is zero. A vertex that remains in the core at the leaf has at most $\Delta$ out-edges. 
The \emph{flips} of the read-off orientation are bounded, up to a constant factor, by the number of edge updates plus the number of \emph{reversals}: changes of direction of a lifetime shared by a node and its child. Reversals happen along links of the hierarchy, while flips happen in time (cf. \Cref{thm:offline}).

A simple way to obtain a system is to orient each boundary graph independently with out-degree at most $2\alpha$. Each reversal can then be charged to a lifetime in the child boundary graph. Summing the core-volume bound over the levels gives $O(hE_z)$ reversals below a node $z$ of height $h$.

\paragraph{Reading depth as time.}
One of the main ideas of our recursion is to \emph{read depth as time}.
Call a sequence of graphs, each obtained from the previous one by a round of edge updates, a \emph{history}. Our input is a history with one update per round.

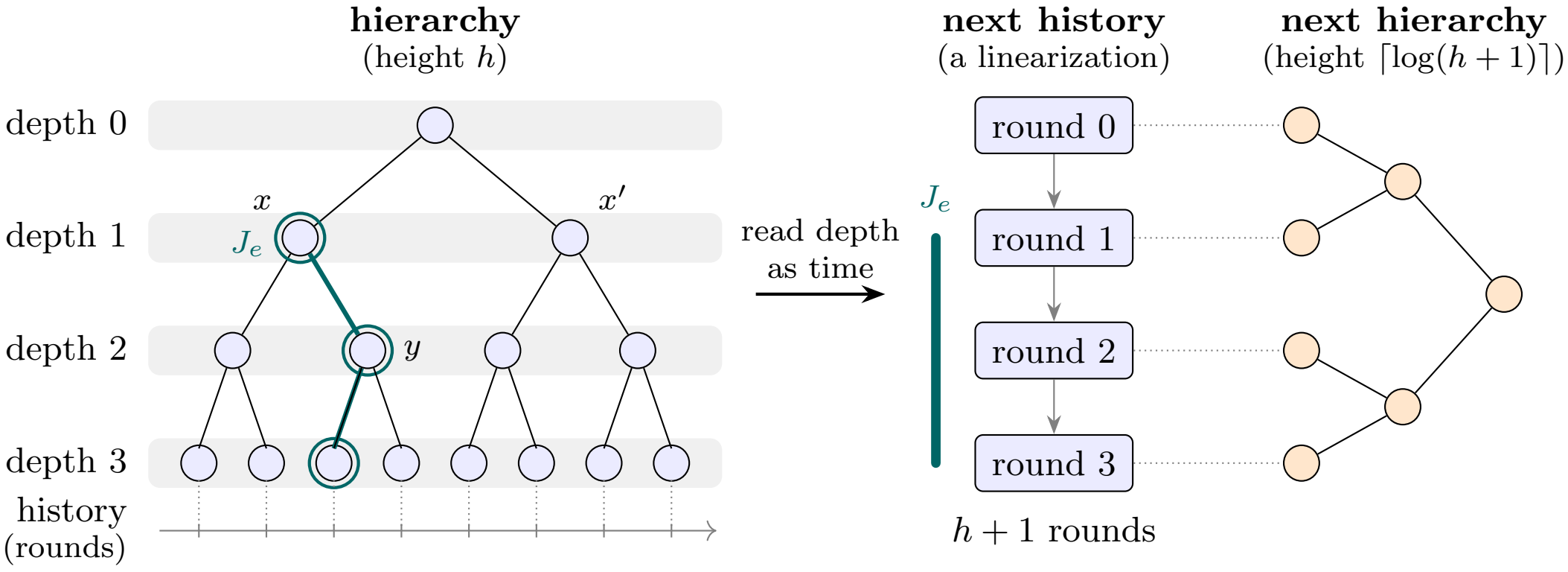
\begin{figure}[!htb]
\centering
\begin{tikzpicture}[
  nd/.style={circle,draw,fill=blue!8,inner sep=0pt,minimum size=9pt},
  rd/.style={draw,rounded corners=2pt,fill=blue!8,minimum width=1.4cm,minimum height=0.5cm,font=\footnotesize,align=center,inner sep=1pt},
  nd2/.style={circle,draw,fill=orange!20,inner sep=0pt,minimum size=9pt},
  lbl/.style={font=\footnotesize},
  sm/.style={font=\scriptsize},
  ttl/.style={font=\footnotesize\bfseries,anchor=west},
  hot/.style={red!75!black,very thick},
  keep/.style={line width=2.4pt,blue!70!black,line cap=round},
  drop/.style={line width=2.4pt,gray!45,line cap=round},
  mv/.style={circle,draw,fill=white,inner sep=0pt,minimum size=11pt,font=\scriptsize},
  me/.style={-{Stealth[length=4pt]},thick,blue!70!black},
  mnew/.style={-{Stealth[length=4pt]},thick,dashed,green!50!black},
  mrev/.style={-{Stealth[length=4pt]},very thick,red!75!black},
  panel/.style={draw,rounded corners,gray!70},
  band/.style={fill=gray!12,rounded corners=3pt},
  life/.style={teal!80!black,very thick},
  lifeo/.style={teal!80!black,thick}]

 \begin{scope}
  \foreach \d/\y in {0/3,1/2,2/1,3/0}{
   \fill[band] (-2.55,\y-0.22) rectangle (2.55,\y+0.22);
   \node[lbl,anchor=east] at (-2.6,\y) {depth $\d$};
  }
  \node[nd] (r) at (0,3) {};
  \node[nd] (a) at (-1.2,2) {}; \node[nd] (b) at (1.2,2) {};
  \node[nd] (a1) at (-1.8,1) {}; \node[nd] (a2) at (-0.6,1) {};
  \node[nd] (b1) at (0.6,1) {}; \node[nd] (b2) at (1.8,1) {};
  \foreach \x in {-2.1,-1.5,-0.9,-0.3,0.3,0.9,1.5,2.1}{\node[nd] at (\x,0) {};}
  \draw (r)--(a) (r)--(b) (a)--(a1) (b)--(b1) (b)--(b2);
  \draw[life] (a)--(a2);
  \draw[life] (a2)--(-0.9,0.13);
  \foreach \p in {(a),(a2),(-0.9,0)}{\draw[lifeo] \p circle (6.2pt);}
  \node[sm,teal!80!black,anchor=east] at ($(a)+(-0.18,-0.05)$) {$J_e$};
  \node[sm,anchor=south east] at (a.north west) {$x$};
  \node[sm,anchor=south west] at (b.north east) {$x'$};
  \node[sm,anchor=west] at ($(a2.east)+(0.02,0)$) {$y$};
  \draw (a1)--(-2.1,0.13) (a1)--(-1.5,0.13) (a2)--(-0.9,0.13) (a2)--(-0.3,0.13)
        (b1)--(0.3,0.13) (b1)--(0.9,0.13) (b2)--(1.5,0.13) (b2)--(2.1,0.13);
  \draw[->,gray] (-2.45,-0.6)--(2.5,-0.6);
  \foreach \x in {-2.1,-1.5,-0.9,-0.3,0.3,0.9,1.5,2.1}{
    \draw[gray,densely dotted] (\x,-0.15)--(\x,-0.6);
    \draw[gray] (\x,-0.66)--(\x,-0.54);}
  \node[lbl,anchor=east,align=right] at (-2.6,-0.6) {history\\[-2pt]{\scriptsize (rounds)}};
  \node[lbl,font=\footnotesize\bfseries,align=center] at (0,3.75) {hierarchy\\[-2pt]{\normalfont\scriptsize(height $h$)}};

  \draw[-{Stealth[length=6pt]},thick] (2.85,1.5) -- node[above,sm,align=center]{read depth\\as time} (4.0,1.5);

  \begin{scope}[xshift=5.0cm]
   \node[rd] (R0) at (0.5,3) {round $0$};
   \node[rd] (R1) at (0.5,2) {round $1$};
   \node[rd] (R2) at (0.5,1) {round $2$};
   \node[rd] (R3) at (0.5,0) {round $3$};
   \draw[-{Stealth},gray] (R0)--(R1); \draw[-{Stealth},gray] (R1)--(R2); \draw[-{Stealth},gray] (R2)--(R3);
   \draw[teal!80!black,line width=2.4pt,line cap=round] (-0.55,2)--(-0.55,0);
   \node[sm,teal!80!black,anchor=south] at (-0.55,2.1) {$J_e$};
      \node[lbl,font=\footnotesize\bfseries,align=center] at (0.5,3.75) {next history\\[-2pt]{\normalfont\scriptsize(a linearization)}};
   \node[lbl,align=center] at (0.5,-0.6) {$h+1$ rounds};
  \end{scope}

  \begin{scope}[xshift=7.7cm]
   \foreach \i/\y in {0/3,1/2,2/1,3/0}{\node[nd2] (l\i) at (0,\y) {};
     \draw[gray,densely dotted] (R\i.east)--(l\i);}
   \node[nd2] (s1) at (0.9,2.5) {}; \node[nd2] (s2) at (0.9,0.5) {};
   \node[nd2] (s) at (1.8,1.5) {};
   \draw (s)--(s1) (s)--(s2) (s1)--(l0) (s1)--(l1) (s2)--(l2) (s2)--(l3);
   \node[lbl,font=\footnotesize\bfseries,align=center] at (1.0,3.75) {next hierarchy\\[-2pt]{\normalfont\scriptsize(height $\lceil\log(h+1)\rceil$)}};
  \end{scope}
 \end{scope}
\end{tikzpicture}
\caption{Reading depth as time. Each depth of the hierarchy becomes one round of the next history. In this schematic example, allowing several edge updates per round, $J_e$ appears at depths $1$ to $3$. If its endpoints keep their names, it is present in the corresponding three graphs. The next history has only $h+1$ rounds, so its hierarchy has height $\lceil\log(h+1)\rceil$.}
\label{fig:depth-as-time}
\end{figure}

The subtree below a node $z$ of height $h$ can be read as a history: starting from the empty graph, let the graph after round $i$ be the \emph{disjoint} union of the boundary graphs of all nodes at depth $i$ (using distinct names, i.e., copies of the original vertices, at distinct nodes of that depth). A lifetime stays present from one round to the next when it follows a path in the hierarchy and both endpoint names stay the same. 
We call this history of $h+1$ rounds the \emph{linearization} of the hierarchy (see \Cref{fig:depth-as-time}).

Conversely, an orientation of the linearization defines a system $\{o_x\}_x$ of the hierarchy: the orientation after round $i$ orients the boundary graphs at depth $i$. Every flip of a continuing lifetime of the linearization is a reversal of the system. At a change of name or a split of a lifetime path, a reversal can also occur without a flip of the linearization. 
Hence, to find a system $\{o_x\}_x$ with few reversals, we need an orientation of the linearization with few flips and a bound on these additional reversals. The orientation problem is now on a history of only $h+1$ rounds, whose hierarchy has height $\lceil\log(h+1)\rceil$. The number of edge updates in these rounds, however, may be large. 

A vertex may lie in the cores of both children of a node. We say that the vertex splits in this case. To keep the graphs of a round disjoint, the vertex needs different names in the two children.

\paragraph{The challenge.} A system of orientations must bound the out-degree at every node of the hierarchy: $o_x$ is a $\Delta$-orientation of $\cJ_x$ for each $x$. We therefore want each round of the linearization to be the \emph{disjoint} union of the boundary graphs at the depth, so that a $\Delta$-orientation of the round gives a $\Delta$-orientation of each boundary graph at that depth.
However, a vertex $v \in Y_x$ lies in the cores of both children of $x$, so $v$ needs a \emph{different} name in each child; say it keeps its name in $x_1$ and gets a new name in $x_2$. This renaming costs twice.
\begin{itemize}
    \item First, a lifetime at $v$ that continues from $x$ into $x_2$ changes the name of $v$. In the linearization, this lifetime becomes a different edge, so it costs a deletion and an insertion. The core bound (\Cref{lem:volume}, stated in "Our hierarchy" above) bounds the number of renamed vertices, but not the lifetimes at them, so these deletions and insertions can far exceed the edge updates of the original history. 
    \item  Second, the lifetime at the new name is a new lifetime of the linearization, and its first direction there need not agree with its direction at node $x$: the system may reverse it on the link $(x, x_2)$ although the linearization does not flip it. 
\end{itemize}
Thus we need two things: a way to build a system whose reversals are bounded by the flips of an orientation of the linearization plus these renaming costs, and a choice of names that keeps the renaming costs small. We build systems by a procedure called a \emph{sweep}, described next, and choose names by a \emph{naming scheme}, described after it.

\paragraph{Sweeps.}
To obtain systems with few reversals, we use a procedure called a \emph{sweep}, inspired by the elegant algorithm of Brodal and Fagerberg~\cite{BrodalF99}:
Given a threshold $\beta$, the sweep visits the nodes from the root down and, for each child $y$ of $x$, obtains $o_y$ from $o_x$. The lifetimes of $\cJ_x\cap\cJ_y$ inherit their direction from $o_x$. The other lifetimes of $\cJ_y$ are all present at the midpoint of $I_x$, so they can be oriented with out-degree at most $\alpha$. Then, while some vertex has out-degree above the threshold $2\beta\alpha$, a \emph{rule} flips some lifetimes of $\cJ_y$.  Hence every reversal on link $(x,y)$ is caused by a flip of the rule.
For $2\beta\alpha\le\tau-\alpha$, the read-off orientation has out-degree less than $\tau+2\beta\alpha$, and its flips are bounded, up to a constant factor, by the flips caused by the rule together with the edge updates.

\noindent A sweep uses one of the following two rules.
\begin{itemize}
\item \emph{Repair} adapts the batch out-degree reduction of Hiken and Wein: at a node $y$, reverse a shortest directed path in $J_y$ from an \emph{overfull} vertex, of out-degree above $2\beta\alpha$, to an \emph{underfull} vertex, of out-degree below $2\beta\alpha$.
Let the excess of a vertex of out-degree $d$ be $(d-2\beta\alpha)_+$.
Each path reversal lowers the total excess by one, and the initial excess at the proper descendants of a node $z$ is at most $E_z$; thus there are at most $E_z$ paths.
Only the two endpoints of a reversed path change their out-degrees: each internal vertex loses one out-edge and gains one. Reversing the edges from the last to the first ensures that no internal vertex exceeds its initial out-degree during the repair.
Arboricity makes the sets reached along outgoing paths grow geometrically until they contain an underfull vertex, and the core bound (\Cref{lem:volume}, see ``Our hierarchy'') limits the total size of these sets across the hierarchy. Using these two facts and summing the path lengths (cf.~\Cref{lem:repair-node,lem:repair}), we bound the flips of the repair sweep at the proper descendants of a node $z$ of height $h$ by
\begin{equation*}
E_z\bigl(1+\log_\beta(1+3h)\bigr).
\end{equation*}
Only heights $h\le\ceil{\log(\alpha n)}$ matter: above this level, the boundary graphs have $O(\alpha n)$ edges, and the intervals are long enough to pay for them (\Cref{obs:high-nodes}).
For simple graphs, this gives $O(\log\log n)$ amortized flips.

\item \emph{Reset}, at a node $y$, picks an overfull vertex $v$ and flips all out-edges of $v$ in $J_y$, with $\beta\ge4$; we call the resulting sweep the \emph{reset sweep}. To bound its flips, we compare it with a reference, any system of sufficiently smaller out-degree; a lifetime disagrees if its tails in the two systems differ. A reset flips many out-edges of $v$, but few of them have tail $v$ in the reference, so it removes more disagreements than it creates. Disagreements pass unchanged to a child; new ones arise only where a lifetime is new at a node or splits, or where the reference reverses a lifetime. There are $O(E_z)$ new lifetimes and splits below $z$, so the reset sweep makes $O(E_z)$ flips below $z$, plus a constant times the number of reversals of the reference below $z$ (cf.~\Cref{lem:comparison,cor:resets}). The reference need not come from a sweep on the same hierarchy; it may come from a much shorter one.
\end{itemize}

\paragraph{The naming problem.}
We must choose which vertex of the linearization stands for each endpoint of a lifetime at each node. We call it the \emph{name} of that endpoint at that node.
Names at different nodes of one depth must differ, since a system bounds the out-degree at each node separately.
Whenever an endpoint of a lifetime changes name from a node to its child, the linearization pays for a deletion and an insertion.
Cut a path of a lifetime whenever either endpoint changes name; each resulting part is a \emph{piece}, and becomes one lifetime in the linearization.
A naming should therefore cut lifetime paths into few pieces.
It should also give a vertex few names at a node, because an orientation of the linearization bounds the out-degree per name only.
Where a vertex splits, the two goals conflict.
Fix an ordering of the vertices; the smaller and larger endpoints are on sides 1 and 2, respectively.
We consider the following two naming schemes, neither of which individually gives good linearizations.
\begin{itemize}
\item \emph{Heavy chains} give a vertex one name per node on each side. At a split, the name continues into the child below which the vertex splits more often (the earlier child in a tie); the other child gets a new name. We call the link to the other child a \emph{light link}. Every lifetime that follows the vertex into the other child pays for a deletion and an insertion.
\item \emph{Class chains}: for a vertex $v$ at a node $x$, let $\lambda(v,x)$ be one plus the number of splits of $v$ at or below $x$; it does not increase toward the leaves.
For an integer $\omega\ge1$, the class of $\lambda$ is the number of times we must take the floor of its logarithm to obtain a number below $2^\omega$ (cf.~\Cref{def:classes}).
For a vertex $v$, consider the tree that consists of the nodes whose cores contain $v$.
A \emph{band} is a maximal connected set of nodes of this tree with the same class.
Each part of a lifetime path within a band is named using one root-to-leaf chain of that band containing this part.
Since $\lambda(v,x)\le2^h$, the class drops only $O(1+\log^*h)$ times along a chain, and hence with class chains on both sides the linearization has only $O((1+\log^*h)E_z)$ updates.
In exchange, while the class stays the same, $v$ may need many names at a node, one for each class chain used by its lifetimes.
\end{itemize}

\paragraph{Combining the two namings.}
Neither naming works alone, so we move from one to the other gradually. We start by naming both endpoints of every lifetime with class chains, which gives few pieces. Then we rename the endpoints with heavy chains, first the endpoints on one side and then those on the other, and run a new reset sweep after each change. Each new sweep is compared with a reference that mostly follows the previous sweep: a piece whose name changes only at the endpoint just renamed keeps its previous direction at no cost, and only few pieces need the linearization. This gives the recursion~\eqref{eq:recursion}.

The reset sweep described above also runs on names: a name is overfull when its out-degree exceeds $2\beta\alpha$, and a reset flips all its out-edges. The same comparison with a reference applies, counting out-degree separately for each name (cf.~\Cref{lem:names-sweep}).
One possible reference is obtained by orienting the linearization through its own hierarchy.
If hierarchies of height at most $\ceil{\log(h+1)}$ have systems of out-degree $O(\alpha)$ with reversal rate at most $\rho$ (at most $\rho E_y$ reversals below every node $y$ of such a system), the reset sweep on the names, with a sufficiently large threshold, makes $O(1+\rho)$ flips per piece on average (cf. \Cref{lem:transfer}).
With class chains, this sweep is cheap, but a vertex has too many names.
With heavy chains, the linearization has too many updates.

\begin{figure}[!htb]
\centering
\begin{tikzpicture}[font=\footnotesize,
  cc/.style={draw=orange!80!black,fill=orange!12,rounded corners=2pt,minimum width=1.35cm,minimum height=0.48cm,inner sep=2pt},
  hc/.style={draw=teal!70!black,fill=teal!10,rounded corners=2pt,minimum width=1.35cm,minimum height=0.48cm,inner sep=2pt},
  arr/.style={-{Stealth[length=2mm]},semithick,draw=black!65},
  vt/.style={circle,draw=black!65,fill=white,minimum size=0.52cm,inner sep=1pt},
  tail/.style={vt,draw=gray!80!black,fill=gray!10},
  namec/.style={vt,draw=orange!80!black,fill=orange!12},
  nameh/.style={vt,draw=teal!70!black,fill=teal!10},
  ed/.style={-{Stealth[length=1.8mm]},thick,draw=teal!70!black}]
  \node[font=\footnotesize\bfseries] at (3.35,4.32) {(a) The four sweeps};
  \foreach \x/\y in {3.35/3.48,1.45/2.17,5.25/2.17,3.35/0.86}{
    \draw[black!40,rounded corners=4pt] (\x-1.52,\y-0.37) rectangle (\x+1.52,\y+0.37);
  }
  \node[cc] at (2.62,3.48) {Class}; \node[cc] at (4.08,3.48) {Class};
  \node[hc] at (0.72,2.17) {Heavy}; \node[cc] at (2.18,2.17) {Class};
  \node[cc] at (4.52,2.17) {Class}; \node[hc] at (5.98,2.17) {Heavy};
  \node[hc] at (2.62,0.86) {Heavy}; \node[hc] at (4.08,0.86) {Heavy};
  \draw[arr] (2.30,3.10)--(1.45,2.55) node[midway,above left,inner sep=1pt,font=\scriptsize] {side 1};
  \draw[arr] (4.40,3.10)--(5.25,2.55) node[midway,above right,inner sep=1pt,font=\scriptsize] {side 2};
  \draw[arr] (1.45,1.79)--(2.30,1.24) node[midway,below left,inner sep=1pt,font=\scriptsize] {side 2};
  \draw[arr] (5.25,1.79)--(4.40,1.24) node[midway,below right,inner sep=1pt,font=\scriptsize] {side 1};
  \node[font=\scriptsize] at (3.35,3.98) {few pieces};
  \node[font=\scriptsize] at (3.35,0.26) {at most two names per vertex};
  \begin{scope}[xshift=8cm]
    \node[font=\footnotesize\bfseries] at (3.2,4.32) {(b) A kept piece};
    \node[font=\scriptsize] at (2.04,3.79) {parent $x$};
    \node[font=\scriptsize] at (5.10,3.79) {child $y$};
    \node[anchor=east,align=right,font=\scriptsize] at (0.78,2.97) {previous\\sweep};
    \node[anchor=east,align=right,font=\scriptsize] at (0.78,1.57) {new sweep\\or a reference};
    \node[tail] (u1) at (1.36,2.97) {$u_a$}; \node[namec] (v1) at (2.72,2.97) {$v_b$};
    \node[tail] (u2) at (4.42,2.97) {$u_a$}; \node[namec] (v2) at (5.78,2.97) {$v_b$};
    \node[tail] (u3) at (1.36,1.57) {$u_a$}; \node[nameh] (v3) at (2.72,1.57) {$v_c$};
    \node[tail] (u4) at (4.42,1.57) {$u_a$}; \node[nameh] (v4) at (5.78,1.57) {$v_d$};
    \foreach \a/\b in {u1/v1,u2/v2,u3/v3,u4/v4}{\draw[ed] (\a)--(\b);}
    \draw[arr] (3.13,2.97)--(4.01,2.97);
    \draw[arr] (3.13,1.57)--(4.01,1.57);
    \node[font=\scriptsize,align=center] at (3.57,2.46) {light link\\at $v$};
    \node[font=\scriptsize,align=center] at (2.04,0.96) {incoming direction};
    \node[font=\scriptsize,align=center] at (5.10,0.96) {reference direction};
    \node[font=\scriptsize,align=center] at (3.57,0.26) {same tail and same name of $u$};
  \end{scope}
\end{tikzpicture}
\caption{The naming step. (a) Each box lists the naming on sides 1 and 2. An arrow changes one side to heavy chains; the preceding sweep helps bound the flips of the next. (b) A piece starts at a light link $(x,y)$ at $v$ without either class-named endpoint changing band. The subscripts denote illustrative names. The new sweep arrives with tail $u$. If the previous sweep keeps this tail throughout the piece, the reference can keep it too: the name of $u$ is unchanged between sweeps. This piece need not be oriented by the linearization.}
\label{fig:overview-ladder}
\end{figure}
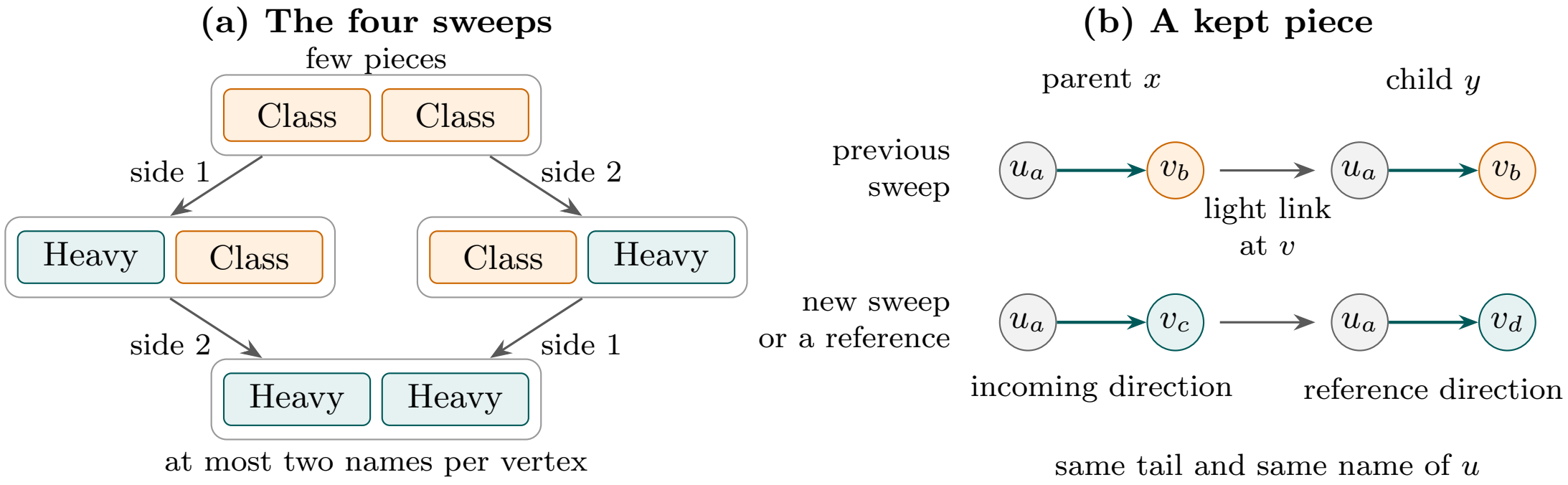

Therefore, we go from class chains to heavy chains in two steps, one endpoint of every lifetime at a time, with a new reset sweep after each step.
In the first step, we run two sweeps, each switching one side to heavy chains. In each, we use the sweep with class chains on both sides to decide which pieces can keep their incoming direction.
Consider the sweep that switches side 1, and an edge $uv$ with smaller endpoint $v$.
Consider a piece that starts at a light link for $v$, without either class-named endpoint changing band. The name of $v$ changes in the new sweep but not in the previous sweep.
For the reference, we can avoid paying for some of these new pieces.
If the piece arrives with tail $u$ and the previous sweep gives it tail $u$ throughout the piece, then the reference keeps this direction: the name of $u$ is the same in both sweeps, and the previous sweep bounds its out-degree (see \Cref{fig:overview-ladder}(b)).

Only the remaining pieces use the linearization.
The pieces with tail $v$ just before the light link in the new sweep or just after it in the previous sweep are few in total. Each name is the tail of $O(\alpha)$ lifetimes, and the core volume bounds the sum of the numbers of names over light links (cf. \Cref{lem:light-names,lem:light-tailed}).
Every other remaining piece starting at a light link without a class-named endpoint changing band contains a reversal of the previous sweep, and hence there are at most as many such pieces as flips of the previous sweep.
The first pieces of lifetime paths and the pieces starting at band changes total $O((1+\log^*h)E_z)$.
In the second step, both endpoints use heavy chains. For a piece that starts at a light link, we compare with the sweep that still uses class chains on that side. Thus we need both intermediate sweeps, as shown in \Cref{fig:overview-ladder}. We increase the reset threshold at each step to allow for both the kept pieces and those oriented by the linearization.

Each step multiplies the preceding bound by $O(1+\rho)$ and adds $O((1+\rho)(1+\log^*h)E_z)$ flips.
After both steps, a vertex has at most two names at each node, and merging them yields a system of out-degree $O(\alpha)$.
Altogether, a rate $\rho$ at height $\ceil{\log(h+1)}$ becomes a rate $\rho'$ at height $h$ with
\begin{equation}\label{eq:recursion}
1+\rho'=O\bigl((1+\log^*h)(1+\rho)^3\bigr).
\end{equation}

\paragraph{Iterating.}
With batch repair at the smaller height, $\rho=O(1+\log\log h)$, and one step gives the rate $O(\log^*h\,(\log\log h)^3)$ at height $h$.
This improves on the $O(\log h)$ of batch repair.
However, nothing ties the smaller height to batch repair: the step applies there as well.
A second step improves $\rho$ from $O(\log\log h)$ to $O(\log^*h\,(\log\log\log h)^3)$, and the rate at height $h$ becomes $O((\log^*h)^4(\log\log\log h)^9)$, which is below $\log\log h$.
Each further step takes one more logarithm, transforms the reversal rate according to~\eqref{eq:recursion}, and multiplies the out-degree by a constant.
For the other trade-off, larger repair and $\omega$ parameters bound the base reversal rate and the number of bands along a path in terms of $k$ alone, at the cost of higher out-degree (cf. \Cref{lem:schedules}).
This yields the two trade-offs of~\Cref{thm:main} for amortized flips.
We handle worst-case next.

\paragraph{Worst-case flips.}
A bound on the total number of flips does not bound the number at each update.
For the worst-case bound,
we assign flips to nodes of the hierarchy and delay a flip assigned to a node $y$ within $I_y$.
The de-amortization theorem bounds the number of scheduled flips using the flip budgets within individual intervals, rather than a single global total.
It bounds the extra out-degree by controlling which flips into each vertex may be delayed (cf. \Cref{thm:worst-case}). 
We emphasize that the worst-case bound still concerns an offline sequence; the online worst-case guarantee follows separately from \Cref{thm:bb}.

\subsection{Organization} 
In \Cref{sec:hierarchy}, we construct our version of the near-isolation hierarchy
and show its properties.
In \Cref{sec:offline}, we describe the read-off orientation
and in \Cref{sec:boundary}, we describe the repair and reset sweeps.
In \Cref{sec:linearization},
we show the recursion of~\Cref{eq:recursion}.
In \Cref{sec:worst},
we give the de-amortization procedure
and prove~\Cref{thm:main}.

\section{Hierarchy and lifetimes}\label{sec:hierarchy}

In this section, we formalize the notion of hierarchies that we will use throughout the paper.
Let us first describe a generalization of the update sequence model.

\begin{definition}[History]
A \emph{history} is a sequence $G_0,\dots,G_H$ of loopless multigraphs over a vertex set $V$,
each with arboricity at most an integer $\alpha$,
in which \emph{round} $t$ turns $G_t$ into $G_{t+1}$ by any number of edge insertions and deletions. Here $t=0,\ldots,H-1$.
\end{definition}

An update sequence is the special case where the number of edge updates is at most one per round.
We assume that $H\ge1$ is a power of $2$; otherwise, append $2^{\ceil{\log H}}-H$ empty rounds, repeating the last graph.

We introduce the concept of a \emph{lifetime}, a contiguous interval where the edge is present in the graph.
Because the construction is offline, we can refer to every lifetime in the sequence. 
Each edge has a set of disjoint lifetimes, and each lifetime has the same endpoints as its edge: a lifetime $J_e$ is incident to a vertex $v$ if $v$ is an endpoint of $e$.

\begin{definition}[Lifetime]\label{def:lifetime}
A lifetime $J_e=[a,b]$ of an edge $e$ is the maximal interval
in which all multigraphs $G_a,\ldots, G_b$ contain $e$.
We say that $J_e$ is present at time $t$ if $t\in J_e$.
\end{definition}

With this, we can define orientations over lifetimes.

\begin{definition}[Orientation]
Given a set of lifetimes,
an \emph{orientation} $O$ is a function that assigns an endpoint to each lifetime (its tail), i.e. $O(J_e)\in e$.
We say $J_e$ is oriented \emph{out} of $O(J_e)$.
\end{definition}

\begin{definition}[Offline orientation]
Given a history $G_0,\dots,G_H$,
an offline orientation is a sequence $O_0,\dots,O_H$,
where $O_t$ is an orientation of the lifetimes present in $G_t$.
\begin{itemize}
\item The \emph{out-degree} of a vertex $v$ in $G_t$ is $|\{J_e\text{ is present at }G_t:O_t(J_e)=v\}|$.
\item The \emph{flips} of round $t$ are the lifetimes $J_e$ present in $G_t$ and $G_{t+1}$ with $O_t(J_e)\ne O_{t+1}(J_e)$.
A lifetime inserted in round $t$ takes any tail in $O_{t+1}$.
\end{itemize}
If $G_0=\varnothing$, then $O_0$ is the empty map.
\end{definition}

\subsection{Connected lifetimes}\label{sec:lifetimes}

Lifetimes interact with a history in two ways:
by being inserted/deleted to/from the graph
and by increasing the out-degree of an endpoint.
For an interval $I=[\ell,r)$ of rounds,
we say that a lifetime $J_e=[a,b]$ is \emph{updated in $I$} if
$\{a-1,b\}\cap I\ne\varnothing$, and \emph{spans $I$} if $I\subseteq[a,b)$. In particular, a lifetime spanning $I$ is present in every graph $G_\ell,\ldots,G_r$.
We define the following set of lifetimes.

\begin{figure}[!htb]
\centering
\begin{tikzpicture}[x=0.9cm,y=0.55cm,
  life/.style={line width=2.2pt,line cap=round},
  lab/.style={font=\footnotesize,anchor=west}]
 \fill[blue!7] (2,-0.6) rectangle (8,5.6);
 \draw[densely dashed,gray] (5,-0.6) -- (5,5.6);
 \draw[->] (-0.3,-0.6) -- (11,-0.6) node[right,font=\footnotesize]{$t$};
 \foreach \p/\n in {2/\ell,5/m,8/r}{\draw (\p,-0.75)--(\p,-0.45); \node[below,font=\footnotesize] at (\p,-0.75){$\n$};}
 \node[font=\footnotesize] at (3.5,5.25){$I_{x_1}$};
 \node[font=\footnotesize] at (6.5,5.25){$I_{x_2}$};
 \draw[life,black!75] (0.3,4.2) -- (10.2,4.2); \node[lab] at (10.3,4.2){spans $I$: in $L(K,I)$ iff $e\cap K\ne\varnothing$};
 \draw[life,red!70!black] (3.2,3.0) -- (10.2,3.0); \node[lab] at (10.3,3.0){inserted in $I$: always in $L(K,I)$};
 \draw[life,red!70!black] (0.3,1.8) -- (6.3,1.8); \node[lab] at (10.3,1.8){deleted in $I$: always in $L(K,I)$};
 \draw[life,black!35] (8.6,0.6) -- (10.2,0.6); \node[lab] at (10.3,0.6){does not intersect $I$};
\end{tikzpicture}
\caption{An interval $I=[\ell,r)$, split at $m$ into the intervals of the two
children, and four lifetimes. A lifetime that is present at some time in $[\ell,r]$ is either updated in $I$ (red) or spans $I$ (black).}
\label{fig:lifetimes}
\end{figure}
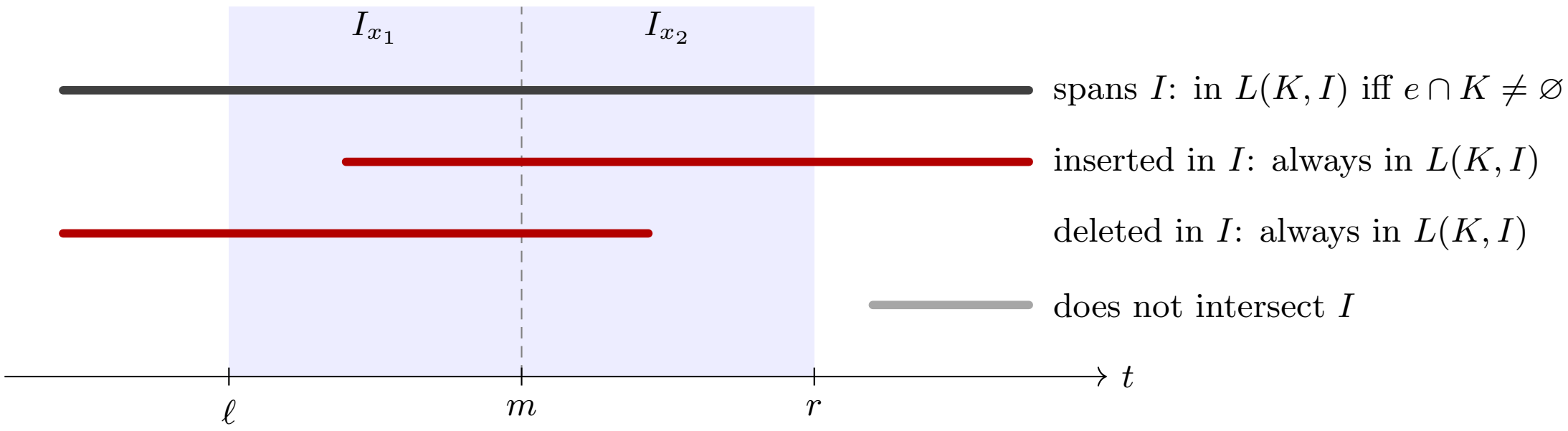

\begin{definition}[Connected lifetimes]
For $K\subseteq V$ and an interval $I$, the lifetimes \emph{connected to $K$
and $I$} are
\begin{equation}
 L(K,I)=\left\{J_e=[a,b]:\{a-1,b\}\cap I\ne\varnothing\right\}
 \cup\
 \left\{J_e=[a,b]:I\subseteq[a,b),e\cap K\ne\varnothing\right\},
\end{equation}
that is, every lifetime updated in $I$ and every lifetime incident to $K$ that spans $I$.
\end{definition}
Equivalently, for $I=[\ell,r)$, we write as follows:
\begin{align}
L(K,I)
&=\bigl\{J_e:\ J_e\cap[\ell,r]\ne\varnothing,\ [\ell,r]\not\subseteq J_e\bigr\}
\cup
\bigl\{J_e:\ [\ell,r]\subseteq J_e,\ e\cap K\ne\varnothing\bigr\}\label{eq:life1}\\
&=\{J_e:\ J_e\cap[\ell,r]\ne\varnothing\}\setminus\{J_e:\ [\ell,r]\subseteq J_e,\ e\cap K=\varnothing\}~.\label{eq:life2}
\end{align}
That is, a lifetime that is present in some $G_t$ with $t\in[\ell, r]$
is not in $L(K,[\ell,r))$ iff it spans $[\ell,r)$ and has no endpoints in $K$.
See~\Cref{fig:lifetimes}.

We note the following properties of the connected lifetimes.
\begin{lemma}[Unions and Monotonicity]\label{lem:monotone}
For any vertex sets $K_1,K_2$,
and non-empty intervals $I_1,I_2$,
where $I_1\cup I_2$ is an interval, 
we have $L(K_1\cup K_2, I_1\cup I_2)=L(K_1, I_1)\cup L(K_2, I_2)$.
Moreover,
if $K_1\subseteq K_2$ and $I_1\subseteq I_2$
then $L(K_1,I_1)\subseteq L(K_2, I_2)$.
\end{lemma}
\begin{proof}
Let $I=I_1\cup I_2$.
We prove both inclusions:
\begin{itemize}
\item [($\subseteq$)] Let $J_e\in L(K_1\cup K_2, I)$.
If $J_e$ is updated in $I$, then it is updated in either $I_1$ or $I_2$. Otherwise, it spans $I$ and $e\cap (K_1\cup K_2)\neq \varnothing$. Namely, $e\cap K_i\neq \varnothing$ for some $i$, thus $J_e$ spans $I_i$ and thus $J_e\in L(K_i, I_i)$.
\item [($\supseteq$)] Let $J_e\in L(K_i, I_i)$.
If $J_e$ is updated in $I_i$, then it is updated in $I$.
Otherwise, it spans $I_i$ and $e\cap K_i\neq \varnothing$.
Hence $e\cap (K_1\cup K_2)\neq\varnothing$ and because $(I\cap J_e)\supseteq I_i\neq \varnothing$, thus $J_e\in L(K_1\cup K_2, I)$ by~\Cref{eq:life2}.
\end{itemize}
The second claim follows since $K_1\cup K_2=K_2$ and $I_1\cup I_2=I_2$,
thus $L(K_2, I_2)=L(K_1\cup K_2, I_1\cup I_2)=L(K_1, I_1)\cup L(K_2, I_2)\supseteq L(K_1, I_1)$.
\end{proof}

\subsection{Near-isolation hierarchy}

Given a history $G_0,\ldots,G_H$, we build the following time hierarchy on top of it.
Recall we assume that $H$ is a power of $2$.

\begin{definition}[Hierarchy]\label{def:hierarchy}
The \emph{hierarchy} is a complete binary tree whose \emph{nodes}
are pairs $x=(K_x,I_x)$ of a \emph{core} $K_x\subseteq V$ and a
dyadic interval
$$I_x=\left[i2^s,(i+1)2^s\right),\qquad 0\le s\le \log H,\quad0\le i<2^{{\log H}-s};$$
such a node is on \emph{level} $s$. We write $I_x=[\ell_x,r_x)$. The root
$r$ has interval $[0,H)$, and the \emph{leaf of update $t$} has interval
$[t,t+1)$.
An internal node $x$ has two children $x_1$ and $x_2$ such that:
\begin{enumerate}[label=(\roman*)]
\item $I_x=[\ell_x, r_x)$, then $I_{x_1}=[\ell_x, m_x)$ and $I_{x_2}=[m_x, r_x)$ where $m_x=(\ell_x+r_x)/2$.
\item $K_x\supseteq K_{x_1}\cup K_{x_2}$.
\end{enumerate}
\end{definition}

We denote by $E_x$ the number of insertions and deletions in the rounds of $I_x$.
For a node $z$, the
\emph{hierarchy below $z$} is the hierarchy of the rounds of $I_z$, started
from $G_{\ell_z}$; it is the subtree of $z$, with the same cores and boundary
graphs.

Next, we define the \emph{attachment} that is the criterion with which we will define the cores $K_x$.

\begin{definition}[Attachment]
For a set $L$ of lifetimes, the \emph{attachment} of a
vertex $v$ to $L$ is its degree in the multigraph $(V,L)$:
\begin{equation*}
 b_L(v)=\left|\{J_e\in L:v\in e\}\right|~.
\end{equation*}
\end{definition}

\paragraph{Near-isolation.}
Given a threshold $\tau>1$, we compute the cores bottom-up. A node of the hierarchy is a pair $x=(K_x,I_x)$, where $I_x$ is a dyadic interval of updates that defines the position of $x$ in the tree, and $K_x\subseteq V$ is a set of vertices, its \emph{core}:
For a leaf $x$, $K_x$ is the smallest set $K\subseteq V$ such that every vertex outside $K$ is incident to fewer than $\tau$ lifetimes of $L(K,I_x)$, that is, $b_{L(K,I_x)}(v)<\tau$ for every $v\in V\setminus K$. For an internal node $x$ with children $x_1$ and $x_2$, $K_x$ is the smallest set $K\supseteq K_{x_1}\cup K_{x_2}$ with the same property.
In the update sequence, a leaf holds at most one updated lifetime and $1<\tau$, hence leaf cores are empty.
Therefore, every node $x$ has \emph{near isolation}:
\begin{equation}\label{eq:near}
b_{L(K_x,I_x)}(v)<\tau\quad\text{for every $v\in V\setminus K_x$.}
\end{equation}

The leaf of round $t$ holds the lifetimes updated in round $t$, and the
lifetimes spanning $[t,t+1)$ with an endpoint in its core; a padding leaf
holds none, since its core starts empty and no vertex needs to be added.
By monotonicity, enlarging $K$ only enlarges $L(K,I_x)$,
hence attachment never decreases.
Therefore, $K_x$ exists and is obtained by starting with $K=K_{x_1}\cup K_{x_2}$ at an internal node or $K=\varnothing$ at a leaf, and repeatedly adding a vertex $v\notin K$ with $b_{L(K,I_x)}(v)\ge\tau$, one at a time, in any order. Indeed, any set containing the starting set and satisfying near isolation must contain every vertex added by this process, by monotonicity. The process ends at a set satisfying near isolation, so it gives the unique smallest such set.

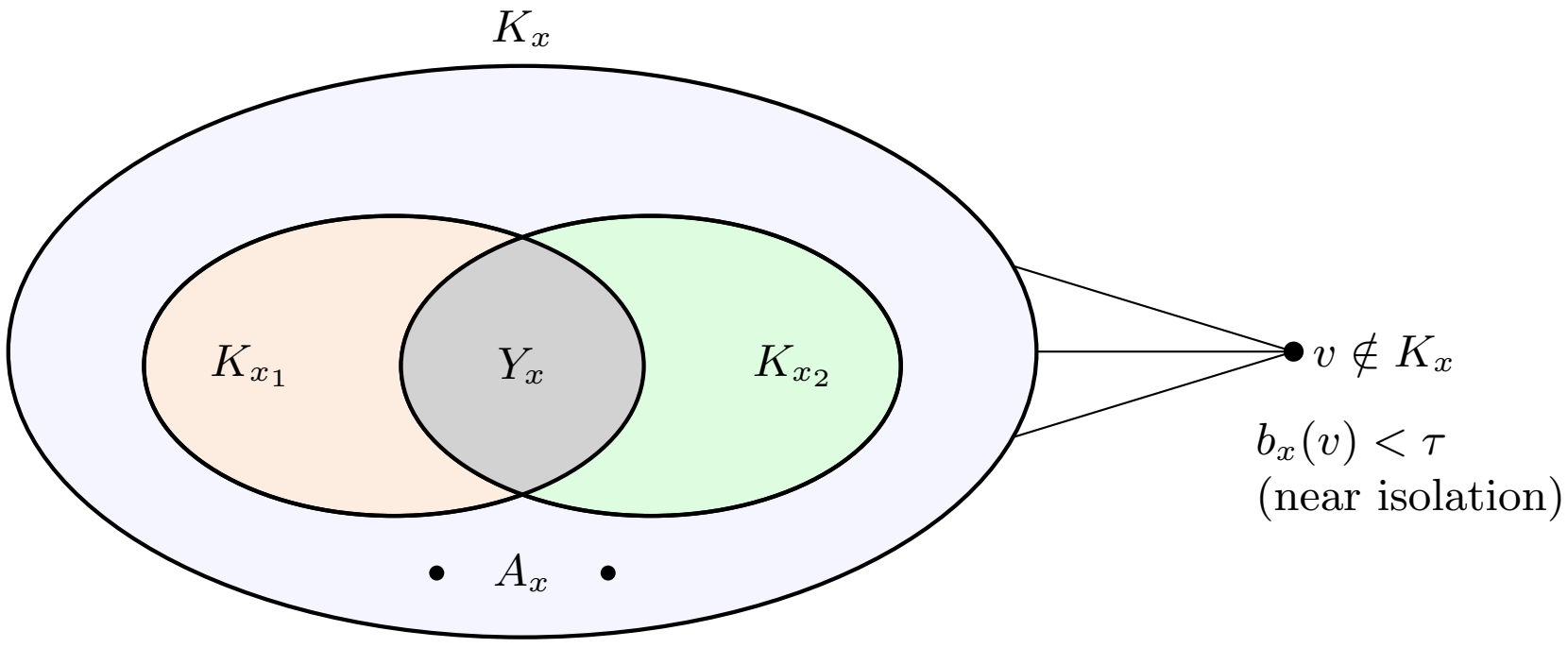
\begin{figure}[!htb]
\centering
\begin{tikzpicture}[font=\footnotesize]
 \draw[thick,fill=blue!4] (0,0) ellipse (3.6 and 2.0);
 \node[anchor=south] at (0,2.0) {$K_x$};
 \draw[thick,fill=orange!15,fill opacity=0.8] (-0.9,-0.1) ellipse (1.75 and 1.05);
 \draw[thick,fill=green!15,fill opacity=0.8] (0.9,-0.1) ellipse (1.75 and 1.05);
 \begin{scope}
  \clip (-0.9,-0.1) ellipse (1.75 and 1.05);
  \fill[gray!35] (0.9,-0.1) ellipse (1.75 and 1.05);
 \end{scope}
 \draw[thick] (-0.9,-0.1) ellipse (1.75 and 1.05);
 \draw[thick] (0.9,-0.1) ellipse (1.75 and 1.05);
 \node at (-1.9,-0.1) {$K_{x_1}$};
 \node at (1.9,-0.1) {$K_{x_2}$};
 \node at (0,-0.1) {$Y_x$};
 \fill (-0.6,-1.55) circle (1.5pt);
 \fill (0.6,-1.55) circle (1.5pt);
 \node at (0,-1.55) {$A_x$};
 \fill (5.4,0) circle (2pt) node[right] {$v\notin K_x$};
 \foreach \y in {0.6,0,-0.6}{\draw (5.4,0) -- ({3.6*sqrt(1-(\y/2)^2)},\y);}
 \node[align=left,anchor=north west] at (5.0,-0.35) {$b_x(v)<\tau$\\(near isolation)};
\end{tikzpicture}
\caption{The core of an internal node $x$.
It contains the cores of its children, which overlap in $Y_x$, and the added vertices $A_x$.
A vertex outside $K_x$ is incident to fewer than $\tau$ lifetimes of $L_x$.}
\label{fig:cores}
\end{figure}

\paragraph{Notation.}
For a node $x$, let $L_x=L(K_x,I_x)$ and $b_x=b_{L(K_x, I_x)}$, and for an internal node $x$, 
let $A_x=K_x\setminus(K_{x_1}\cup K_{x_2})$ be the set of \emph{added}
vertices, $Y_x=K_{x_1}\cap K_{x_2}$ the overlap of the children's cores.
For leaves $x$, $Y_x=\varnothing$ and $A_x=K_x$.
Comparing to~\cite{HikenW26},
$A_x$ plays the role of the set $X(I)$ and $Y_x$ that of $Y(I)$.
\Cref{fig:cores} shows the core of an internal node.
Further, we define $Z_{y}=K_x\setminus K_{y}$ where $x$ is the parent of $y$, i.e., the vertices leaving the core.
Throughout, $E_x$ is the number of updates of $I_x$ that are not padding;
for an update sequence $E_x\le|I_x|$, as at most one update happens per round.

\paragraph{Subtree structure.}
The \emph{subtree} of a node $z$ consists of the nodes $x$ with $I_x\subseteq I_z$, and the \emph{proper descendants} of $z$ are the nodes of its subtree other than $z$.
We write $\sum_{x\le z}$ for a sum over the nodes of the subtree of $z$, and $\sum_{x<z}$ for a sum over the proper descendants of $z$; leaves included in both. 
Due to monotonicity of $L$ and the definition of $K_x$, we get the following useful property.
\begin{observation}[Nesting]\label{obs:nesting}
If $y$ is in the subtree of $x$, then $K_y\subseteq K_x$ and $L_y\subseteq L_x$.
\end{observation}

The following observation bounds the number of lifetimes that become visible at a child boundary but were not present at either boundary of its parent.
\begin{observation}\label{obs:midpoint}
For every node $z$, there are at most $E_z$ pairs $(y,J_e)$, where $y$ is a child of a node $x\le z$, such that $J_e$ is present in $G_{\ell_y}$ or $G_{r_y}$, but in neither $G_{\ell_x}$ nor $G_{r_x}$.
\end{observation}
\noindent
Indeed, $J_e$ then contains $m_x$ and lies strictly between $\ell_x$ and $r_x$. The insertion and deletion rounds of $J_e$ are in different children of $x$, so $x$ is the unique lowest common ancestor of their leaves, and thus $J_e$ is in at most two pairs, and $e$ is inserted and deleted within $I_x\subseteq I_z$.

\subsection{Hierarchy bounds}\label{sec:bounds}

In this subsection, we bound $|K_z|+\sum_{x\leq z}|Y_x|$ in terms of the number of updates $E_z$. The first term counts vertices in the core of $z$; the sum counts vertices shared by both child cores, once for each such occurrence.
The proof follows a potential argument inspired by~\cite{HikenW26},
modified to account for lifetimes and histories.

For a set $L$ of lifetimes and an index $t$, define $p_t(L):=|\{J_e\in L:t\in J_e\}|$.
For $K\subseteq V$, let
\begin{equation}\label{eq:mu}
 \Psi_t(K,L):=\alpha|K|+\sum_{v\in V\setminus K}b_L(v)-p_t(L).
\end{equation}
We will focus on the potential in the hierarchy $\psi_x:=\Psi_{\ell_x}(K_x,L_x)$.

\paragraph{Non-negativity.}
The second term is $\sum_{v\in V\setminus K}b_L(v)=\sum_{J_e\in L}|e\setminus K|$,
where $|e\setminus K|$ is the number of endpoints of $e$ outside $K$.
A vertex of $K$ pays $\alpha$ once, each endpoint outside $K$ pays one unit, and each
lifetime present in $G_t$ earns one unit back.
A lifetime of $L$ present in $G_t$ either has an endpoint outside $K$, which pays for it,
or has both endpoints in $K$;
by Nash-Williams' bound there are at most $\alpha|K|$ of the latter~\cite{NashWilliams64}.
Hence $\Psi_t(K,L)\ge 0$ for every $K$ and $L$,
in particular, $\psi_x\ge 0$.

\begin{lemma}[Potential bounds]\label{lem:drop}
For every internal node $x$ with children $x_1$ and $x_2$,
\begin{equation}\label{eq:drop}
 \psi_{x_1}+\psi_{x_2}-\psi_x\ge(\tau-\alpha)|A_x|,
\end{equation}
and for every leaf $x$,
\begin{equation}\label{eq:leaf}
 \psi_x\le2E_x-(\tau-\alpha)|K_x|~.
\end{equation}
\end{lemma}
\begin{proof}
Write $\ell=\ell_x$, $m=m_x$, $K_i=K_{x_i}$, $L_i=L_{x_i}$.
Then $\psi_{x_1}=\Psi_\ell(K_1,L_1)$ and $\psi_{x_2}=\Psi_m(K_2,L_2)$.
Recall that $L(K_1\cup K_2,I_x)=L_1\cup L_2$ by~\Cref{lem:monotone}.
We prove two intermediate results.
First, we show that
\begin{equation*}
\psi_x=\Psi_\ell(K_x,L(K_x,I_x))
\le\Psi_\ell(K_1\cup K_2,L_1\cup L_2)-(\tau-\alpha)|A_x|~.
\end{equation*}
Recall that $K$ is built by the following process:
grow $K_1\cup K_2$ to $K_x$ by adding the vertices of
$A_x$ one at a time, keeping $L=L(K,I_x)$ for the current $K$.
Then, the potential $\Psi_\ell(K,L)$ starts at $\Psi_\ell(K_1\cup K_2,L_1\cup L_2)$,
and it ends at $\psi_x$.
When a vertex $v$ is added, its attachment $b_L(v)$ is at least
$\tau$, and the three terms of~\Cref{eq:mu} change as follows:
\begin{itemize}
\item \emph{Core term:} increases by $\alpha$;
\item \emph{Attachment term:} each of the $b_L(v)$ lifetimes of $L$ incident at $v$ loses its endpoint $v$ outside the core.
Therefore, the second term drops by $b_L(v)\geq \tau$;
\item \emph{Present term:} each lifetime $J_e$ that joins $L$ spans $I_x$ and is incident at $v$, with its other
endpoint outside the core (else it was already in $L$).
Because $J_e$ is present in $G_\ell$,
it adds one to the second term and one to the last term, which cancel.
\end{itemize}
Hence, each added vertex decreases $\Psi_\ell(K,L)$ by $b_L(v)-\alpha\ge\tau-\alpha$.
For the leaves,
we apply the same potential-decrease argument starting from $K=\varnothing$ at the leaf $x$. There are at most $E_x$ updated lifetimes; each has
two endpoints outside $\varnothing$, so
$\Psi_{\ell_x}(\varnothing,L(\varnothing,I_x))\le2E_x$
and therefore $\psi_x\leq 2E_x-(\tau-\alpha)|K_x|$ for a leaf $x$.
Next, we show that
\begin{equation*}
\Psi_\ell(K_1\cup K_2,L_1\cup L_2)\le\psi_{x_1}+\psi_{x_2}-\Psi_m(Y_x,L_1\cap L_2)~.
\end{equation*}
We compare the three terms of~\Cref{eq:mu}:
\begin{itemize}
\item \emph{Core term:} $|K_1\cup K_2|=|K_1|+|K_2|-|Y_x|$.
\item \emph{Attachment term:} A vertex $v\in V\setminus(K_1\cup K_2)$ contributes $b_{L_1\cup L_2}(v)=b_{L_1}(v)+b_{L_2}(v)-b_{L_1\cap L_2}(v)$, by inclusion-exclusion on the lifetimes incident at $v$.
A vertex $v\in K_1\setminus K_2$ contributes $0$ to the LHS and $b_{L_2}(v)-b_{L_1\cap L_2}(v)\geq 0$ to the RHS; symmetrically for $v\in K_2\setminus K_1$.
A vertex of $Y_x=K_1\cap K_2$ contributes $0$ to both sides.
\item \emph{Present term:}
A lifetime $J_e$ of $L_2\setminus L_1$ is not updated in $I_{x_1}$, as $L_1$ contains every lifetime that was updated in $I_{x_1}$.
Hence, $J_e$ is present in $G_\ell$ iff $J_e$ is present in $G_m$, and thus
$p_\ell(L_1\cup L_2)=
p_\ell(L_1)+p_m(L_2\setminus L_1)=
p_\ell(L_1)+p_m(L_2)-p_m(L_1\cap L_2)$.
\end{itemize}
The bound follows by summing both sides.
For the internal nodes,
combining the intermediate results, and applying non-negativity, we get:
\begin{align*}
 \psi_x
 &=\Psi_\ell\left(K_x,L(K_x,I_x)\right)\\
 &\le\Psi_\ell\left(K_1\cup K_2,L(K_1\cup K_2,I_x)\right) -(\tau-\alpha)|A_x|\\
 &\le\Psi_\ell(K_1,L_1)+\Psi_m(K_2,L_2)-\Psi_m(Y_x,L_1\cap L_2) -(\tau-\alpha)|A_x|\\
 &\le\psi_{x_1}+\psi_{x_2}-(\tau-\alpha)|A_x|~.\tag*{\qedhere}
\end{align*}
\end{proof}

\begin{lemma}[Core bound]\label{lem:volume}
Assume $\tau>\alpha$. For every node $z$ in the near-isolation hierarchy:
\begin{equation}
|K_z|+\sum_{x\leq z}|Y_x|\leq \frac{2E_z}{\tau-\alpha}
\end{equation}
\end{lemma}
\begin{proof}
By non-negativity, it suffices to show
$(\tau-\alpha)(|K_z|+\sum_{x\le z}|Y_x|)+\psi_z\le 2E_z$, by induction on the subtree of $z$.
At a leaf, $Y_z=\varnothing$ and this is~\Cref{eq:leaf}.
At an internal node, $|K_z|+|Y_z|=|K_{z_1}|+|K_{z_2}|+|A_z|$, and~\Cref{eq:drop} bounds $(\tau-\alpha)|A_z|+\psi_z$ by $\psi_{z_1}+\psi_{z_2}$.
The induction hypothesis for $z_1$ and $z_2$ then gives at most $2E_{z_1}+2E_{z_2}\le2E_z$.
\end{proof}

\section{The offline orientation}\label{sec:offline}

In this section, we reduce the construction of an offline orientation to orienting one small graph at each node of the hierarchy.

Consider a lifetime at a node $x$.
If exactly one of its endpoints is not in $K_x$, we orient the edge out of this endpoint;
by near isolation, each such vertex is incident to fewer than $\tau$ lifetimes of $L_x$ (cf. \Cref{eq:near}).
If neither endpoint is in $K_x$, we keep the direction from the parent, if there is one.
The \emph{boundary graph} $\cJ_x$ contains the lifetimes with both endpoints in $K_x$ that are present at the start or at the end of $I_x$.

A \emph{system of orientations} $o$ orients each boundary graph.
It induces an \emph{offline orientation} in the original history by reading directions along the path from the root to the leaf of round $t$.
If the history starts empty and each boundary graph is oriented with out-degree at most $\Delta$, the induced orientation has out-degree less than $\tau+\Delta$.
Finally, we bound the number of flips of the induced orientation between the rounds of $I_z$ by twice the number of orientation changes in the boundary graph from parent to child in the subtree, plus an additive $O(E_z)$.

Let us formally define the boundary graph.
\begin{definition}[Boundary graph]\label{def:boundarygraph}
For a node $x$ of the near-isolation hierarchy, the \emph{boundary graph} $\cJ_x$ is the multigraph with vertex set $K_x$ whose edges are the lifetimes
\begin{equation}
E(\cJ_x)=\bigl\{J_e:\ e\subseteq K_x,\ \text{$J_e$ is present in $G_{\ell_x}$ or in $G_{r_x}$}\bigr\},
\end{equation}
that is, $\cJ_x=G_{\ell_x}[K_x]\cup G_{r_x}[K_x]$, as sets of lifetimes.
In words, $\cJ_x$ keeps the lifetimes inside the core that are present at the start or at the end of $I_x$.
Distinct lifetimes are distinct edges, even when they have the same endpoints.
\end{definition}

As a union of two graphs of arboricity at most $\alpha$, $\cJ_x$ has arboricity at most $2\alpha$. In the update sequence, leaf cores are empty, and thus the boundary graph of every leaf has no vertices.
A \emph{link} is a pair $(x,y)$ of a node $x$ and one of its children $y$. 

\begin{definition}[System of orientations and its reversals]\label{def:system}\label{def:flip-system}
A \emph{system of orientations} is a family $o=\{o_x\}_x$, with $o_x$ an orientation of $\cJ_x$ for every node $x$; $o_x(J_e)$ denotes the tail of the lifetime $J_e\in E(\cJ_x)$. A \emph{reversal} of $o$ is a pair $\bigl((x,y),J_e\bigr)$ of a link $(x,y)$ and a lifetime $J_e\in E(\cJ_x)\cap E(\cJ_y)$ such that $o_x(J_e)\ne o_y(J_e)$. For a node $z$, $c_z(o)$ counts the reversals of $o$ on links in the subtree of $z$.
\end{definition}

Reversals happen along links, between consecutive levels of the hierarchy; they are not the flips of the offline orientation, which happen in time. 
A good system has small out-degree, which bounds the out-degree of the offline orientation, and few reversals, which bound its flips.
The upshot is that, given a system, we can induce an offline orientation, and we show the following theorem.
\begin{theorem}\label{thm:offline}
Given a history that starts empty and a near-isolation hierarchy with threshold $\tau$,
suppose that we are given a system $o$ of $\Delta$-orientations, that is, for all nodes $x$, $o_x$ is a $\Delta$-orientation on $\cJ_x$.
Assume that $2\alpha\leq\Delta\leq\tau-\alpha$.
Let $O_0,\ldots,O_{H}$ be the offline orientations of $G_0,\ldots,G_{H}$ induced by $o$.
Then, every $O_t$ is a $(\tau+\Delta)$-orientation, and the number of flips in rounds $t$ with $\ell_z<t<r_z$ is at most $2c_z(o)+16E_z$, for every node $z$.
\end{theorem}
\begin{proof}
It follows directly from~\Cref{lem:offline,lem:o-flips}.
\end{proof}

The bound depends on $o$ only through $c_z(o)$, which allows us to restart the orientation without restarting the history.
We remark that we need to consider only good systems for hierarchies with height at most $\ceil{\log(\alpha n)}$.

\begin{remark}[High and low nodes]\label{obs:high-nodes}
Call a node $x$ \emph{high} if $|I_x|>\alpha n$, and \emph{low} otherwise.
At a high node $x$, let $o_x$ be any $\Delta$-orientation of $\cJ_x$, where $\Delta\ge 2\alpha$.
Since $|E(\cJ_x)|<2\alpha n$, the two links below a high node carry fewer than $4\alpha n$ reversals. There are fewer than $2|I_z|/(\alpha n)$ high nodes below $z$, hence they contribute fewer than $8|I_z|$ reversals to $c_z(o)$.
Every other node is low, and its subtree has height at most $\log(\alpha n)$ (which is $O(\log n)$ for simple graphs). Hence, for amortized bounds, it suffices to construct $o$ below the low nodes, on subtrees of height $O(\log (\alpha n))$, while the history still starts empty.
\end{remark}

\subsection{The read-off orientation}\label{sec:read-off}

We now turn a system $o$ into an orientation $O_t$ of every graph $G_t$.
The idea is to let each round $t$ inherit its directions from the nodes whose intervals contain it, which are the nodes on the path from the root to the leaf of round $t$.
At a node $w$, if $J_e\in E(\cJ_w)$, the edge follows $o_w$.
If exactly one endpoint is in $K_w$, the other endpoint is the tail.
If neither endpoint is in $K_w$ and $w$ has a parent, the edge keeps the direction it has at the parent of $w$.
In the remaining cases, we use a fixed orientation.
We define this direction at every node and read the offline orientation at the leaves.

\begin{definition}[Read-off orientation]\label{def:offline}\label{def:at-node}
Let $o$ be a system of orientations.
For every node $w$, its \emph{read-off orientation} $o^{\ast}_w$  over all lifetimes is defined as follows.
For a lifetime $J_e$,
\begin{equation}
o^{\ast}_w(J_e) = \begin{cases}
    u&\text{if }e\setminus K_{w}=\{u\}\\
    o_{x}^*(J_e)&\text{if }e\cap K_{w}=\varnothing\text{ and }w\text{ has a parent }x\\
    o_w(J_e)&\text{if }J_e\in E(\cJ_w)\\
\end{cases}
\end{equation}
and the remaining lifetimes are directed using a fixed orientation.
Note that the second case recurses until it finds a node where $e\cap K_w\neq\varnothing$, or reaches the root.
\end{definition}

\paragraph*{Induced offline orientation.}
The offline orientation \emph{induced} by a system $o$ is, for $0\le t<H$, $O_{t+1}(J_e)=o^{\ast}_{w_t}(J_e)$ for every lifetime $J_e$ present in $G_{t+1}$, where $w_t$ is the leaf of round $t$.

\begin{lemma}[Freezing]\label{lem:freezing}
For all nodes $w$ and all $t,t'\in I_w$, we have $O_{t+1}(J_e)=O_{t'+1}(J_e)$
for every lifetime $J_e$ incident to $Z_w$ that is present in both $G_{t+1}$ and $G_{t'+1}$.
\end{lemma}
\begin{proof}
Let $e=uv$ with $v\in Z_w$.
By nesting, $v\notin K_z$ for every node $z\leq w$.
We show, by induction on the depth, that
$o^{\ast}_z(J_e)=o^{\ast}_w(J_e)$ for every node $z\leq w$.
Consider $z< w$, with parent $y$.
If $u\in K_z$, then $e\setminus K_z=\{v\}$.
By nesting $u\in K_y$, hence $e\setminus K_y=\{v\}$ as well, and $o^{\ast}_z(J_e)=v=o^{\ast}_y(J_e)$.
If $u\notin K_z$, then $e\cap K_z=\varnothing$, and $o^{\ast}_z(J_e)=o^{\ast}_y(J_e)$ by definition.
In both cases,
$o^{\ast}_z(J_e)=o^{\ast}_y(J_e)=o^{\ast}_w(J_e)$.
The lemma follows by considering the leaves of rounds $t$ and $t'$.
\end{proof}

\begin{lemma}\label{lem:offline}
Given a hierarchy with $G_0=\varnothing$ and threshold $\tau$, let $o$ be a system of $\Delta$-orientations.
Let $O_0,\ldots,O_{H}$ be the offline orientations of $G_0,\ldots,G_{H}$ induced by $o$.
Then, every vertex has out-degree strictly less than $\tau+\Delta$ in every $O_t$.
\end{lemma}
\begin{proof}
Fix $0\le t<H$ and a vertex $v$; denote by $w$ the leaf of round $t$ (thus $r_w=t+1$).
Let $J_e\in G_{t+1}$ with $o^\ast_w(J_e)=v$, where $e=uv$.
The easy case is $v\in K_w$.
In this case, $u\in K_w$, because otherwise $o^{\ast}_w(J_e)=u$.
Using that $e\subseteq K_w$ and $r_w\in J_e$,
we must have $J_e\in E(\cJ_w)$ and $o^{\ast}_w(J_e)=o_w(J_e)$.
There are at most $\Delta$ such lifetimes.

The remaining case is $v\notin K_w$, and we let $y$ be the first node on the path from the root to $w$ with $v\notin K_y$.
If $J_e\in L_y$, there are fewer than $\tau$ such lifetimes, by near isolation~\Cref{eq:near}. The node $y$ is the same for all out-edges of $v$ at this leaf.
This includes every lifetime directed arbitrarily, and every out-edge of $v$ if $y$ is the root.
Otherwise, $J_e\notin L_y$,
and because $r_w\in J_e\cap [\ell_y,r_y]$,~\Cref{eq:life2} gives $[\ell_y,r_y]\subseteq J_e$ and $e\cap K_y=\varnothing$.
Since $G_0=\varnothing$, no lifetime contains the interval of the root, and thus $y$ is not the root; let $x$ be its parent.
Therefore, $v\in K_x$.
By nesting, $e\cap K_z=\varnothing$ for every node $z$ on the path from $y$ to $w$, hence $o^{\ast}_w(J_e)=o^{\ast}_x(J_e)$.
As $v\in K_x$ is the tail, $u\in K_x$ as above.
Since $\ell_y=\ell_x$ or $r_y=r_x$, we have $J_e\cap\{\ell_x,r_x\}\ne\varnothing$, and 
therefore $J_e\in E(\cJ_x)$ and $o^{\ast}_x(J_e)=o_x(J_e)$.

Thus, if $v\notin K_w$, fewer than $\tau$ out-edges belong to $L_y$, and at most $\Delta$ others have tail $v$ in $o_x$ (there are none of the latter if $y$ is the root).
Together with the case $v\in K_w$, this gives the claimed bound.
\end{proof}

\subsection{The tree of boundary graphs}\label{sec:tree}

Finding a good system of orientations is not trivial, since the boundary graphs are not independent.
In fact, along a link, most lifetimes of the child's boundary graph come from the parent's.
We describe how a lifetime moves through the boundary graphs, and count the places where it enters them, branches, or leaves them.
Both the offline orientation and the systems constructed in later sections build upon these definitions.

\begin{definition}[Continuing, new, split, dead-end]\label{def:tree}\label{def:paths-z}
Let $(x,y)$ be a link and $J_e$ a lifetime.
\begin{itemize}
\item $J_e$ \emph{continues} along $(x,y)$ if $J_e\in E(\cJ_x)\cap E(\cJ_y)$.
\item $J_e$ is \emph{new} at $y$ if $J_e\in E(\cJ_y)\setminus E(\cJ_x)$.
\item $(x,J_e)$ is a \emph{split} if $J_e$ continues along both links from $x$, that is, $J_e\in E(\cJ_x)\cap E(\cJ_{x_1})\cap E(\cJ_{x_2})$.
\item $(x,J_e)$ is a \emph{dead-end} if $J_e\in E(\cJ_x)$ and $J_e$ continues along no link from $x$, that is, $J_e\notin E(\cJ_{x_1})\cup E(\cJ_{x_2})$.
\end{itemize}
For a node $z$, a \emph{start below $z$} is a pair $(y,J_e)$ with $y\le z$ and $J_e\in E(\cJ_y)$ such that $y=z$ or $J_e$ is new at $y$.
\end{definition}

A reversal of $o$ is thus a lifetime that continues along a link and changes direction there.
Whether a lifetime of $\cJ_x$ continues is decided by the cores alone:
if $J_e\in E(\cJ_x)$ is present in $G_{\ell_y}$ or in $G_{r_y}$, then $J_e$ continues along $(x,y)$ if and only if $e\subseteq K_y$.
Note that $(x,J_e)$ is a dead-end for every lifetime $J_e\in E(\cJ_x)$ of a leaf $x$.

A \emph{chain} is a sequence of nodes $y_1,\dots,y_k$ in which $y_{i+1}$ is a child of $y_i$ for every $i<k$.
The \emph{paths} of a lifetime $J_e$ are the chains that begin at a start $(y,J_e)$ below the root or at the later child of a split $(x,J_e)$, and follow $J_e$ down as long as it continues, into the earlier child at every split.
Thus, a path begins at the root, at a node where $J_e$ is new, or at the later child of a split, and it ends at a dead-end.
Every node $x$ with $J_e\in E(\cJ_x)$ lies on exactly one path of $J_e$, and different paths end at different dead-ends.

\begin{definition}
The \emph{paths below} a node $z$ are the paths with at least one node below $z$, restricted to the subtree of $z$.
Each of them begins at $z$, at a start strictly below $z$, or at the later child of a split $(x,J_e)$ with $x\le z$, and ends at a dead-end $(x,J_e)$ with $x\le z$.
Let $P_z$ be the number of paths below $z$, which is also the number of dead-ends at the nodes below $z$.
\end{definition}

\begin{lemma}[Bounding paths]\label{lem:ends}
For every node $z$,
\begin{equation}\label{eq:ends}
P_z\le E_z+2\alpha\Bigl(|K_z|+\sum_{x\le z}|Y_x|\Bigr).
\end{equation}
Applying~\Cref{lem:volume}, we get $P_z\le3E_z$ for $\tau\ge3\alpha$.
\end{lemma}
\begin{proof}
There are at most $|E(\cJ_z)|\le2\alpha|K_z|$ starts at $z$.
Every other start below $z$ is a pair $(y,J_e)$ with $y<z$ and $J_e$ new at $y$.
Let $x\le z$ be the parent of $y$.
Since $e\subseteq K_y\subseteq K_x$ and $J_e\notin E(\cJ_x)$, the lifetime $J_e$ is present in $G_{\ell_y}$ or in $G_{r_y}$, but in neither $G_{\ell_x}$ nor $G_{r_x}$.
Hence, there are at most $E_z$ such starts, by \Cref{obs:midpoint}.
If $(x,J_e)$ is a split, then $e\subseteq K_{x_1}\cap K_{x_2}=Y_x$.
Since $\cJ_x$ has arboricity at most $2\alpha$, there are at most $2\alpha|Y_x|$ splits at $x$, and none at a leaf.
Summing over the nodes $x\le z$ proves the result.
\end{proof}

\subsection{Flips of the offline orientation versus reversals along links}\label{sec:flips}

Flips of the offline orientation happen in time, between $O_t$ and $O_{t+1}$;
let $F_z$ count the flips strictly inside $I_z$.
That is, $F_z$ counts pairs $(t,J_e)$ with $J_e\supseteq[t, t+1]$ and $\ell_z<t<r_z$ such that $O_{t+1}(J_e)\neq O_t(J_e)$.
Along a link, we must count instead the \emph{reversals} in the links (cf.~\Cref{def:system}).
That is, the number of lifetimes $J_e\in E(\cJ_x)\cap E(\cJ_y)$ for a link $(x,y)$,
where $o_x(J_e)\neq o_y(J_e)$.
This transfers to the read-off orientation in the following way.

\begin{definition}[Reversals of $o^{\ast}$]\label{def:flips-ostar}
A \emph{reversal of $o^{\ast}$} is a pair $\bigl((w,w'),J_e\bigr)$ of a link $(w,w')$ and a lifetime $J_e$ present in $G_{\ell_{w'}}$ or in $G_{r_{w'}}$ such that $o^{\ast}_w(J_e)\ne o^{\ast}_{w'}(J_e)$. For a node $z$, $R_z$ counts the reversals of $o^{\ast}$ on links in the subtree of $z$.
\end{definition}

The reversals of $o^{\ast}$ are those of $o$, together with reversals of lifetimes that do not continue along the link; the latter are few.
First, we show $F_z\leq 2R_z$.
The intuition is as follows.
If round $t$ flips a lifetime, the lifetime is reversed along some link of the tree path from the leaf of round $t-1$ to the leaf of round $t$.

\begin{lemma}[Offline flips versus link reversals]\label{lem:flips-in-time}
For every node $z$, $F_z\le2R_z$.
\end{lemma}
\begin{proof}
Let $J_e$ flip at round $t$, with $\ell_z<t<r_z$.
Let $a$ and $b$ be the leaves of rounds $t-1$ and $t$; both lie below $z$.
Then, $o^{\ast}_a(J_e)=O_t(J_e)\ne O_{t+1}(J_e)=o^{\ast}_b(J_e)$,
and thus some link $(w,w')$ on the tree path between $a$ and $b$
has $o^\ast_w(J_e)\ne o^\ast_{w'}(J_e)$;
this link lies below $z$.
Its child $w'$ contains exactly one of the rounds $t-1$ and $t$,
and thus, $t\in\{\ell_{w'},r_{w'}\}$.
Because $J_e\in G_t$, the pair $\bigl((w,w'),J_e\bigr)$ is a reversal below $z$, and we charge the flip to it. Choose one such link if there are several.
A reversal on $(w,w')$ is charged only by flips of $J_e$ in the rounds $\ell_{w'}$ and $r_{w'}$, therefore, at most twice.
The result follows.
\end{proof}

We now bound the number of reversals $R_z$ in terms of $c_z(o)$.

\begin{lemma}[Reversals along links versus reversals of the system]\label{lem:split}
Let $o$ be a system of $\Delta$-orientations. Then for every node $z$,
\begin{equation*}
R_z\le c_z(o)+E_z+P_z+2\Delta\sum_{x\le z}|Y_x|~.
\end{equation*}
\end{lemma}
\begin{proof}
Let $\bigl((w,w'),J_e\bigr)$ be a reversal below $z$, with $e=uv$.
By definition, $J_e$ is present in either $G_{\ell_{w'}}$ or $G_{r_{w'}}$.
Let $w''$ be the sibling of $w'$.
Two cases give no reversal (recall~\Cref{def:offline}).
If $e\cap K_{w'}=\varnothing$, then $o^{\ast}_{w'}(J_e)=o^{\ast}_w(J_e)$ by definition.
If $e\cap K_{w'}\ne\varnothing$ and $e\setminus K_w=\{v\}$, then by nesting, $e\setminus K_{w'}=\{v\}$, and therefore $o^{\ast}_{w'}(J_e)=v=o^{\ast}_w(J_e)$.

Now we only need to consider $e\subseteq K_w$ and $e\cap K_{w'}\ne\varnothing$.
We look first at two cases.
\begin{itemize}
\item $J_e\notin E(\cJ_w)$:
then $J_e$ is present in $G_{\ell_{w'}}$ or $G_{r_{w'}}$, but in neither $G_{\ell_w}$ nor $G_{r_w}$. By~\Cref{obs:midpoint}, there are at most $E_z$ such reversals.
\item $J_e\in E(\cJ_w)$ and $e\subseteq K_{w'}$: then $J_e\in E(\cJ_{w'})$, i.e., $J_e$ continues along $(w, w')$.
Hence, this is a reversal of $o$ and there are at most $c_z(o)$ of these.
\end{itemize}
One case remains: $J_e\in E(\cJ_w)$ and $e\cap K_{w'}=\{u\}$.
Then $o^\ast_{w'}(J_e)=v$ and the reversal implies $o_w(J_e)=u$.
There are two more cases to consider.
\begin{itemize}
\item If $u\in Y_w$, then $J_e$ is one of the at most $\Delta$ out-edges of $u$ in $o_w$. As $w$ has two child links, this gives at most $2\Delta|Y_w|$ reversals at $w$.
\item If $u\notin Y_w$, then $u\notin K_{w''}$.
Therefore, $e$ is not contained in either $K_{w'}$ or $K_{w''}$,
thus $(w,J_e)$ is a dead-end. Moreover, $o^{\ast}_{w''}(J_e)=u=o^{\ast}_w(J_e)$: directly if $v\in K_{w''}$, and by inheritance otherwise. Thus, the only reversal of $J_e$ at $w$ is on $(w,w')$, and there are at most $P_z$ such reversals.
\end{itemize}
The result follows by summing all cases.
\end{proof}

We combine the bounds into the following lemma.
\begin{lemma}\label{lem:o-flips}
Let $o$ be a system of $\Delta$-orientations.
Then, for every node $z$,
\begin{equation}
F_z\le 2R_z\le2c_z(o)+4E_z+4(\Delta+\alpha)\Bigl(|K_z|+\sum_{x\leq z}|Y_x|\Bigr)
\end{equation}
If $2\alpha\leq\Delta\leq\tau-\alpha$, applying~\Cref{lem:volume}, we get $F_z\le 2R_z\le2c_z(o)+16E_z$.
\end{lemma}
\begin{proof}
It follows directly from~\Cref{lem:flips-in-time,lem:split,lem:ends}.
\end{proof}

\section{Orienting the boundary graphs}\label{sec:boundary}

It suffices to orient the boundary graphs with small out-degree and few reversals. We do this greedily from the root down. 
Throughout, fix a history of arboricity at most $\alpha$, where $G_0$ need not be empty, its hierarchy with threshold $\tau\ge3\alpha$, its root $r$,
and an arbitrary order of $V$ for lifetimes outside $E(\cJ_r)$.

\subsection{Sweeps}

We describe the following general procedure for construction of a system of orientations.
First, we make a general observation for the hierarchy,
that follows directly from nesting and~\Cref{def:boundarygraph}.

\begin{observation}\label{obs:jx-arboricity}
For every node $x$, $\cJ_x$ has arboricity at most $2\alpha$.
For $y$ a child of $x$,
$\cJ_y\setminus\cJ_x\subseteq G_{m_x}$,
which has arboricity at most $\alpha$.
\end{observation}

We define the sweep.
The input is a threshold $2\beta\alpha\geq 4\alpha$ and a \emph{rule}. Here $\beta\ge2$ is an integer, as in \Cref{alg:sweep}.
A vertex $v$ is \emph{overfull} at $x$ if its out-degree in
$\cJ_x$ exceeds $2\beta\alpha$,
and \emph{underfull} if it is strictly less than $2\beta\alpha$.
Given an orientation of $\cJ_x$ with an overfull vertex, the rule chooses an overfull vertex $v$ and flips some lifetimes of $\cJ_x$
to reduce the out-degree of $v$ in $\cJ_x$.
All overfull vertices belong to $K_x$.
See~\Cref{alg:sweep}.

\begin{algorithm}[ht]
\caption{Sweep}\label{alg:sweep}
\begin{algorithmic}[1]
\renewcommand{\algorithmicrequire}{\textbf{Input:}}
\renewcommand{\algorithmicensure}{\textbf{Output:}}
\Require the hierarchy, an integral parameter $\beta\geq 2$, and a rule
\Ensure a system $o=\{o_x\}$
\State Orient $\cJ_r$ with out-degree at most $2\alpha$.
\Comment{yields $o_r$;~\Cref{obs:jx-arboricity}}
\For{every node $y$ with parent $x$, from the root down}
  \State $o_y(J_e)\gets o_x(J_e)$ for every $J_e\in\cJ_x\cap\cJ_y$
    \Comment{inherit from the parent}
  \State Orient $\cJ_y\setminus\cJ_x$ with out-degree at most $\alpha$.
    \Comment{\Cref{obs:jx-arboricity}}
  \State{$\triangleright$~out-degree of every vertex is at most $2\beta\alpha + \alpha$.}
  \While{some $v$ has $\deg^+(o_y,v)>2\beta\alpha$}
    \State Apply the rule to $o_y$, choosing $v$ as specified by the rule. \Comment{flips at $y$}
  \EndWhile
\EndFor
\State \Return $o$
\end{algorithmic}
\end{algorithm}

We consider two rules.
For a history starting empty, the first rule (\Cref{sec:repair})
already gives us $O(1+\log\log H)$ amortized flips per update for $H\ge2$.
This rule is analogous to the batch out-degree reduction of Hiken and Wein~\cite{HikenW26}.
The second rule (\Cref{sec:reset})
will be useful in the next section to build a recursive scheme.
This rule applies the resets of Brodal and Fagerberg~\cite{BrodalF99} when walking down the tree.
\begin{itemize}
\item \emph{Repair:} The rule reverses a shortest path of
out-edges in $\cJ_x$ from an overfull vertex to an underfull vertex.
\item \emph{Resets:} The rule flips all out-edges in $\cJ_x$ of the least overfull vertex, and we require $\beta\geq 4$.
\end{itemize}

A \emph{flip} at $y$ is a change of tail made by the rule at $y$.
Flips happen inside a node; they are neither reversals nor flips of the offline orientation.
Let $\cF_z$ count the number of flips at the proper descendants of $z$.
\begin{lemma}[Reversals need flips]\label{lem:reversals-flips}
If $J_e\in\cJ_x\cap\cJ_y$ for a link $(x,y)$ and $o_x(J_e)\ne o_y(J_e)$, then the sweep flips $J_e$ at $y$. Hence, $c_z(o)\le\cF_z$ for every node $z$.
\end{lemma}
\begin{proof}
$J_e$ gets the tail $o_x(J_e)$ at $y$, and only the rule changes it.
\end{proof}

\subsection{Repair sweep}\label{sec:repair}

We give a rule inspired by Hiken and Wein~\cite{HikenW26},
with appropriate modifications to our setting.
If there is an overfull vertex, we apply the following rule.
\begin{quote}
\textsc{Repair} at $y$:
choose a shortest path $v_0\to\cdots\to v_k$ among all paths of out-edges in $\cJ_y$ from an overfull vertex $v_0$ to an underfull vertex $v_k$ (ties broken arbitrarily), and flip its lifetimes one by one, starting with $v_{k-1}v_k$.
\end{quote}
All these vertices are in $K_y$, by definition of $\cJ_y$ .
The \emph{excess} of a vertex $v$ at $y$ is $(\deg^+_{o_y}(v)-2\beta\alpha)_+$,
and $\Phi_y=\sum_{v\in V}(\deg^+_{o_y}(v)-2\beta\alpha)_+$. We use $\Phi_y$ for the initial total excess, before the repair loop at $y$.
We bound the number of flips in the loop.
The proof is a variation of the analogous construction in~\cite{HikenW26}.
\begin{lemma}[Generalized repair of~\cite{HikenW26}]\label{lem:repair-node}
If $\Phi_y>0$, then repeatedly applying the repair rule ends with out-degree at most $2\beta\alpha$ in $o_y$, after at most
\begin{equation*}
\Phi_y\Bigl(1+\log_\beta\Bigl(\frac{3\alpha|K_y|}{\Phi_y}\Bigr)\Bigr)~\text{flips.}
\end{equation*}
\end{lemma}
\begin{proof}
Before the repair loop, each vertex has out-degree at most $2\beta\alpha+\alpha$ by the sweep. Hence $(\deg^+_{o_y}(v)-2\beta\alpha)_+\leq\alpha$
and $\Phi_y\leq \alpha|K_y|$.
Consider a shortest path
$v=v_0\to\cdots\to v_k$ from an overfull to an underfull vertex.
Reversing this path lowers the
out-degree of $v_0$ by one and raises the out-degree of $v_k$ by one,
to at most $2\beta\alpha$, with all other out-degrees staying the same.
Hence, the excess drops by one, and no vertex gains excess.

Let $\varphi$ be the current
excess and $W$ the set of overfull vertices.
Since no vertex gains excess, each vertex still has excess at most $\alpha$, so $|W|\ge\varphi/\alpha$.
Let $B_i$ be the set of vertices reached from $W$ by at most $i$ out-edges. If
$B_i$ contains no underfull vertex, each vertex of $B_i$ has at least $2\beta\alpha$
out-edges, all with both endpoints in $B_{i+1}$. As $\cJ_y$ has arboricity at
most $2\alpha$, this gives $2\beta\alpha|B_i|<2\alpha|B_{i+1}|$, so
$|B_{i+1}|>\beta|B_i|$. As $B_i\subseteq K_y$, this growth must reach an underfull vertex. The shortest such path has length at most
$1+\log_\beta(\alpha|K_y|/\varphi)$.

There are at most $\Phi_y$ paths, one for each
$\varphi=\Phi_y,\dots,1$.
Summing them gives the bound:
$\sum_{\varphi=1}^{\Phi_y}(1+\log_\beta(\alpha|K_y|/\varphi))=
\Phi_y+\log_\beta((\alpha|K_y|)^{\Phi_y}/\Phi_y!)\leq
\Phi_y+\Phi_y\log_\beta(3\alpha|K_y|/\Phi_y)$,
where the last inequality
uses $\Phi_y!\ge(\Phi_y/3)^{\Phi_y}$.
\end{proof}

\begin{lemma}[Excess]\label{lem:excess}
$\sum_{y<z}\Phi_y\le E_z$ for every node $z$.
\end{lemma}
\begin{proof}
The inherited orientation at $y$ has out-degree at most $2\beta\alpha$. Each lifetime of $\cJ_y\setminus\cJ_x$, where $x$ is the parent of $y$, adds at most one to the excess.
Such a lifetime has both endpoints in $K_y\subseteq K_x$,
and therefore it is in neither
$G_{\ell_x}$ nor $G_{r_x}$, but it is present in $G_{\ell_y}$ or $G_{r_y}$.
The result follows by~\Cref{obs:midpoint}.
\end{proof}

\begin{lemma}[Reversals of repair]\label{lem:repair}
The repair sweep gives a system $o$ of $2\beta\alpha$-orientations over a hierarchy, and for every node $z$ of
height $h$,
\begin{equation*}
\cF_z\le E_z\bigl(1+\log_\beta(1+3h)\bigr).
\end{equation*}
\end{lemma}
\begin{proof}
First, each node $y<z$ with $\Phi_y>0$ performs at most $\Phi_y(1+\log_\beta(3\alpha|K_y|/\Phi_y))$ flips, by~\Cref{lem:repair-node}.
Let $\Phi=\sum_{y<z}\Phi_y$. If $\Phi=0$, there are no repair flips below $z$. Otherwise, by \Cref{lem:excess}, we have $\Phi\leq E_z$,
and by~\Cref{lem:volume} we can also bound
\begin{equation*}
\alpha\sum_{y<z}|K_y|\leq \frac{2\alpha}{\tau-\alpha}\sum_{y<z} E_y\le \sum_{y<z} E_y\leq h E_z~.
\end{equation*}
Summing over nodes with $\Phi_y>0$ and applying Jensen's inequality with weights $\Phi_y/\Phi$:
\begin{align*}
\sum_{\substack{y<z\\\Phi_y>0}}\Phi_y\left(1+\log_\beta\left(1+\frac{3\alpha|K_y|}{\Phi_y}\right)\right)
&\leq\Phi\left(1+\log_\beta\left(1+\frac{3\alpha\sum_{y<z}|K_y|}{\Phi}\right)\right)\\
&\leq \Phi\left(1+\log_\beta\left(1+\frac{3hE_z}{\Phi}\right)\right)\\
&\leq E_z\left(1+\log_\beta\left(1+3h\right)\right).
\end{align*}
The last inequality uses that $x(1+\log_\beta(1+3hE_z/x))$ is increasing for $x>0$.
\end{proof}

For $H\ge2$ and constant $\beta$, applying the lemma with $h\le\lceil\log H\rceil$ gives $\cF_z=O(E_z(1+\log\log H))$.
For an empty-start history, choose $\tau=(1+2\beta)\alpha$; then~\Cref{lem:reversals-flips} and~\Cref{thm:offline} give the same asymptotic bound on flips of the offline orientation strictly inside $I_z$.
Using~\Cref{obs:high-nodes} gives $O(\log\log n)$ amortized flips per update for $O(\alpha)$-orientations of simple graphs (for $n\ge4$).

\subsection{Reset sweep}\label{sec:reset}

Repair is tied to the hierarchy it runs on: its bound comes from the excess and from the volume of the cores.
We give a different rule inspired by the threshold resets
of Brodal and Fagerberg~\cite{BrodalF99}, using hierarchy depth instead of time.
\begin{quote}
\textsc{Reset} of $v$ at $y$: Flip all its out-edges in $\cJ_y$.
\end{quote}
A reset happens at out-degree more than $2\beta\alpha$,
therefore, it flips more than $2\beta\alpha$ lifetimes.
First, we show that this rule terminates.

\begin{lemma}[Resets end]\label{lem:resets-end}
The reset sweep terminates for every node and gives a system of $2\beta\alpha$-orientations.
\end{lemma}
\begin{proof}
Take any $2\alpha$-orientation $o_y'$ of $\cJ_y$ for comparison.
A reset of $v$ at $y$ flips $f>2\beta\alpha>4\alpha$ lifetimes $J_e$ with $o_y(J_e)=v$, at most $2\alpha$ of which have $o_y'(J_e)=v$.
Therefore, the number of lifetimes $J_e$ with $o_y(J_e)\neq o_y'(J_e)$ decreases by at least $f-4\alpha>0$.
The rule stops only when no vertex is overfull.
\end{proof}

The proof of \Cref{lem:resets-end} compares the sweep at a single node with another orientation of $\cJ_y$.
We now compare it at all nodes at once with another system $o'$, which we call the \emph{reference}.
Let $\bar o_y$ be the orientation $o_y$ at Line~5 in~\Cref{alg:sweep}, i.e., before the rule is first applied at $y$. At the root, set $\bar o_r=o_r$.
A lifetime $J_e\in E(\cJ_y)$ \emph{arrives} at $y$ with tail $\bar o_y(J_e)$.
For a node $z$, let $\mathcal N_z(o')$ count the arrivals below $z$ with a tail other than in the reference that are not inherited from a parent with the same reference tail.
Explicitly, $\mathcal N_z(o')$ is the number of pairs $(y,J_e)$ with $\bar o_y(J_e)\ne o'_y(J_e)$ such that the path of $J_e$ below $z$ through $y$ does not reach $y$ from a node $x$ with $o'_x(J_e)=o'_y(J_e)$.

This is the argument of Brodal and Fagerberg~\cite{BrodalF99} behind \Cref{thm:bf}, with depth in place of time.
They count the edges whose direction differs from an offline orientation sequence.
A reset lowers this number by a constant fraction of its flips whenever the reset vertex has small out-degree in the offline sequence, and the number grows only where the offline sequence flips an edge or inserts one.
In the sweep, a continuing lifetime inherits its tail along a link before any reset. Along each path below $z$, new disagreements on arrival can arise only at its start or where the reference changes its tail; these are the pairs counted by $\mathcal N_z(o')$.

\begin{lemma}[Comparison lemma]\label{lem:comparison}
Let $o'$ be a system of orientations such that, whenever the reset sweep resets a vertex $v$ at a node $y$, the out-degree of $v$ in $o'_y$ is at most $\beta\alpha/2$.
Then, for every node $z$, the reset sweep makes at most $2\mathcal N_z(o')$ flips at the nodes $y\le z$.
\end{lemma}
\begin{proof}
For two orientations $o_y$ and $o_y'$ of $\cJ_y$, let $\dist(o_y, o_y')$ be the number of lifetimes on which they differ.
A reset of $v$ at $y$ flips $f>2\beta\alpha$ lifetimes, and at most $\beta\alpha/2<f/4$ of them have tail $v$ in $o'_y$.
Among the flipped lifetimes, exactly these now have a tail other than in $o'_y$, and hence the reset lowers the distance to $o'_y$ by at least $f-\beta\alpha>f/2$.
Thus, the number of flips at $y$ is at most $2\cdot(\dist(\bar o_y,o'_y)-\dist(o_y,o'_y))$.
Let $J_e$ be counted in $\dist(\bar o_y,o'_y)$ for a node $y\le z$, but not in $\mathcal N_z(o')$.
Then $J_e$ continues along the link $(x,y)$ from the parent $x\le z$ of $y$, with $o'_x(J_e)=o'_y(J_e)$, and $y$ is not the later child of a split $(x,J_e)$.
Since $\bar o_y(J_e)=o_x(J_e)$, the lifetime $J_e$ is counted in $\dist(o_x,o'_x)$, and the pair $(x,J_e)$ determines $y$.
Therefore,
\begin{equation*}
\sum_{y\le z}\dist(\bar o_y,o'_y)\le\mathcal N_z(o')+\sum_{x\le z}\dist(o_x,o'_x)~.
\end{equation*}
Summing the bound over all nodes $y\le z$ gives the result.
\end{proof}

\begin{corollary}[As good as any system]\label{cor:resets}\label{lem:reference}
Let $\beta\geq 4$, and let $o$ be the system given by the reset sweep.
For every node $z$ and every system $o'$ of $(\beta\alpha/2)$-orientations,
\begin{equation*}
c_z(o)\le\cF_z\le 2\bigl(c_z(o')+P_z\bigr).
\end{equation*}
\end{corollary}
\begin{proof}
The first inequality is \Cref{lem:reversals-flips}.
The second follows from \Cref{lem:comparison}, since $\mathcal N_z(o')\le c_z(o')+P_z$: every pair that it counts lies at the first node of one of the $P_z$ paths below $z$, or is a reversal of $o'$ on a link below $z$.
\end{proof}

Therefore, a single run of the reset sweep is, at every node simultaneously, as good as any system of $(\beta\alpha/2)$-orientations, up to the factor $2$ and the additive $P_z\le3E_z$.

\subsection{Reading depth as time}\label{sec:moves}

Below a node $z$ of height $h$, repair makes $\cF_z\le E_z(1+\log_\beta(1+3h))$ flips (\Cref{lem:repair}): its cost grows with the height of the hierarchy it runs on.
The reset sweep makes $\cF_z\le2(c_z(o')+P_z)$ flips for every system $o'$ of $(\beta\alpha/2)$-orientations (\Cref{cor:resets}): its cost depends only on the reversals of the reference and the number of paths.
It therefore suffices to find references with few reversals, and these may come from hierarchies of much smaller height.
Such references give a vertex several names at one node, and hence we first let the reset sweep run on names.

Suppose that, in advance, each endpoint of each lifetime of $\cJ_y$ receives a \emph{name} at $y$, such that different vertices get different names.
Then $\cJ_y$ becomes a graph on names, in which every lifetime joins the names of its endpoints at $y$.
This graph still has arboricity at most $2\alpha$: splitting vertices into names preserves each forest of a forest decomposition.
The tail of a lifetime is still a vertex; along a link, the name of its tail may change without changing the tail itself.
The out-degree of a name in an orientation of $\cJ_y$ is the number of lifetimes with their tail at this name.
The \emph{reset sweep on names} uses out-degrees of names: a name is overfull if its out-degree exceeds $2\beta\alpha$, and a reset of a name flips all the lifetimes with their tail at it.
On names, the out-degree before the loop can exceed $2\beta\alpha+\alpha$
(Line~5 of \Cref{alg:sweep}), because several names at $x$
may become one name at $y$, but the reset sweep never uses this bound.

\begin{lemma}[Reset sweep on names]\label{lem:names-sweep}\label{rem:split}
For all names given in advance, \Cref{lem:reversals-flips,lem:resets-end,lem:comparison} hold for the reset sweep on names, with out-degrees of names in place of out-degrees of vertices.
In particular, a vertex with $k$ names at $y$ has out-degree at most $2k\beta\alpha$ in $o_y$.
\end{lemma}
\begin{proof}
The proofs of these lemmas use only that each $\cJ_y$ has arboricity at most $2\alpha$, and that a continuing lifetime inherits its tail along a link before any reset.
Both hold on names, while reversals and $\mathcal N_z(o')$ still compare tails.
The out-degree of a vertex is the sum of the out-degrees of its names.
\end{proof}

Read the subtree of a node $z$ of height $h$ by depth.
A vertex $v\in Y_x$ lies in the cores of both children of $x$; give it a new name in the later child $x_2$, and keep its name otherwise.
Then the boundary graphs at one depth below $z$ share no names, and their union, on names, has arboricity at most $2\alpha$.
These unions form a history of $h+1$ rounds, starting from the empty graph, the \emph{linearization} below $z$, whose hierarchy has height $\ceil{\log(h+1)}$.
For $h\ge2$, repair on this hierarchy, read off by \Cref{thm:offline} with threshold chosen as above for the arboricity of the linearization, orients the linearization with $O(1+\log\log h)$ amortized flips per update.
Taken at the depth of a node $x$, this orientation directs every lifetime of $\cJ_x$, and hence it is a system with out-degree $O(\alpha)$ per name.
It reverses a lifetime on a link only where the orientation of the linearization flips it, or where an endpoint of the lifetime gets a new name, since the linearization then deletes the lifetime and inserts it again.
The reset sweep on names can use this system as a reference, but \Cref{lem:comparison} also charges disagreements at the starts of paths.

Renaming is the only obstacle: every lifetime that follows $v\in Y_x$ into $x_2$ is deleted and inserted again, and there can be far more than $E_z$ of them.

In \Cref{sec:linearization}, we let the reference follow the orientation of the linearization on some pieces only, keeping on the others the direction with which they arrive. This avoids paying for every renaming while retaining histories of insertions and deletions.

\section{Linearization}\label{sec:linearization}

This section makes the linearization precise (\Cref{sec:moves}) and turns it into a recursion on the height.
First, we define a \emph{feasible triple} that encodes whether there exists a system at a given height with low out-degree and using few reversals;
we will use this system for comparison in~\Cref{lem:reference}.
Next, we introduce a \emph{naming} that splits each vertex into copies, different at different nodes at a level; with this we can read depth as time over the naming.
Here we use the fact that a round may contain several updates, so $E_z$ may exceed $|I_z|$.
The \emph{transfer lemma} bounds the flips of the sweep of a naming by $O(1+\rho)$ times the number of \emph{pieces}, the maximal parts of paths on which both names stay the same, apart from pieces that cost nothing. Here $\rho$ is the reversal rate of the feasible triple used for comparison.

Of two natural namings, one cuts the paths into few pieces, and the other gives a vertex few names at a node, but neither does both.
The \emph{naming step} combines them, one side of each lifetime at a time, in a ladder of four reset sweeps, and obtains a feasible triple at height $h$ from one at height $\ceil{\log(h+1)}$.
Iterating it, starting at the feasible result of~\Cref{sec:repair},
gives feasible triples at every height, with a reversal rate that depends on the height only through iterated logarithms.

\subsection{Feasible triples}\label{sec:feasible}

A \emph{system below} a node $z$ is an orientation $o_x$ of $\cJ_x$ for every $x\le z$.

\begin{definition}[Feasible triple]\label{def:feasible}
Let $\delta\ge1$ and $\rho\ge0$ be an integer and a real, respectively, and let $h\ge0$ be an integer.
The triple $(\delta,h,\rho)$ is \emph{feasible} if the following holds for every integer $\alpha\ge1$.
For every history of arboricity at most $\alpha$, its hierarchy with any threshold $\tau\ge(1+2\delta)\alpha$, and every node $z$ at a level at most $h$, there is a system $o$ below $z$ such that
\begin{enumerate}[label=(\roman*)]
\item every vertex has out-degree at most $2\delta\alpha$ in $o_x$, for every $x\le z$, and
\item $c_y(o)\le\rho E_y$, for every $y\le z$.
\end{enumerate}
\end{definition}

For example, $(1,h,2h)$ is feasible: orient each boundary graph independently with out-degree at most $2\alpha$. For every $y\le z$, each reversal below $y$ is charged to a lifetime of a proper descendant $x$ of $y$. By the arboricity of $\cJ_x$ and~\Cref{lem:volume},
\begin{equation*}
c_y(o)\le\sum_{x<y}|E(\cJ_x)|\le2\alpha\sum_{x<y}|K_x|\le2hE_y,
\end{equation*}
where the last inequality uses $\tau\ge3\alpha$ and $\sum_{x<y}E_x\le hE_y$. The repair sweep improves this linear dependence on $h$ to a logarithmic one.

\begin{observation}[Repair triples]\label{obs:repair-triple}
By \Cref{lem:repair}, the triple $\bigl(\beta,h,1+\log_\beta(1+3h)\bigr)$ is feasible for every integer $\beta\ge2$ and every integer $h\ge0$.
\end{observation}

A feasible system below a node serves as the reference in \Cref{lem:reference}, where levels $h\le\ceil{\log(\alpha n)}$ suffice by \Cref{obs:high-nodes}.
Within this section, feasible triples are used to orient short histories.

\begin{remark}[Using feasible triples]\label{rem:feasible}
If $(\delta,h,\rho)$ is feasible, then every history $G_0=\varnothing,G_1,\dots,G_H$ with $1\le H\le2^h$ and of arboricity at most $\alpha$ has orientations of $G_0,\dots,G_H$ with out-degree at most $(1+4\delta)\alpha$ and at most $2\rho+16$ times as many flips in total as updates.
Repeat $G_H$ until the history has $2^{\ceil{\log H}}$ rounds, which adds no update.
Build the hierarchy with threshold $\tau=(1+2\delta)\alpha$.
Its root $r$ lies at a level at most $h$, and therefore has a system below it with out-degree at most $2\delta\alpha$ and at most $\rho E_r$ reversals in total. \Cref{thm:offline} with $\Delta=2\delta\alpha$, which satisfies $2\alpha\le\Delta=\tau-\alpha$, turns this system into the orientations.
\end{remark}

\subsection{Naming and the transfer lemma}\label{sec:transfer}

A linearization makes each level below a node one graph of a history, formed from the union of the boundary graphs at that level.
Each boundary graph has arboricity at most $2\alpha$, but two of them may share a vertex, since a vertex of $Y_x$ lies in the cores of both children of $x$.
To fix this, we introduce a \emph{naming}, as in~\Cref{sec:moves}.

\begin{definition}[Naming]\label{def:naming}
A \emph{naming} gives, at every node $x$, a \emph{name} to each endpoint of each lifetime of $\cJ_x$, in advance, such that different vertices get different names and no name is given at two nodes at the same level.
\end{definition}

A naming therefore splits each vertex into copies, with different copies at different nodes at the same level.
The \emph{sweep} of a naming with parameter $\beta$ is the reset sweep in which the names are the copies of the vertices (cf. \Cref{rem:split}).

\begin{definition}[Pieces]\label{def:pieces}
For a naming, a \emph{piece} of a lifetime is a maximal part of one of its paths on which the names of both endpoints stay the same.
The lifetime is \emph{cut} at each link between two of its pieces.
The pieces \emph{below} a node $z$ are the pieces of the paths below $z$.
\end{definition}

\begin{figure}[ht]
\centering
\begin{tikzpicture}[x=1cm,y=1cm,font=\footnotesize,
  nd/.style={circle,fill=black,inner sep=1.1pt},
  nd2/.style={circle,fill=teal!70!black,inner sep=1.5pt},
  bt/.style={draw=teal!70!black,fill=teal!8,rounded corners=2pt,text width=2.15cm,align=center,minimum height=0.5cm,font=\scriptsize},
  pd/.style={draw=gray!60,dashed,rounded corners=2pt,text width=2.15cm,align=center,minimum height=0.5cm,font=\scriptsize,text=gray},
  lv/.style={fill=gray!12,rounded corners=3pt}]
 \foreach \i in {0,...,4} \fill[lv] (-0.1,-0.9*\i-0.27) rectangle (4.1,-0.9*\i+0.27);
 \foreach \i in {0,...,4}{
   \pgfmathtruncatemacro{\n}{2^\i-1}
   \foreach \j in {0,...,\n}{
     \pgfmathsetmacro{\xx}{(\j+0.5)*4/2^\i}
     \node[nd] (n\i-\j) at (\xx,-0.9*\i) {};
   }
 }
 \foreach \i in {0,...,3}{
   \pgfmathtruncatemacro{\n}{2^\i-1}
   \pgfmathtruncatemacro{\ii}{\i+1}
   \foreach \j in {0,...,\n}{
     \pgfmathtruncatemacro{\a}{2*\j}\pgfmathtruncatemacro{\b}{2*\j+1}
     \draw (n\i-\j)--(n\ii-\a) (n\i-\j)--(n\ii-\b);
   }
 }
 \foreach \i in {0,...,4}{
   \pgfmathtruncatemacro{\l}{4-\i}
   \node[anchor=east,gray!70!black] at (-0.15,-0.9*\i) {level $\l$};
 }
 \node[above left=1pt] at (n0-0) {$z$};
 \node[anchor=south] at (2,0.45) {the hierarchy below $z$};
 \draw[gray!60,line width=4.5pt,opacity=0.35,line cap=round] (n0-0.center)--(n1-0.center);
 \draw[orange!80!red,line width=4.5pt,opacity=0.4,line cap=round] (n1-0.center)--(n2-1.center)--(n3-2.center);
 \draw[gray!60,line width=4.5pt,opacity=0.35,line cap=round] (n3-2.center)--(n4-5.center);
 \foreach \p/\q in {n0-0/n1-0,n3-2/n4-5}
   \draw[magenta,very thick] ($(\p)!0.5!(\q)+(-0.12,-0.07)$)--($(\p)!0.5!(\q)+(0.12,0.07)$);
 \node[orange!80!black,font=\scriptsize] at (1.35,-1.25) {$P$};
 \node[magenta!80!black,font=\scriptsize\bfseries] at ($(n0-0)!0.5!(n1-0)+(-0.3,-0.12)$) {a};
 \node[magenta!80!black,font=\scriptsize\bfseries] at ($(n3-2)!0.5!(n4-5)+(-0.3,0.05)$) {b};
 \node[anchor=north west,font=\scriptsize,align=left,text width=5.4cm] at (-1.3,-4.1) {\textcolor{magenta!80!black}{\textbf{Cuts}} (a, b) are where the name of an endpoint of $J_e$ changes.\\
  Between two cuts both names are constant: a piece.};
 \node[pd] (s0) at (6.6,0.9) {$G'_0=\varnothing$};
 \foreach \i in {0,...,4}{
   \pgfmathtruncatemacro{\t}{\i+1}
   \draw[->,>=stealth,gray!70!black] (4.2,-0.9*\i)--(5.23,-0.9*\i);
   \node[bt] (s\t) at (6.6,-0.9*\i) {$G'_{\t}$};
 }
 \foreach \t in {6,7,8} \node[pd] (s\t) at (6.6,-0.9*\t+0.9) {$G'_{\t}=G'_5$};
 \node[anchor=south,align=center] at (6.6,1.25) {the linearization:\\one graph per level};
 \draw[orange!80!red,line width=4.5pt,opacity=0.6,line cap=round] (5.35,-0.9)--(5.35,-2.7);
 \node[orange!80!black,font=\scriptsize] at (5.35,-3.1) {$P$};
 \draw[gray!75,line width=4.5pt,opacity=0.8,line cap=round] (5.35,0.08)--(5.35,-0.08);
 \draw[gray!75,line width=4.5pt,opacity=0.8,line cap=round] (5.35,-3.52)--(5.35,-3.68);
 \foreach \m in {0,...,7}{
   \pgfmathtruncatemacro{\mm}{\m+1}
   \node[nd2] (l\m) at (8.35,0.45-0.9*\m) {};
   \draw[teal!50,thin] (s\m.east)--(l\m) (s\mm.east)--(l\m);
 }
 \foreach \k in {0,...,3}{
   \pgfmathtruncatemacro{\a}{2*\k}\pgfmathtruncatemacro{\b}{2*\k+1}
   \node[nd2] (p\k) at (9.05,-1.8*\k) {};
   \draw[teal!70!black,thick] (l\a)--(p\k) (l\b)--(p\k);
 }
 \node[nd2] (q0) at (9.75,-0.9) {};
 \node[nd2] (q1) at (9.75,-4.5) {};
 \draw[teal!70!black,thick] (p0)--(q0) (p1)--(q0) (p2)--(q1) (p3)--(q1);
 \node[nd2] (rt) at (10.45,-2.7) {};
 \draw[teal!70!black,thick] (q0)--(rt) (q1)--(rt);
 \node[anchor=west,teal!60!black] at (10.55,-2.7) {root};
 \node[anchor=south,align=center,teal!60!black] at (10.1,1.25) {its hierarchy,\\of height $\ceil{\log(h+1)}=3$};
 \node[anchor=north west,teal!60!black,font=\scriptsize,align=left] at (8.3,-6.4) {leaves: the rounds $[t,t+1)$};
\end{tikzpicture}
\caption{The linearization below a node $z$ at level $h=4$.
\emph{Left:} a path of a lifetime $J_e$ is cut where the name of one of its endpoints changes (a, b), and the piece $P$ has a node at each of the levels $3,2,1$.
\emph{Middle:} after $G'_0=\varnothing$, the linearization has one graph $G'_t$ for each level $h+1-t$, from $z$ down. It is padded with copies of $G'_5$ to $2^{\ceil{\log(h+1)}}=8$ rounds, as in \Cref{rem:feasible}.
Each piece is one lifetime, present in the graphs of its levels: $P$ in $G'_2,G'_3,G'_4$.
\emph{Right:} the hierarchy of the linearization has height $\ceil{\log(h+1)}$, and a feasible triple at this height orients it.}
\label{fig:linearization}
\end{figure}
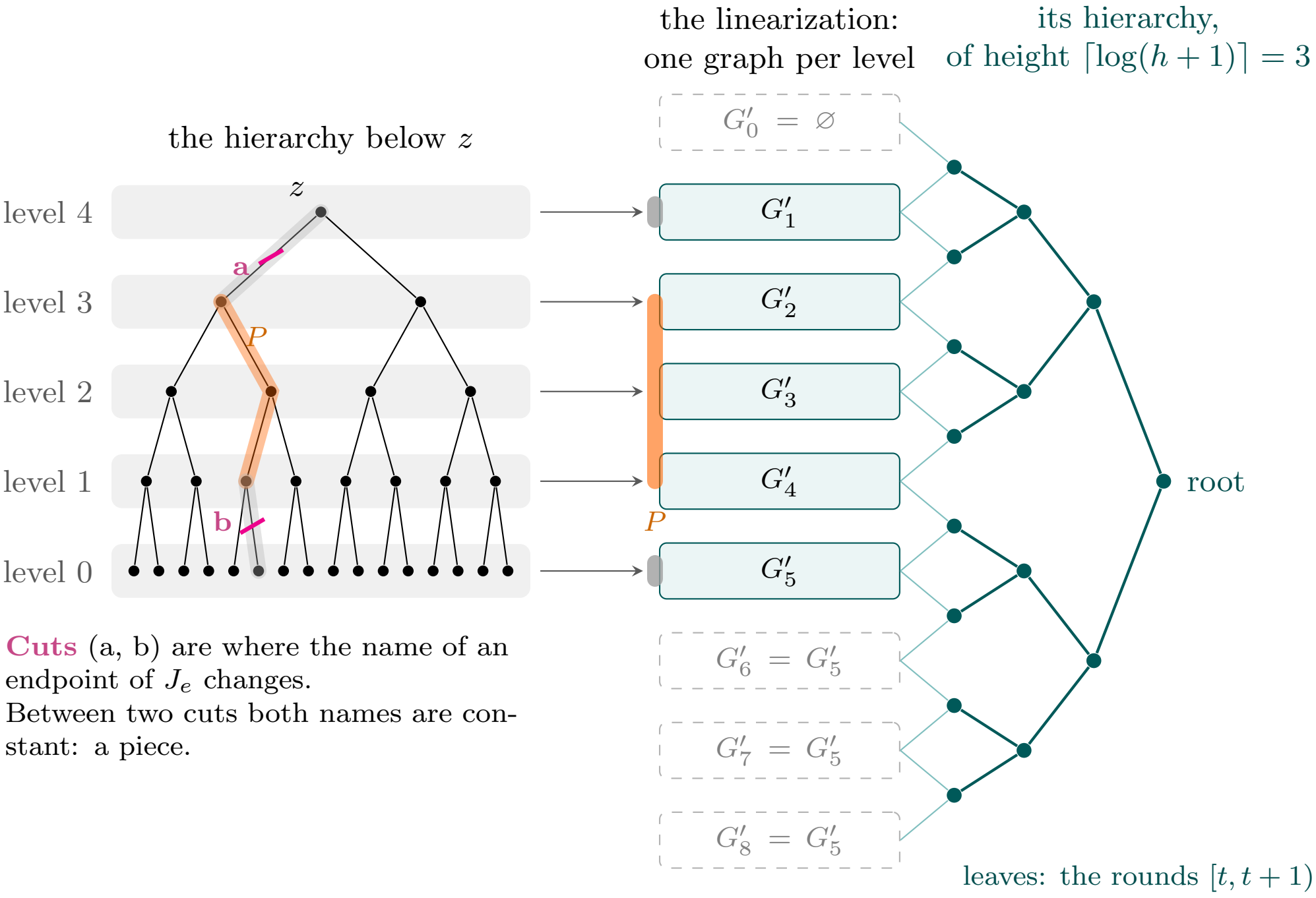

\begin{definition}[Linearization]\label{def:linearization}
Let $z$ be a node at level $s$, and let $\mathcal{P}$ be a set of pieces below $z$ of a given naming.
The \emph{linearization} of $\mathcal{P}$ is the history $G'_0,G'_1,\dots,G'_{s+1}$ with $G'_0=\varnothing$, in which, for $1\le t\le s+1$:
\begin{itemize}
\item the vertices of $G'_t$ are the names given at the nodes $x$ at level $s+1-t$ with $x\le z$;
\item the edges of $G'_t$ are the pieces in $\mathcal{P}$ through these nodes, and a piece of a lifetime $J_e$ joins the names that the endpoints of $J_e$ have on it.
\end{itemize}
See \Cref{fig:linearization}.
\end{definition}

A piece is present exactly in the graphs of its levels.
Hence, it is one lifetime of the linearization, which has at most $2|\mathcal{P}|$ updates.
Here we use that a round of a history may contain many updates, and hence that $E_x$ may exceed $|I_x|$.
No name is given at two nodes at one level, and therefore $G'_t$ is a disjoint union of subgraphs of the boundary graphs at level $s+1-t$, with each vertex split into its names.
Hence the linearization has arboricity at most $2\alpha$.
Like a boundary graph, it may contain two lifetimes of the same edge at the same time.

The transfer lemma compares the sweep of a naming with a reference in two parts.
On a set $\mathcal{P}$ of pieces, the reference orients the linearization of $\mathcal{P}$ by a feasible triple at height $\ceil{\log(h+1)}$, and it costs $O((1+\rho)|\mathcal P|)$ flips in total.
On every other piece, the reference keeps the arriving tail of the lifetime throughout the piece, so the piece contributes nothing to the comparison bound.

\begin{lemma}[Transfer]\label{lem:transfer}
Let $(\delta,\ceil{\log(h+1)},\rho)$ be feasible, let the integer $\beta\ge40\delta$, and run the sweep of a naming with parameter $\beta$ on the hierarchy of a history of arboricity at most $\alpha$.
Let $z$ be a node at a level at most $h$, let $\mathcal{P}$ be a set of pieces below $z$, and let $o$ be a system below $z$ such that, on the other pieces below $z$,
\begin{enumerate}[label=(\roman*)]
\item $o$ gives the lifetime of each piece, at all its nodes, the tail with which the piece arrives at its first node, and
\item at every node $x\le z$, every name has out-degree at most $\beta\alpha/4$ in $o_x$ on the pieces outside $\mathcal P$.
\end{enumerate}
Then the sweep has $\cF_z\le (8\rho+66)|\mathcal{P}|$.
\end{lemma}
\begin{proof}
Let $s\le h$ be the level of $z$.
The linearization of $\mathcal{P}$ has $s+1\le2^{\ceil{\log(h+1)}}$ rounds after $G'_0=\varnothing$, arboricity at most $2\alpha$, and at most $2|\mathcal{P}|$ updates.
Since feasibility holds for every arboricity (\Cref{def:feasible}), \Cref{rem:feasible} applies with $2\alpha$ in place of $\alpha$: the linearization has orientations $O'_t$ of $G'_t$ with out-degree at most $(1+4\delta)2\alpha\le10\delta\alpha$ and at most $(4\rho+32)|\mathcal{P}|$ flips in total.

Let the reference $o'$ give a piece in $\mathcal{P}$, at its node at level $s+1-t$, its tail in $O'_t$, and every other piece its tail in $o$.
The out-edges of a name in $O'_t$ are pieces through the one node at level $s+1-t$ at which this name is given.
Hence, at a node $x\le z$, a name has out-degree at most $10\delta\alpha\le\beta\alpha/4$ in $o'_x$ on the pieces in $\mathcal{P}$, and at most $\beta\alpha/4$ on the others by assumption.
\Cref{lem:comparison} therefore applies.
Every pair counted in $\mathcal N_z(o')$ lies at the first node of a piece, or is a reversal of $o'$ on a link inside a piece.
By assumption, a piece outside $\mathcal P$ arrives at its first node with its tail in $o'$, and $o'$ does not reverse its lifetime inside it.
Hence, $\mathcal N_z(o')\le|\mathcal P|+(4\rho+32)|\mathcal P|\le(4\rho+33)|\mathcal P|$, and $\cF_z\le2(4\rho+33)|\mathcal P|$.
\end{proof}

\subsection{Two namings}\label{sec:names}

Since the transfer lemma pays for pieces, and the sweep of a naming bounds the lifetimes of each name only, a good naming cuts the paths into few pieces and gives a vertex few names at a node.

Both namings name an endpoint $v$ at a node by a chain through the node in the \emph{core tree} $T_v=\{x:v\in K_x\}$, which is empty or a subtree containing the root.
A \emph{leaf} of $T_v$ is a node of $T_v$ with no child in $T_v$.

\begin{definition}[Weight]\label{def:weight}
For a vertex $v$ and a node $x\in T_v$, the \emph{weight} $\lambda(v,x)$ is the number of leaves of $T_v$ at or below $x$.
\end{definition}

The weight $\lambda(v,x)\ge1$ is the sum of the weights of the children of $x$ in $T_v$, unless $x$ is a leaf of $T_v$.
Hence, it does not increase down the tree,
and $\lambda(v,x)\le2^s$ if $x$ is at level $s$.
A node $x$ has both children in $T_v$ exactly when $v\in Y_x$, and a nonempty binary tree has one more leaf than nodes with two children.
Hence, for every node $z$, by \Cref{lem:volume},
\begin{equation}\label{eq:lambda}
\sum_{v\in K_z}\lambda(v,z)=|K_z|+\sum_{x\le z}|Y_x|\le\frac{2E_z}{\tau-\alpha}.
\end{equation}

The first naming follows, where $T_v$ branches, the child of larger weight.

\begin{definition}[Heavy chains]\label{def:heavy}
Let $x\in T_v$ have a child in $T_v$.
The link from $x$ to its child in $T_v$ of larger weight, to the earlier one in a tie, is \emph{heavy} for $v$.
The other links of $T_v$ are \emph{light} for $v$.
A \emph{heavy chain} of $v$ is a maximal chain of $T_v$ along heavy links.
At a node $x$, an endpoint $v$ of a lifetime of $\cJ_x$ is \emph{named by} the heavy chain of $v$ through $x$.
\end{definition}

Exactly one heavy chain of $v$ passes through each node of $T_v$.
Thus all lifetimes at $v$ in $\cJ_x$ give $v$ the same heavy chain at $x$.
But along a light link, the heavy chain of $v$ changes for all of them.
The weight at least halves along a light link $(x,y)$, because the other child of $x$ weighs at least as much:
\begin{equation}\label{eq:light}
\lambda(v,y)\le\lambda(v,x)/2.
\end{equation}

The second naming changes a chain only where the weight falls to a lower class, defined by iterated logarithms.

\begin{definition}[Classes]\label{def:classes}
For an integer $\omega\ge1$, the \emph{class} of an integer $\lambda\ge0$ is
\begin{equation*}
\cl(\omega,\lambda)=
\begin{cases}
0&\text{if }\lambda<2^\omega,\\
1+\cl(\omega,\lfloor\log\lambda\rfloor)&\text{otherwise.}
\end{cases}
\end{equation*}
\end{definition}
\noindent
The class does not decrease in $\lambda$, and $\cl(\omega,\lambda)\le\log^*\lambda$ for $\lambda\ge1$, both by induction on the class.
From here on, $\omega\ge1$ is an integer parameter.

\begin{definition}[Bands]\label{def:bands}
A \emph{band} of $v$ is a maximal connected set of nodes of $T_v$ whose weights have the same class.
It is a subtree of $T_v$: its \emph{root} is its highest node, and its \emph{leaves} are its nodes with no child in the band.
Since a band is connected, no leaf of a band lies below another.
The vertex $v$ \emph{changes band} along a link of $T_v$ between two nodes of different bands.
\end{definition}

\begin{definition}[Class chains]\label{def:class-chains}
A \emph{class chain} of $v$ is the chain from the root of a band of $v$ to one of its leaves.
Let $n(v,x)\ge1$ be the number of class chains of $v$ through a node $x\in T_v$, one for each leaf of the band of $x$ at or below $x$.
At a node $x$, let $v$ be an endpoint of a lifetime $J_e\in E(\cJ_x)$, and let $\zeta$ be the lowest node in the band of $x$ on the path of $J_e$ through $x$.
Let $w$ be the leaf of the band reached from $\zeta$ by following at every node its child in the band,
or the earlier child if both are in the band.
The endpoint $v$ is \emph{named by} the class chain to $w$, which passes through $x$.
\end{definition}

\begin{lemma}[Bands]\label{lem:bands}
Let $v$ be a vertex.
Along every chain of $T_v$, the nodes in one band are consecutive, and $v$ changes band at most $1+\cl(\omega,h)$ times if the chain is at levels at most $h$.
\end{lemma}
\begin{proof}
Walking down the chain, the weight does not increase, and neither does its class.
Hence its nodes with weights of one class are consecutive, and they lie in one band.
At levels at most $h$, the weights are at most $2^h$, and their classes are at most $\cl(\omega,2^h)\le1+\cl(\omega,h)$.
\end{proof}

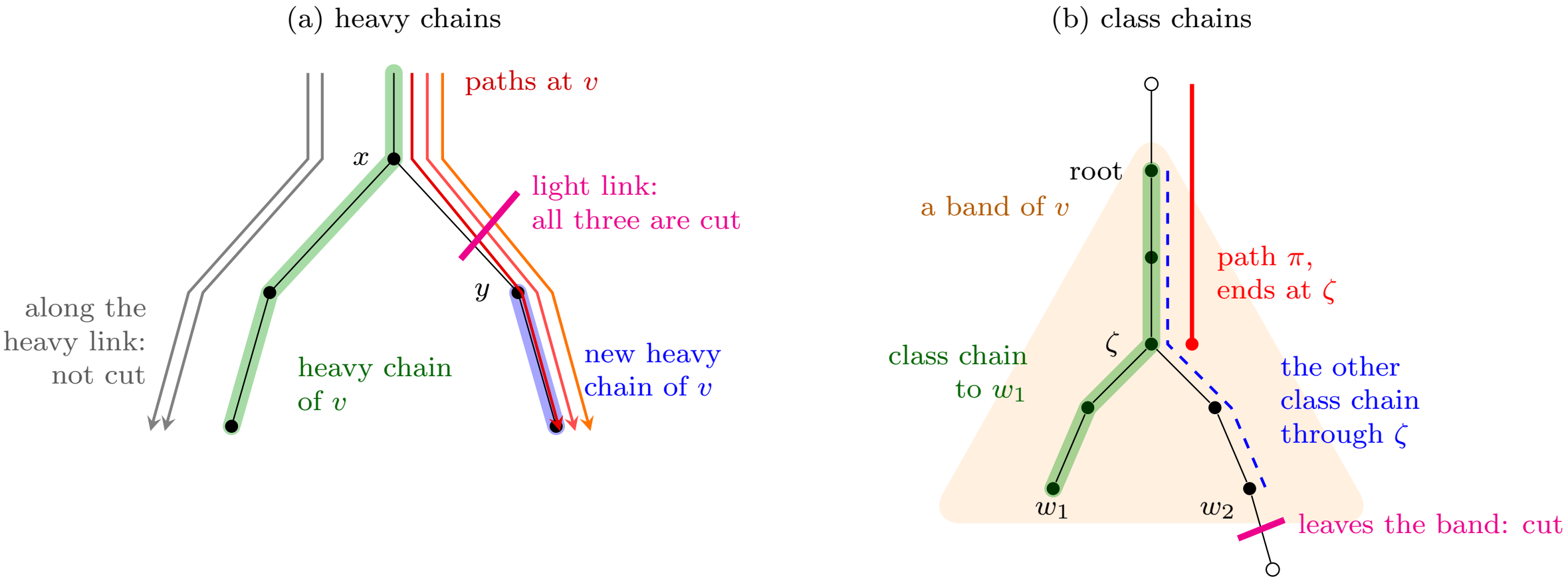
\begin{figure}[ht]
\centering
\tikzset{nd/.style={circle,fill=black,inner sep=1.3pt},
  onode/.style={circle,draw=black,fill=white,inner sep=1.3pt},
  hv/.style={line width=5pt,line cap=round,line join=round,opacity=0.35}}
\begin{tikzpicture}[scale=0.95,font=\scriptsize,baseline=(current bounding box.north)]
 \coordinate (u) at (0,0.9); \coordinate (x) at (0,0);
 \coordinate (h) at (-1.3,-1.4); \coordinate (y) at (1.3,-1.4);
 \coordinate (h2) at (-1.7,-2.8); \coordinate (y2) at (1.7,-2.8);
 \draw[hv,green!60!black] (u)--(x)--(h)--(h2);
 \draw[hv,blue] (y)--(y2);
 \draw (u)--(x)--(h)--(h2); \draw (x)--(y)--(y2);
 \foreach \q in {x,h,y,h2,y2} \node[nd] at (\q) {};
 \node[left=3pt] at (x) {$x$}; \node[left=4pt] at (y) {$y$};
 \foreach \o/\c in {-0.16/red!90!black,0/red!70,0.16/orange!90!red}
   \draw[\c,thick,->,>=stealth] ($(u)+(\o+0.35,0)$)--($(x)+(\o+0.35,0)$)--($(y)+(\o+0.2,0)$)--($(y2)+(\o+0.2,-0.05)$);
 \foreach \o in {-0.75,-0.9}
   \draw[gray,thick,->,>=stealth] ($(u)+(\o,0)$)--($(x)+(\o,0)$)--($(h)+(\o+0.05,0)$)--($(h2)+(\o+0.05,-0.05)$);
 \coordinate (m) at ($(x)!0.5!(y)+(0.35,0)$);
 \draw[magenta,line width=1.8pt] ($(m)+(0.3,0.35)$)--($(m)+(-0.3,-0.35)$);
 \node[magenta,right,align=left] at (1.3,-0.45) {light link:\\all three are cut};
 \node[green!40!black,right,align=left] at (-1.15,-2.35) {heavy chain\\of $v$};
 \node[blue,right,align=left] at (1.85,-2.2) {new heavy\\chain of $v$};
 \node[gray!70!black,left,align=right] at (-2.45,-1.9) {along the\\heavy link:\\not cut};
 \node[red!80!black,right] at (0.6,0.8) {paths at $v$};
 \node at (0,1.45) {(a) heavy chains};
\end{tikzpicture}
\hfill
\begin{tikzpicture}[scale=1.15,font=\scriptsize,baseline=(current bounding box.north)]
 \fill[orange!12,rounded corners=10pt] (0,0.4) -- (-1.95,-3.05) -- (1.95,-3.05) -- cycle;
 \node[orange!70!black] at (-1.35,-0.3) {a band of $v$};
 \node[onode] (p) at (0,0.75) {};
 \node[nd] (t)  at (0,0) {};
 \node[nd] (m)  at (0,-0.75) {};
 \node[nd] (a)  at (0,-1.5) {};
 \node[nd] (b1) at (-0.55,-2.05) {};
 \node[nd] (w1) at (-0.85,-2.75) {};
 \node[nd] (b2) at (0.55,-2.05) {};
 \node[nd] (w2) at (0.85,-2.75) {};
 \node[onode] (c) at (1.05,-3.45) {};
 \draw[hv,green!60!black] (t.center)--(a.center)--(b1.center)--(w1.center);
 \draw (p)--(t)--(a)--(b1)--(w1);
 \draw (a)--(b2)--(w2)--(c);
 \draw[blue,dashed,thick] ([xshift=4pt]t.center)--([xshift=4pt]a.center)--([xshift=4pt]b2.center)--([xshift=4pt]w2.center);
 \draw[red,very thick] ([xshift=10pt]p.center)--([xshift=10pt]a.center);
 \fill[red] ([xshift=10pt]a.center) circle (1.6pt);
 \coordinate (k) at ($(w2)!0.5!(c)$);
 \draw[magenta,line width=1.8pt] ($(k)+(-0.2,-0.08)$)--($(k)+(0.2,0.08)$);
 \node[magenta,right] at ($(k)+(0.2,0.05)$) {leaves the band: cut};
 \node[left=4pt] at (t) {root};
 \node[left=5pt] at (a) {$\zeta$};
 \node[below] at (w1) {$w_1$};
 \node[below left] at (w2) {$w_2$};
 \node[red,right,align=left] at (0.45,-0.9) {path $\pi$,\\ends at $\zeta$};
 \node[green!40!black,left,align=right] at (-0.95,-1.75) {class chain\\to $w_1$};
 \node[blue,right,align=left] at (1.0,-2.0) {the other\\class chain\\through $\zeta$};
 \node at (0,1.3) {(b) class chains};
\end{tikzpicture}
\caption{The two kinds of chains of a vertex $v$.
(a)~The heavy chain of $v$ follows the heavy links and ends at a light link $(x,y)$. Every path along this link of a lifetime at $v$ is cut, and a new piece starts at $y$.
(b)~A band of $v$ with the leaves $w_1$ and $w_2$, and one class chain for each. If the lowest node in the band of a path $\pi$ of a lifetime at $v$ is $\zeta$, then $v$ is named by the class chain to the leaf $w_1$, which is reached from $\zeta$ through earlier children. A path is cut only where it leaves the band.}
\label{fig:names}
\end{figure}

\Cref{fig:names} shows the two kinds of chains: heavy chains and class chains.
The heavy naming has few names but many pieces (i.e., many cuts), whereas the class naming has few pieces but many names.

\begin{definition}[$S$-naming]\label{def:S-naming}
Order $V$ arbitrarily.
In a lifetime of an edge $uv$ with $u<v$, the endpoint $u$ is on \emph{side}~$1$ and the endpoint $v$ on \emph{side}~$2$.
Let $S\subseteq\{1,2\}$.
At a node $x$, the \emph{$S$-naming} gives the endpoint $v$ on side $j$ of a lifetime of $\cJ_x$ the name $(v,j,\eta)$, where $\eta$ is the class chain that names this endpoint at $x$ if $j\in S$, and the heavy chain that names it if $j\notin S$.
The pieces of the $S$-naming are the \emph{$S$-pieces}.
\end{definition}

\begin{lemma}[$S$-namings]\label{lem:S-naming}
Let $S\subseteq\{1,2\}$.
The $S$-naming is a naming.
At every node $x$, a vertex $v\in K_x$ gets at most one name on a side $j\notin S$, and at most $n(v,x)$ names on a side $j\in S$, over all lifetimes of $\cJ_x$.
A link of a path of a lifetime ends an $S$-piece exactly when it is light for the endpoint on a side outside $S$, or the endpoint on a side in $S$ changes band along it.
\end{lemma}
\begin{proof}
Let $v$ be the endpoint on side $j$ of a lifetime $J_e\in E(\cJ_x)$, and let $\pi$ be the path of $J_e$ through $x$.
By \Cref{lem:bands}, the nodes of $\pi$ in the band of $x$ are consecutive, and the lowest one is at or below $x$.
Hence the class chain that names $v$ at $x$ ends at a leaf of the band at or below $x$: it contains $x$, and it is one of the $n(v,x)$ class chains of $v$ through $x$.
The heavy chain that names $v$ at $x$ is the only heavy chain of $v$ through $x$.
A name is given only at nodes of its chain, and a chain meets each level at most once.
This gives the first two claims.
For the last one, the heavy chain that names an endpoint changes exactly along light links, while the class chain that names it lies in one band and is the same at all nodes of $\pi$ in this band.
\end{proof}

The next lemma bounds the names at the lower nodes of the light links.

\begin{lemma}[Names at light links]\label{lem:light-names}
For every node $z$ at a level at most $h$,
\begin{equation*}
\sum_{v\in K_z}\ \sum_{\substack{(x,y)\text{ light for }v\\ y<z}}n(v,y)\le\frac{4\omega}{\tau-\alpha}\cdot \bigl(1+\cl(\omega,h)\bigr)E_z~.
\end{equation*}
\end{lemma}
\begin{proof}
Fix $v\in K_z$.
Since $n(v,y)$ is the number of leaves of the band of $y$ at or below $y$, the inner sum counts the pairs of a light link $(x,y)$ for $v$ with $y<z$ and a leaf $w$ of the band of $y$ at or below $y$.
Fix $w$, and let $x'$ be the root of its band.
The nodes $y$ lie on the chain from $x'$ to $w$, along which the weight falls from $\lambda(v,x')$ to $\lambda(v,w)\ge1$ and at least halves at every light link below $x'$, by \eqref{eq:light}.
Hence there are at most $1+\lfloor\log\lambda(v,x')\rfloor$ of them.
Since $\lambda(v,x')$ and $\lambda(v,w)$ have the same class, $\lfloor\log\lambda(v,x')\rfloor<\omega$ if this class is $0$, and $\lfloor\log\lambda(v,x')\rfloor<\lambda(v,w)$ otherwise, because then $\lfloor\log\lambda(v,x')\rfloor$ has a lower class.
Thus there are at most $\max\{\omega,\lambda(v,w)\}\le\omega\lambda(v,w)$ pairs with this $w$.

The weight $\lambda(v,w)$ counts the leaves of $T_v$ at or below $w$.
A leaf of $T_v$ is counted only for leaves of bands on the chain from $z$ to it, at most one in each band, and this chain meets at most $2+\cl(\omega,h)$ bands by \Cref{lem:bands}.
Hence the inner sum is at most $\omega\bigl(2+\cl(\omega,h)\bigr)\lambda(v,z)\le2\omega\bigl(1+\cl(\omega,h)\bigr)\lambda(v,z)$, and \eqref{eq:lambda} gives the bound.
\end{proof}

\subsection{The naming step}\label{sec:naming-step}

Let $\delta\ge1$ be an integer.
For $S\subseteq\{1,2\}$, let $\sigma(S)$ be the sweep of the $S$-naming with parameter
\begin{equation*}
\beta_{|S|}=8^{2-|S|}\cdot 40\delta,
\end{equation*}
and let $\cF_z(S)$ be $\cF_z$ for the sweep $\sigma(S)$.
These four sweeps form a ladder.
At the bottom, $\sigma(\varnothing)$ gives a vertex at most two names at each node, by \Cref{lem:S-naming}, and hence it gives a system with out-degree at most $4\beta_0\alpha$ (\Cref{rem:split}).

By \Cref{lem:S-naming}, a piece of $\sigma(S)$ starts at the first node of its path, after a link along which an endpoint on a side in $S$ changes band, or after a link that is light for an endpoint $v$ on a side $j\notin S$.
The pieces of the first two kinds are few.
A piece of the third kind is free in the transfer lemma if its lifetime arrives with the other endpoint as tail in $\sigma(S)$ and keeps that tail throughout the piece in $\sigma(S\cup\{j\})$.
The name of this tail is the same in the two namings.
Otherwise, the lifetime has tail $v$ before the light link in $\sigma(S)$ or after it in $\sigma(S\cup\{j\})$, or the latter sweep reverses it within the piece.
Thus the flips of $\sigma(S)$ are bounded by the pieces of the first two kinds, the pieces with tail $v$, and the flips of the sweeps one step up, times the cost $q=8\rho+66$ of a piece in \Cref{lem:transfer}, and each step down the ladder multiplies the bound by a constant times $q$.

\begin{definition}[Early and light-tailed pieces]\label{def:early}
Let $S\subseteq\{1,2\}$, and let $P$ be an $S$-piece of a lifetime $J_e$.
It is \emph{early} if it starts at the first node of its path, or right after a link along which the endpoint on a side in $S$ changes band.
Otherwise, by \Cref{lem:S-naming}, it starts at the lower node $y$ of a link $(x,y)$ that is light for the endpoint $v$ of $J_e$ on a side $j\notin S$; if both endpoints satisfy this condition, take $j=1$.
Then $P$ is \emph{light-tailed} if $J_e$ has tail $v$ at $x$ in $\sigma(S)$ or at $y$ in $\sigma(S\cup\{j\})$.
\end{definition}

At the top of the ladder, every piece of $\sigma(\{1,2\})$ is early, by \Cref{lem:S-naming}.

\begin{lemma}[Early pieces]\label{lem:early}
Let $z$ be a node at a level at most $h$ of a hierarchy with $\tau-\alpha\ge12\alpha$, and let $S\subseteq\{1,2\}$.
There are at most $4\bigl(1+\cl(\omega,h)\bigr)E_z$ early $S$-pieces below $z$.
\end{lemma}
\begin{proof}
A path below $z$ is a chain at levels at most $h$.
By \Cref{lem:bands}, each endpoint of its lifetime changes band at most $1+\cl(\omega,h)$ times along it, and hence the path has at most $3+2\cl(\omega,h)$ early pieces.
By \eqref{eq:ends} and \eqref{eq:lambda}, there are $P_z\le\bigl(1+4\alpha/(\tau-\alpha)\bigr)E_z\le\frac43E_z$ paths below $z$, and $\frac43\bigl(3+2\cl(\omega,h)\bigr)\le4\bigl(1+\cl(\omega,h)\bigr)$.
\end{proof}

Light-tailed pieces are few, because $v$ has few names at the light links.

\begin{lemma}[Light-tailed pieces]\label{lem:light-tailed}
Let $S\subseteq\{1,2\}$, and let $z$ be a node at a level at most $h$ of a hierarchy with $\tau-\alpha\ge4\omega\beta_0\alpha$.
At most $5\bigl(1+\cl(\omega,h)\bigr)E_z$ of the $S$-pieces below $z$ are light-tailed.
\end{lemma}
\begin{proof}
Fix $v$, $j$ and $(x,y)$ as in \Cref{def:early}, where $y<z$.
A lifetime has at most one piece that starts at $y$.
By \Cref{lem:S-naming}, the vertex $v$ has one name on side $j$ at $x$ in $\sigma(S)$, and at most $n(v,y)$ names on side $j$ at $y$ in $\sigma(S\cup\{j\})$.
By \Cref{lem:resets-end}, each of these names is the tail of at most $2\beta_{|S|}\alpha$, respectively $2\beta_{|S|+1}\alpha$, lifetimes.
Since $\beta_{|S|+1}=\beta_{|S|}/8\le\beta_0/8$ and $n(v,y)\ge1$, there are at most $2\beta_0\alpha+\frac14\beta_0\alpha\,n(v,y)\le\frac94\beta_0\alpha\,n(v,y)$ such pieces.
Over both sides, this is at most $5\beta_0\alpha$ times the sum in \Cref{lem:light-names}, and hence at most
\begin{equation*}
5\beta_0\alpha\cdot\frac{4\omega}{4\omega\beta_0\alpha}\cdot\bigl(1+\cl(\omega,h)\bigr)E_z=5\bigl(1+\cl(\omega,h)\bigr)E_z.\qedhere
\end{equation*}
\end{proof}

\begin{lemma}[Ladder]\label{lem:ladder}
Let $(\delta,\ceil{\log(h+1)},\rho)$ be feasible, and take the hierarchy of a history of arboricity at most $\alpha$ with $\tau-\alpha\ge4\omega\beta_0\alpha$.
Then for every $S\subseteq\{1,2\}$ and every node $z$ at a level at most $h$,
\begin{equation*}
\cF_z(S)\le9q^{3-|S|}\bigl(1+\cl(\omega,h)\bigr)E_z.
\end{equation*}
\end{lemma}

\begin{proof}
Let $P$ be an $S$-piece below $z$ that is not early, with $J_e$, $(x,y)$, $v$ and $j$ as in \Cref{def:early}, and let $u$ be the other endpoint.
Call $P$ \emph{kept} if it is not light-tailed and $\sigma(S\cup\{j\})$ does not reverse $J_e$ on a link of $P$.
Then $J_e$ has tail $u$ at $x$ in $\sigma(S)$, and at every node of $P$ in $\sigma(S\cup\{j\})$.

Let $o$ give the lifetime of every kept piece the tail $u$ at all nodes of the piece.
We first show that, on the kept pieces, $o$ satisfies both conditions of \Cref{lem:transfer} for $\sigma(S)$.
A kept piece arrives at $y$ with the tail that $J_e$ has at $x$ in $\sigma(S)$, which is $u$, because $J_e$ continues along $(x,y)$ and inherits its tail before any reset.
For the second condition, consider the kept pieces through a node at which $u$ has a given name in $\sigma(S)$.
The side of $u$ is part of the name, and $j$ is the other side.
Hence $u$ has the same name in $\sigma(S\cup\{j\})$, where it is the tail of $J_e$ at every node of the piece.
These pieces belong to different lifetimes, and by \Cref{lem:resets-end} there are at most $2\beta_{|S|+1}\alpha=\beta_{|S|}\alpha/4$ of them.

Since $\beta_{|S|}\ge40\delta$, \Cref{lem:transfer} therefore bounds $\cF_z(S)$ by $q$ times the number of $S$-pieces below $z$ that are not kept, and it remains to count these.
At most $4\bigl(1+\cl(\omega,h)\bigr)E_z$ of them are early (\Cref{lem:early}), and at most $5\bigl(1+\cl(\omega,h)\bigr)E_z$ are light-tailed (\Cref{lem:light-tailed}).
For every other one, $\sigma(S\cup\{j\})$ reverses $J_e$ on a link of the piece, and the reversal needs a flip of $\sigma(S\cup\{j\})$ of its own at a proper descendant of $z$ (\Cref{lem:reversals-flips}).
For each fixed $j$, distinct pieces cannot charge the same flip, since the pieces of an $S$-naming partition the lifetime occurrences.
Therefore,
\begin{equation*}
\cF_z(S)\le q\Bigl(9\bigl(1+\cl(\omega,h)\bigr)E_z+\sum_{j\notin S}\cF_z(S\cup\{j\})\Bigr).
\end{equation*}
Every piece of $\sigma(\{1,2\})$ is early, and hence $\cF_z(\{1,2\})\le4q\bigl(1+\cl(\omega,h)\bigr)E_z$.
Walking down the ladder, $\cF_z(\{j\})\le(4q^2+9q)\bigl(1+\cl(\omega,h)\bigr)E_z$ for $j\in\{1,2\}$, and $\cF_z(\varnothing)\le(8q^3+18q^2+9q)\bigl(1+\cl(\omega,h)\bigr)E_z$.
The bound follows since $q\ge66$.
\end{proof}

The bottom of the ladder gives the recursion on the height.
Define the absolute constants $C_\delta=2\beta_0/\delta=5120$ and $C_\rho=9\cdot66^3$, which we use here.

\begin{lemma}[Naming step]\label{lem:naming}
Let $\rho\ge0$, and let $\delta\ge1$, $\omega\ge1$ and $h\ge0$ be integers.
If the triple $(\delta,\ceil{\log(h+1)},\rho)$ is feasible, then so is the triple
\begin{equation*}
\bigl(C_\delta\omega\delta,\ h,\ C_\rho(1+\cl(\omega,h))(1+\rho)^3\bigr).
\end{equation*}
\end{lemma}
\begin{proof}
Let $\alpha\ge1$, and take a history of arboricity at most $\alpha$, its hierarchy with $\tau\ge(1+2C_\delta\omega\delta)\alpha=(1+4\omega\beta_0)\alpha$, and a node $z$ at a level at most $h$.
The sweep $\sigma(\varnothing)$ gives a system $o$ with out-degree at most $4\beta_0\alpha\le2C_\delta\omega\delta\alpha$.
By \Cref{rem:split,lem:reversals-flips}, by \Cref{lem:ladder}, and since $q\le66(1+\rho)$, for every node $y\le z$,
\begin{equation*}
c_y(o)\le\cF_y(\varnothing)\le9q^3\bigl(1+\cl(\omega,h)\bigr)E_y\le C_\rho\bigl(1+\cl(\omega,h)\bigr)(1+\rho)^3E_y.\qedhere
\end{equation*}
\end{proof}

\subsection{Schedules}\label{sec:recursion}

The naming step raises the height from about $\log h$ to $h$, at the cost of a factor $C_\delta\omega$ in the out-degree, while the reversal rate is cubed and multiplied by $C_\rho(1+\cl(\omega,h))$.
Iterating it gives feasible triples at large heights from feasible triples at small ones, for example from repair triples (\Cref{obs:repair-triple}).

For example, let $\omega=1$, and start from a repair triple with a constant $\beta$.
Since $\cl(1,h)\le\log^*h$, one step gives a system below every node $z$ at a level at most $h$ with out-degree $O(\alpha)$ and $c_z(o)=O\bigl(E_z\log^*h\,(\log\log h)^3\bigr)$, against $O(E_z\log h)$ for repair alone.
Two steps give $c_z(o)=O\bigl(E_z(\log^*h)^4(\log\log\log h)^9\bigr)$.

Two choices of $\omega$ give the trade-offs of \Cref{thm:main}: $\omega=1$ keeps the out-degree within a constant factor, and $\omega=\log^{(k+1)}h$, together with a larger repair parameter $\beta$ in the base case, makes the reversal rate constant.

\begin{lemma}[Schedules]\label{lem:schedules}
Let $k\ge 1$ and $h\ge2$ be integers.
Then the following triples are feasible:
\begin{equation*}
\bigl(2C_\delta^k,\ h,\ (9^kC_\rho)^{3^k}\log^{(k)}h\bigr)\qquad\text{and}\qquad\bigl((10kC_\delta)^k\log^{(k)}h,\ h,\ (9^kC_\rho)^{3^k}\bigr).
\end{equation*}
\end{lemma}
\begin{proof}
Let $h_0=h$ and $h_{i+1}=\ceil{\log(h_i+1)}$, and hence $h_i=\log^{(i)}h\ge2$ for $1\le i\le k+1$, and $2^{h_{k+1}}\le3h_k$.
Fix an integer $\omega\ge1$ and a feasible triple $(\delta_k,h_k,\rho_k)$.
Since $\cl(\omega,h_i)\le1+\cl(\omega,h_{i+1})$, applying \Cref{lem:naming} for $i=k-1,\dots,0$ gives feasible triples $(\delta_i,h_i,\rho_i)$ with $\delta_i=C_\delta\omega\delta_{i+1}$ and
\begin{equation*}
1+\rho_i\le2C_\rho\bigl(1+k+\cl(\omega,h_k)\bigr)(1+\rho_{i+1})^3.
\end{equation*}
Hence $\delta_0=(C_\delta\omega)^k\delta_k$ and $1+\rho_0\le\bigl(2C_\rho(1+k+\cl(\omega,h_k))\bigr)^{3^k/2}(1+\rho_k)^{3^k}$.
A triple stays feasible when $\delta$ or $\rho$ increases, and we use that $x^m\le m^m2^x$ for all reals $x>0$ and $m\ge1$.

For the first triple, let $\omega=1$, and start from the repair triple $\bigl(2,h_k,1+\log(1+3h_k)\bigr)$, with $1+\rho_k\le4+h_{k+1}$.
Since $\cl(1,h_k)\le\log^*h_k\le1+h_{k+1}$, we get $\delta_0=2C_\delta^k$ and, with $m=3^{k+1}/2$,
\begin{equation*}
1+\rho_0\le(2C_\rho)^{3^k/2}(k+4+h_{k+1})^m\le(2C_\rho)^{3^k/2}m^m2^{k+4+h_{k+1}}\le(9^kC_\rho)^{3^k}h_k.
\end{equation*}

For the second triple, let $\omega=h_{k+1}$, and hence $\cl(\omega,h_k)=0$.
Start from the repair triple $\bigl(\beta,h_k,1+\log_\beta(1+3h_k)\bigr)$ with $\beta=\ceil{\sqrt{1+h_k}}$, for which $\rho_k\le5$.
Then $1+\rho_0\le(2C_\rho(1+k))^{3^k/2}6^{3^k}\le(9^kC_\rho)^{3^k}$, and since $h_{k+1}^k\le(2k)^k2^{h_{k+1}/2}$,
\begin{equation*}
\delta_0=C_\delta^kh_{k+1}^k\beta\le(2kC_\delta)^k2^{h_{k+1}/2}\cdot2\sqrt{1+h_k}\le(10kC_\delta)^kh_k.\qedhere
\end{equation*}
\end{proof}

With $h=\log^{(1)}(\alpha n)$, every low node lies at a level at most $h$ (\Cref{obs:high-nodes}), and $\log^{(k)}h=\log^{(k+1)}(\alpha n)$.
Through the read-off orientation (\Cref{thm:offline}), the two triples therefore give offline orientations with out-degree $O_k(\alpha)$ and $O_k(\log^{(k+1)}(\alpha n))$ flips per update on average, and with out-degree $O_k(\alpha\log^{(k+1)}(\alpha n))$ and $O_k(1)$ flips per update on average.
\Cref{sec:worst} turns these bounds into bounds at every update.

\section{From total to per-update flips}\label{sec:worst}

In this section, we describe a general de-amortization procedure for an offline orientation constructed from hierarchies.
Namely,
we want that every flip of every update $t$ has been \emph{assigned to} a node $y$ in a hierarchy with $\ell_y=t$.
We will also say that a flip assigned to $y$ is a flip \emph{of} $y$. 
For example, for our read-off orientation, we consider the following assignment:

\begin{quote}
\textsc{Assign}: Let $J_e$ flip at update $t$, that is, $O_t(J_e)\ne O_{t+1}(J_e)$. Assign the flip to the highest node $y$ with $\ell_y=t$ and $e\cap K_y=\varnothing$, or to the leaf of update $t$ if there is none.
\end{quote}

We prove the following general theorem,
that only depends on five conditions.
Let $\pi_t$ denote the path from the root to the leaf of update $t$.

\begin{theorem}[De-amortization]\label{thm:worst-case}
Consider an orientation sequence $O_0,\ldots,O_{H}$ of $G_0,\ldots,G_{H}$, with $G_0$ empty, constructed from a hierarchy
with an assignment of flips to nodes.
Let $\delta_0, \delta_1,\gamma_0,\gamma_1$ be integers such that, for every update $t$, every vertex $v$, and every node $y$:
\begin{enumerate}[label=(\Roman*)]
\item\label{item:unique} a flip assigned to $y$ is the only flip of its lifetime during $I_y$.
\item\label{item:delta0} $O_s$ has out-degree at most $\delta_0$ for every $0\le s\le H$;
\item\label{item:delta1} the flips assigned to the nodes of $\pi_t$ reverse at most $\delta_1$ lifetimes into $v$;
\item\label{item:gamma0} at most $\gamma_0|I_y|$ flips are assigned to $y$;
\item\label{item:gamma1} the updates of $I_y$, other than the first, make at most $\gamma_1|I_y|$ flips.
\end{enumerate}
Then, there are orientations $\tilde{O}_0,\ldots,\tilde{O}_{H}$ with out-degrees at most $\delta_0+\delta_1$ after every flip, such that each update directs the inserted edge (if any) and reverses at most $2\gamma_0+\gamma_1$ edges.
\end{theorem}
The high-level idea of the procedure is to delay a flip of $y$ to some update of $I_y$, so that no update has more than $2\gamma_0+\gamma_1$ flips scheduled to it.

\subsection{Delayed execution}

The scheduling procedure follows a greedy approach. Flips assigned to short intervals are the most constrained, hence they are scheduled first. The \emph{load} of an update is the number of flips scheduled to it so far, initially $0$.
Let $\kappa:=2\gamma_0+\gamma_1$ be the maximum load allowance of an update.
We proceed as follows.

\begin{quote}
\textup{\textsc{Delay}}: process the nodes in post-order; a node is processed only after its descendants. When processing $y$, schedule each flip of $y$, in any order, to an update $u\in I_y$ with load strictly less than $\kappa$, and increase the load of $u$ by one.
\end{quote}

\begin{lemma}\label{lem:schedule}
For every node $x$,
\textup{\textsc{Delay}} schedules every flip of $x$ to an update in $I_x$, with at most $\kappa$ flips per update.
\end{lemma}
\begin{proof}
A flip assigned to $x$ or to a node below $x$
is a flip of an update of $I_x$.
The flips of updates other than the first are at most $\gamma_1|I_x|$, by~\Cref{item:gamma1}.
Among the flips of the first update $\ell_x$, those assigned within the subtree of $x$ are assigned to $x$ or to a node $y$ below $x$ with $\ell_y=\ell_x$. The intervals of these nodes halve at each level, and by~\Cref{item:gamma0} there are at most
$\sum_{y\leq x, \ell_x=\ell_y}\gamma_0|I_y|\le2\gamma_0|I_x|$.
Hence, at most $\kappa|I_x|$ flips are assigned to $x$ or to a node below $x$.

When $x$ is processed in post-order, its ancestors have not yet been processed, and the intervals of nodes incomparable with $x$ are disjoint from $I_x$. Thus only proper descendants of $x$ have flips scheduled to $I_x$ at this point.
Therefore, the load of $I_x$ stays below $\kappa|I_x|$ until the last flip of $x$ is scheduled, and some update of $I_x$ has load less than $\kappa$.
Therefore, every flip of $x$ is scheduled to an update of $I_x$, and no update receives more than $\kappa$ flips.
\end{proof}

\paragraph{Execution.} Schedule the flips by \textup{\textsc{Delay}}. Let $\tilde{O}_0$ be the empty orientation of $G_0$. For $t=0,\ldots,H-1$, obtain $\tilde{O}_{t+1}$ from $\tilde{O}_t$ in two stages:
\begin{enumerate}[label=(\arabic*)]
 \item perform update $t$, orienting an inserted lifetime as in $O_{t+1}$;
 \item perform every flip scheduled to update $t$ whose lifetime is still present.
\end{enumerate}
Flips scheduled to padding updates are never performed.

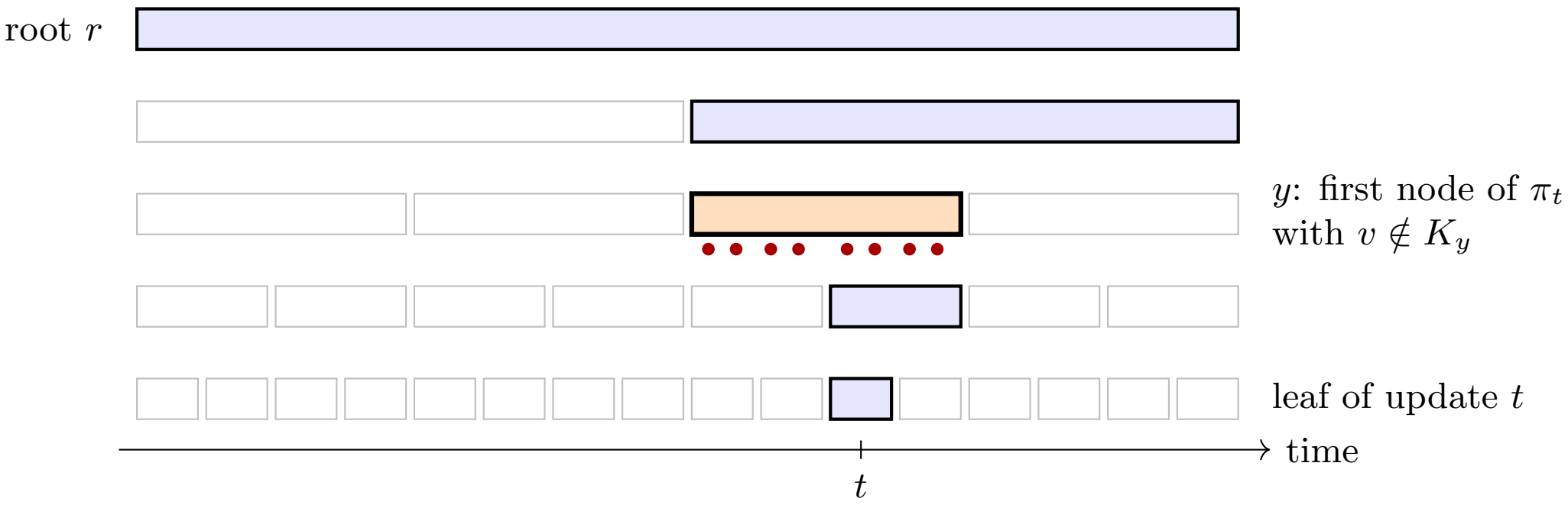
\begin{figure}[!htb]
\centering
\begin{tikzpicture}[x=0.6cm,y=0.8cm,font=\footnotesize,
  nd/.style={draw,rounded corners=2pt,minimum height=0.5cm,inner sep=0pt},
  job/.style={circle,fill=red!65!black,inner sep=1.1pt}]
 \foreach \lev/\w/\yy in {4/16/4,3/8/3,2/4/2,1/2/1,0/1/0}{
   \pgfmathtruncatemacro{\cnt}{16/\w-1}
   \foreach \i in {0,...,\cnt}{
     \draw[gray!50] (\i*\w+0.06,\yy-0.22) rectangle ({(\i+1)*\w-0.06},\yy+0.22);
   }}
 \foreach \a/\b/\yy in {0/16/4,8/16/3,8/12/2,10/12/1,10/11/0}{
   \draw[thick,fill=blue!10] (\a+0.06,\yy-0.22) rectangle (\b-0.06,\yy+0.22);}
 \draw[very thick,fill=orange!25] (8.06,1.78) rectangle (11.94,2.22);
 \node[anchor=east] at (-0.2,4) {root $r$};
 \node[anchor=west,align=left] at (16.2,2) {$y$: first node of $\pi_t$\\with $v\notin K_y$};
 \node[anchor=west] at (16.2,0) {leaf of update $t$};
 \foreach \p in {8.3,8.7,9.2,9.6,10.3,10.7,11.2,11.6}{\node[job] at (\p,1.62) {};}
 \draw[->] (-0.2,-0.55) -- (16.4,-0.55) node[right]{time};
 \draw (10.5,-0.65) -- (10.5,-0.45) node[pos=0,below]{$t$};
\end{tikzpicture}
\caption{The flips of $y$ (dots) are performed at updates in $I_y$, at most $\kappa$ per update. Only the unperformed flips of $y$, the first node of $\pi_t$ whose core excludes $v$, can raise the out-degree of $v$.}
\label{fig:spread}
\end{figure}

The delayed execution differs only on lifetimes with an unperformed flip.
Let $\tilde{O}$ be the orientation after either stage~(1) or any flip of stage~(2) of update $t$, for $0\le t<H$.

\begin{lemma}[Unperformed flips]\label{lem:unperf}
Let $J_e$ be a lifetime present in $G_{t+1}$. If $\tilde{O}$ and $O_{t+1}$ differ at $J_e$, then $J_e$ has an unperformed flip at some update $s\leq t$, which is assigned to a node of $\pi_t$. Moreover, $\tilde{O}$ agrees with $O_s$ on $J_e$.
\end{lemma}
\begin{proof}
In stage~(1) of its insertion update, $J_e$ receives its tail in the corresponding offline orientation.
After that, every performed flip is scheduled at an update at most $t$, and no flip of $J_e$ scheduled at such an update is skipped, because $J_e$ is present until $G_{t+1}$.
Hence, $\tilde{O}$ and $O_{t+1}$ differ at $J_e$ only if some flip of $J_e$ from an update at most $t$ is unperformed.
Let $s\le t$ be the first such update, and let $y$ be the node to which this flip is assigned.
The flip was scheduled at an update $u\in I_y$ with $u\ge t$.
Since $\ell_y=s$, we get $[s,t]\subseteq I_y$, and in particular $y\in\pi_t$.
By~\Cref{item:unique}, $J_e$ has no other flip in $[s,t]$.
Hence, this flip is the only unperformed one, and $O_{t+1}$ agrees with $O_{s+1}$ on $J_e$.
Every flip of $J_e$ before $s$ has been performed, and therefore $\tilde{O}$ agrees with $O_s$ on $J_e$.
\end{proof}

Thus, to bound the extra out-degree of $v$ at update $t$, it suffices to count flips assigned to nodes of $\pi_t$ that reverse lifetimes into $v$.

\begin{lemma}[Degree under delayed flips]\label{lem:delaydegree}
After stage~(1) and after every flip of stage~(2), the orientation $\tilde{O}$ is a $(\delta_0+\delta_1)$-orientation.
\end{lemma}
\begin{proof}
Consider the orientation after stage~(1) or any flip of stage~(2) of update $t$, and a vertex $v$. An out-edge $J_e$ of $v$ in $\tilde{O}$ is of one of two kinds. It is an out-edge of $v$ in $O_{t+1}$; by~\Cref{item:delta0}, there are at most $\delta_0$ of these. Otherwise, by~\Cref{lem:unperf}, there is a flip of $J_e$ from $O_s$ for some $s\le t$, which is assigned to a node of $\pi_t$, and $J_e$ is directed out of $v$ in $O_s$. Thus, the flip reverses $J_e$ into $v$ in $O_{s+1}$. By~\Cref{item:delta1}, there are at most $\delta_1$ of these.
\end{proof}

Now we can prove~\Cref{thm:worst-case}.

\begin{proof}[Proof of~\Cref{thm:worst-case}]
Stage~(1) of update $t$ flips no lifetime. Stage~(2) reverses only lifetimes scheduled at $t$, which are at most $\kappa$ by~\Cref{lem:schedule}. By~\Cref{lem:delaydegree}, $\tilde{O}_{t+1}$ is a $(\delta_0+\delta_1)$-orientation, and $\tilde{O}_0$ is empty. Flips scheduled at padding updates need not be performed.
\end{proof}

\subsection{Proving the results}\label{sec:checking}

\begin{theorem}\label{thm:check}
Let $(\delta,\ceil{\log(\alpha n)},\rho)$ be a feasible triple with $\rho$ an integer.
Then every update sequence on $n$ vertices that starts empty and keeps arboricity at most $\alpha$ has offline orientations $\tilde O_0,\dots,\tilde O_H$ with out-degree at most $(1+4\delta)\cdot2\alpha$ after every flip, such that each update directs the inserted edge (if any) and reverses at most $2\rho+52$ edges.
\end{theorem}
\begin{proof}
Build the hierarchy with threshold $\tau=(1+2\delta)\alpha$, and hence $\tau-\alpha=2\delta\alpha\ge2\alpha$.
Below every low node that is the root or has a high parent, take a system given by feasibility, which applies because such a node lies at a level at most $\ceil{\log(\alpha n)}$; at the high nodes, take any $2\delta\alpha$-orientation (\Cref{obs:high-nodes}).
This gives a system $o$ of $2\delta\alpha$-orientations. For a high node $y$, the maximal low subtrees below it have disjoint intervals, so their update counts sum to at most $E_y$; the links out of high nodes contribute at most $8|I_y|$ reversals by~\Cref{obs:high-nodes}. For a low node, feasibility bounds the reversals directly. Thus $c_y(o)\le\rho E_y+8|I_y|$ for every node $y$.
Let $O_0,\dots,O_H$ be the offline orientation induced by $o$, with its flips assigned by \textsc{Assign}.
We check the conditions of \Cref{thm:worst-case}.
\begin{enumerate}[label=(\Roman*)]
\item If $e\cap K_y=\varnothing$, then by nesting every node $z$ below $y$ is in the second case of the definition (cf.~\Cref{def:offline}), and therefore $o^{\ast}_z(J_e)=o^{\ast}_y(J_e)$. Hence $J_e$ does not flip at the other updates of $I_y$. A leaf has a single update.
\item By~\Cref{lem:offline}, $\delta_0=\tau+2\delta\alpha-1\leq 2\tau-\alpha-1$.
\item Consider a flip at update $s$ with old tail $v$ and new tail $u$.
Let $w$ be the first node on $\pi_s$ whose core excludes $v$; it exists since the leaf cores are empty.
If $w$ is the root, the read-off direction is fixed throughout the history, so there is no flip.
Otherwise $v\in Z_w$, and freezing (\Cref{lem:freezing}) implies $s=\ell_w$.
If $u\in K_w$, the read-off orientation at $w$ directs the lifetime out of $v$, and this direction is inherited down to the leaf, contradicting the flip into $v$.
Thus $e\cap K_w=\varnothing$, and \textsc{Assign} assigns the flip to $w$, since all proper ancestors of $w$ contain $v$ in their cores.
On $\pi_t$, at most one node $y$ has $v\in Z_y$. The flips assigned to that node and reversed into $v$ were out-edges of $v$ in $O_{\ell_y}$. Hence, $\delta_1=\delta_0$.
\item By the same count, at most $\delta_0|Z_y|$ flips are assigned to a nonroot node $y$.
No flip is assigned to the root, since $G_0$ is empty. For a nonroot node $y$, let $x$ be its parent. By~\Cref{lem:volume}, we get $|K_x|\leq 2|I_x|/(\tau-\alpha)=4|I_y|/(\tau-\alpha)$, thus $\gamma_0=10$ by:
\begin{equation*}
\delta_0|K_x|\leq (2\tau-\alpha-1)\frac{4|I_y|}{\tau-\alpha}\leq 10|I_y|=\gamma_0|I_y|.
\end{equation*}
\item By \Cref{thm:offline}, the updates of $I_y$ (other than the first) make at most $2c_y(o)+16E_y\le(2\rho+32)|I_y|$ flips, because $E_y\le|I_y|$.
Thus $\gamma_1=2\rho+32$.
\end{enumerate}
Applying~\Cref{thm:worst-case} gives the result.
\end{proof}

Applying this theorem to the schedules of~\Cref{lem:schedules},
we prove~\Cref{thm:main}.

\begin{proof}[Proof of \Cref{thm:main}]
We prove the bounds with $\alpha n$ in place of $n$ in the logarithms, which is the statement for loopless multigraphs.
For simple graphs, we may assume $\alpha\le n$, because a simple graph on $n$ vertices has arboricity at most $\ceil{n/2}$.
Then $\log^{(j)}(\alpha n)\le2\log^{(j)}n$ for every $j\ge1$, because $\log^{(1)}(n^2)\le2\log^{(1)}n$ and $\log^{(1)}(2m)\le1+\log^{(1)}m$ for every $m\ge1$.

Let $h=\log^{(1)}(\alpha n)\ge\ceil{\log(\alpha n)}$ and note $\log^{(k+1)}(\alpha n)=\log^{(k)}h$.
A triple feasible at level $h$ is feasible at every lower level, and hence \Cref{thm:check} applies to both triples of \Cref{lem:schedules}.
For a feasible triple $(\delta,h,\rho)$, it gives orientations with out-degree at most $(1+4\delta)2\alpha$ after every flip and at most $2\rho+52$ flips at every update.
The first triple gives out-degree at most $18C_\delta^k\alpha$ and at most $54(9^kC_\rho)^{3^k}\log^{(k)}h$ flips at every update.
The second triple gives out-degree at most $10(10kC_\delta)^k\alpha \log^{(k)}h$ and at most $54(9^kC_\rho)^{3^k}$ flips at every update.
Thus $C_k=108(9^kC_\rho)^{3^k}=2^{2^{O(k)}}$ satisfies both items, also for simple graphs.
\end{proof}

\paragraph{AI disclosure.}
Some of the paper’s key ideas originated with us, and others emerged from our discussions with OpenAI’s ChatGPT (GPT-6 Astra) and Anthropic’s Claude (Opus 5.5 and Fable 5.2).
ChatGPT also helped us take further some of our initial ideas.
We used both tools to draft parts of the manuscript and subsequently rewrote the entire manuscript ourselves.
We take full responsibility for its integrity, accuracy, and originality.

\paragraph{Acknowledgments.}
Shay Solomon thanks Ofer Neiman, Nicole Wein, Anton Bukov, and Amitai Uzrad for many discussions about this problem. Those with Ofer and Nicole took place more than a decade ago, and those with Anton and Amitai more recently. Shay is especially grateful to Amitai for the time and effort he devoted to the problem during his doctoral studies under Shay’s supervision.

\clearpage

\bibliographystyle{plain}
\bibliography{main}

\end{document}